\documentclass[11pt,a4paper]{article}
\usepackage[a4paper,top=26mm,bottom=27mm,left=28mm,right=28mm]{geometry}
\usepackage{iftex}
\ifPDFTeX\usepackage[T1]{fontenc}\else\usepackage{fontspec}\fi
\usepackage{amsmath,amssymb,amsthm,booktabs,array,listings,xcolor,needspace,capt-of}
\usepackage[unicode,colorlinks=true,linkcolor=black,citecolor=black,urlcolor=blue!50!black]{hyperref}
\definecolor{codeink}{HTML}{202830}
\newtheorem{theorem}{Theorem}[section]
\newtheorem{mainresult}[theorem]{Main Theorem}
\newtheorem{lemma}[theorem]{Lemma}
\newtheorem{proposition}[theorem]{Proposition}
\newtheorem{corollary}[theorem]{Corollary}
\theoremstyle{definition}

\newtheorem{example}[theorem]{Example}
\theoremstyle{remark}

\numberwithin{equation}{section}
\newcommand{\articlekeywords}{Exact quantum query complexity, symmetric partial Boolean functions, bounded exact degree, semidefinite programming, NP-hardness}
\hypersetup{bookmarksnumbered=true,pdfkeywords={\articlekeywords},pdftitle={Estimating Exact Quantum Query Complexity: Bounds and NP-Hardness},pdfauthor={Guoliang Xu, Songyao Xue, Haoran Zhang, and Mengfan Wu}}
\title{Estimating Exact Quantum Query Complexity:\\Bounds and NP-Hardness}
\author{Guoliang Xu\textsuperscript{*}, Songyao Xue, Haoran Zhang, and Mengfan Wu}
\date{}
\begin{document}
\makeatletter
\begin{center}
{\LARGE \@title\par}
\vspace{0.9em}
{\large \@author\par}
\vspace{0.4em}
{\small
School of Software, Luoyang Normal University, Luoyang 471934, China\par
\textsuperscript{*} Corresponding author: \href{mailto:xu1guo2liang@foxmail.com}{\texttt{xu1guo2liang@foxmail.com}}\par}
\end{center}
\makeatother
\begin{abstract}
Parity and AND both depend on all $n$ input bits, yet their exact quantum query complexities are $\lceil n/2\rceil$ and $n$, respectively. We study how tightly a classical algorithm can bound the exact quantum query complexity $Q_E(f)$ of a function $f$ from its description. For an arbitrary explicit table of labelled binary strings, a deterministic polynomial-time algorithm returns an interval containing $Q_E(f)$. For a nonempty table, this interval has width at most $t+1$, where $t$ is the maximum, over label classes, of the degree needed to interpolate arbitrary real values by polynomials in the input bits. If the largest class has $m$ strings, then $t\le\lfloor\log_2m\rfloor$. For string identification, the interval contains at most two consecutive integers. For every symmetric partial Boolean function on $n$ bits, $Q_E(f)=\Theta(d)$, where the bounded exact degree $d$ is the least degree of a real polynomial that matches the promised labels and lies in $[0,1]$ at every integer weight from $0$ to $n$. This improves the previously known quadratic upper bound in $d$ to a linear bound. From a list of labelled weights we compute $d$ in time polynomial in the number of entries, $d$, and $\log(n+1)$. Among all nonconstant symmetric total Boolean functions $f$ on $n\ge 1$ bits, the minimum of $Q_E(f)$ is $\lceil n/2\rceil$ and the maximum is $n$. Fix $0<\varepsilon<1/2$. Given a weight circuit specifying such a function and the binary encoding of $n$, it is $\mathrm{NP}$-hard to return an integer interval $[L,U]$ containing $Q_E(f)$ with $U-L\le(1/2-\varepsilon)n$. A deterministic estimator that achieved this guarantee on every such input in time polynomial in the description length would yield a polynomial-time algorithm for circuit satisfiability and hence imply $\mathrm P=\mathrm{NP}$.
\end{abstract}
\begin{quote}\small\textbf{Keywords.} \articlekeywords.\end{quote}

\section{Introduction}\label{struct:1-1}\label{sec:model}
In the Deutsch--Jozsa problem, an unknown truth table is either constant or balanced, with equally many zeros and ones in the balanced case. After reading half the entries and seeing only zeros, a deterministic classical algorithm still faces both possibilities. One quantum query to the unknown truth table distinguishes the two cases with certainty~\cite[Sec.~3]{CEMM}. A classical algorithm estimating the optimal query count receives a description of the whole problem, for example a list of the allowed truth tables and their labels. For a function $f$ on a domain $D\subseteq\{0,1\}^n$, its exact quantum query complexity $Q_E(f)$ is the minimum worst-case number of bit queries among quantum algorithms that return $f(x)$ with certainty for every $x\in D$. We ask how tightly a classical algorithm can bound this minimum from the given description of $f$. Its output is a pair of integers $L,U$ with $L\le Q_E(f)\le U$.

\phantomsection\label{struct:1-3}An explicit string table lists each promised input $x\in D$ and its label. The function is total if $D$ is the whole cube. For a symmetric partial Boolean function, the promise consists of whole Hamming weight layers, with one label per layer. The weight $|x|$ counts the ones in $x$. A weight table lists each promised weight and its label. A weight circuit maps each binary-encoded weight to its label or an undefined symbol. When $n$ is given in binary, listing the layers specified by a weight circuit can take time exponential in the circuit description length. On an explicit string table, we measure precision by the additive width $U-L$ of the interval, which contains $U-L+1$ integers. With a table of labelled weights, we can also compare the query count to a polynomial degree within a constant factor. When a weight circuit supplies the labels, we ask how far a polynomial-time estimator can reduce the width of a universal interval on every input. We measure classical running time in bit operations.

For complete truth tables, Aaronson gives an approximation algorithm for space-bounded, bounded-error quantum query complexity~\cite{AaronsonProperties}. For a function given by a Boolean circuit, Loff and Milovanov show that computing its deterministic decision tree depth is $\mathrm{PSPACE}$-hard~\cite{LoffMilovanov}. For symmetric total functions, this classical depth is $n$ for every nonconstant Boolean function~\cite[Theorem~2]{AGZ}. The exact quantum cost varies even in this class. Parity needs $\lceil n/2\rceil$ queries, whereas $\mathrm{AND}_n$ needs all $n$ (Corollary~\ref{sup:total}). In 2013, Ambainis, Iraids and Smotrovs~\cite[Sec.~5]{AIS} reported that no function in this class was known to have exact quantum query complexity below $n/2$. Our lower bound rules out such a function for every $n\ge1$.

\phantomsection\label{struct:1-4}For a nonempty explicit string table with labels in a finite set, Main Theorem~\ref{pt:interval} gives a deterministic algorithm that returns an interval of width at most $t+1$ in time polynomial in the bit length of the table. For each label class (the promised strings with a given label), consider the least degree sufficient to interpolate arbitrary real values on that class by polynomials in the input bits. The largest of these degrees is $t$. In string identification each input has its own label, so $t=0$ and at most two consecutive integers remain. The proof uses the Gram-matrix characterization of quantum query algorithms due to Barnum, Saks and Szegedy, who also discuss how to approximate the minimum error~\cite{BSS}. A measurement can recover the label with certainty if and only if the final states for distinct labels span mutually orthogonal subspaces. This is the zero-inner-product condition used in Section~\ref{sec:points}. Starting from a $q$-query algorithm whose worst-case error is at most a table-dependent threshold, we use $t$ further queries to prepare auxiliary states. One final query then makes states with different labels orthogonal. Subsection~\ref{loc:section} can sharpen this bound when a preliminary parallel query procedure already separates some pairs with different labels. For a fixed number of blocks, Subsection~\ref{orb:section} extends the interval algorithm to tables of labelled block-weight tuples in time polynomial in the list bit length and the total number of coordinates.

For a symmetric partial Boolean function given by its labelled weights, a single degree parameter estimates $Q_E(f)$ to within a constant factor. This parameter, the bounded exact degree $d$, is the least degree of a real polynomial that matches all promised labels and lies in $[0,1]$ at every integer weight from $0$ to $n$. The polynomial method gives $Q_E(f)\ge\lceil d/2\rceil$~\cite{bbcmdw}. Podder, Yao and Ye proved $Q_E(f)=O(d^2)$ for this degree~\cite[ISAAC version, Theorem~13]{PYY}. Main Theorem~\ref{sym:degree} gives $Q_E(f)\le\min\{n,2^{28}d\}$ for every symmetric partial Boolean function, with the sharper upper bound $\min\{n,\lceil3d/2\rceil\}$ when $2d^2\le n$. We compute $d$ and the endpoints in time polynomial in the number of listed weights, the numerical value of $d$, and $\log(n+1)$. The obstacle to the upper bound is that a polynomial bounded at the integer weights may leave $[0,1]$ between them. We handle the outer layers by exact queries and correct the polynomial on the remaining promise. Once it is bounded on the whole real interval, the realization lemma of Xu, Liu, Wu and Zhang~\cite[Lemma~3.2]{xulwz} gives a phase-query algorithm with the prescribed acceptance probabilities. \phantomsection\label{struct:1-2}For the eleven-bit partial function in Example~\ref{sym:eleven-example}, $d=10$ gives a lower bound of five. After omitting weight eleven, the layer bound gives six. On the original promise, the bounds $7\le Q_E(f)\le9$ follow by ruling out six queries via final-state overlaps and constructing a nine-query tree.

Suppose now that a weight circuit specifies a nonconstant symmetric total Boolean function and that $n$ is given in binary. Even without evaluating the circuit, we have the interval $[\lceil n/2\rceil,n]$. Its endpoints differ by a factor of at most two, yet its additive width is $\lfloor n/2\rfloor$. Main Theorem~\ref{bar:succinct} shows that, for each fixed $0<\varepsilon<1/2$, it is $\mathrm{NP}$-hard to return an interval containing $Q_E(f)$ of width at most $(1/2-\varepsilon)n$ on every such weight-circuit input. The weight circuit produced by the reduction has size polynomial in the source circuit description length. Listing all strings of the resulting total function would require $2^n$ rows. An unsatisfiable source circuit yields a function accepting just the middle layer, with $Q_E=n/2$. Each satisfying assignment adds an accepted weight below the middle layer, and the largest such weight yields a restriction with $Q_E\ge n-O(\sqrt n)$. For fixed $\varepsilon$, an interval of the stated width distinguishes these cases once the source circuit has sufficiently many distinct variables. Subsection~\ref{sec:lower-order-width} examines smaller savings at even lengths.

\Needspace{2\baselineskip}
All three results use the sequential phase-query model. At address $i$ the oracle acts by $O_x|i,z\rangle=(-1)^{x_i}|i,z\rangle$, where $z$ indexes an auxiliary register and $x_0=0$ at the dummy address. The algorithm starts in an input-independent state and applies input-independent unitaries between queries. Auxiliary registers allow measurements to be deferred until the end, and dummy queries can pad shorter branches. One query maps $(|0\rangle+|i\rangle)/\sqrt2$ to orthogonal states for the two possible values of $x_i$. Reading every bit gives $Q_E(f)\le n$. Empty and constant functions have query complexity zero.

Appendix~\ref{app:explicit-tables} gives code for computing $t$ and the resulting bound on the interval width, and proves the results on unresolved rows and block-weight tables. It also bounds order statistics and counts for explicit lists of functions. For a function with encoded branches, it gives the interval $[q_{\max},q_{\max}+1]$, where $q_{\max}$ is the largest branch complexity, and characterizes when the lower endpoint is attained. Appendix~\ref{app:eleven-bounds} gives the computational checks and two comparison bounds for the eleven-bit example. Appendix~\ref{sec:related-reductions} develops the related circuit reductions.

\section{Additive query intervals from explicit tables}\label{struct:2-1}\label{sec:points}

The classical input is a table listing the distinct strings
\(x\in D\subseteq\{0,1\}^n\) and their labels \(f(x)\). The quantum
algorithm has oracle access to a single unknown \(x\in D\).
The label class of an output \(c\in f(D)\) is
\(D_c=\{x\in D:f(x)=c\}\). Put \(M=|D|\).
The labels may belong to any finite set. In time polynomial in the bit length of the table, we can sort the label encodings and assign a distinct integer to each label that occurs. This relabelling preserves query complexity.
When all labels are distinct, computing \(f\) identifies the unknown string.
Empty and constant tables have exact query complexity zero.

Write \([n]=\{1,\ldots,n\}\). For a subset \(S\) of these positions, the Walsh character encodes the parity of the selected bits as a sign, \(\chi_S(x)=(-1)^{\sum_{i\in S}x_i}\). As a multilinear polynomial on the full cube, it has degree \(|S|\).
For nonempty \(C\subseteq D\), let \(V_j(C)\) be the span in
\(\mathbb R^C\) of the evaluation columns \((\chi_S(x))_{x\in C}\) with
\(|S|\le j\). The interpolation degree \(t(C)=\min\{j:V_j(C)=\mathbb R^C\}\) is the least degree at which these columns span all real vectors on \(C\). For a nonempty table, we use the maximum \(t=\max_{c\in f(D)}t(D_c)\) over the label classes. Interpolation on \(C\) allows a different target value at each row of
\(C\), independently of its output label. For example, on the three rows
\(00,10,01\), the polynomial \(u+(v-u)x_1+(w-u)x_2\) takes the prescribed
values \(u,v,w\). Since \(x_i=(1-\chi_{\{i\}})/2\), characters of degree
at most one suffice. A constant cannot interpolate arbitrary values on
these rows, so this class has interpolation degree one.

The largest interpolation degree among the label classes controls the extra queries used to convert a sufficiently accurate algorithm into an exact one.

\Needspace{7\baselineskip}
\begin{mainresult}[Additive interval for an explicitly listed table]\label{pt:interval}
For a nonempty labelled table, a deterministic algorithm running in time polynomial in its bit length computes \(t\) and returns integers \(L,U\) satisfying
\begin{equation}\label{pt:width-guarantee}
 L\le Q_E(f)\le U,\qquad
 U-L\le t+1\le 1+\big\lfloor\log_2\big(\max_c |D_c|\big)\big\rfloor .
\end{equation}
If every row has its own label, the width is at most one. For the empty table the algorithm returns $[0,0]$.
\end{mainresult}

The \hyperref[pf:pt:interval]{proof} starts from a \(q\)-query algorithm
whose worst-case error is at most an explicit threshold. We append \(t\)
queries to prepare auxiliary states that are linearly independent within
each label class. The Gram matrix in each label class then has an explicit positive lower bound on its smallest eigenvalue. With this eigenvalue bound, one additional query can make states with different labels orthogonal. The same error threshold
then lets us compute the interval by rational semidefinite feasibility
tests. In Example~\ref{pt:fourrows}, the test rejects one query and accepts two, giving $[2,2+t+1]=[2,3]$ since $t=0$, and an explicit two-query construction attains the lower endpoint by producing four mutually orthogonal final states.

\subsection{Interpolation and one-query correction}\label{struct:2-2}

\begin{lemma}[Interpolation degree and independent columns]\label{pt:rank}
For a nonempty list \(C\) of \(m\) distinct rows,
\(t(C)\le\lfloor\log_2m\rfloor\). In time polynomial in \(n,m\), one can compute \(t(C)\) and select \(m\)
linearly independent evaluation columns from characters of degree at most \(t(C)\).
\end{lemma}

\begin{proof}\phantomsection\label{pf:pt:rank}
A nonzero multilinear polynomial of degree at most \(r\le n\) is nonzero on
at least \(2^{n-r}\) sign vectors. To see this, write it as
\(g_0+z_n g_1\). If \(g_1\ne0\), every point in the support of this coefficient polynomial has at least
one extension on which the original polynomial is nonzero. Induction on
the first \(n-1\) variables, with degree at most \(r-1\), gives the bound.
If \(g_1=0\), the support doubles upon adding the last coordinate. The
cases \(r=0\) and \(r=n\) follow directly.

Put \(u=\lfloor\log_2m\rfloor\). A vector orthogonal to \(V_u(C)\),
extended by zero outside \(C\), has zero Fourier coefficient at every character of degree at most \(u\). Multiplication by \(\chi_{[n]}\) sends each character
\(\chi_S\) to \(\chi_{[n]\setminus S}\). If \(u<n\), a nonzero such vector would
give a polynomial of degree at most \(n-u-1\) supported on fewer than
\(2^{u+1}\) points. The preceding bound rules this out. For \(u=n\) the
characters already form a basis. This proves the inequality, which also
follows from the interpolation-degree bound stated by Moran and Rashtchian~\cite[Theorem~7]{MoranRashtchian}. Equality holds when \(u\) coordinates vary freely and all others are fixed, since the character using all \(u\) free coordinates is orthogonal to every character of smaller degree.

Start the rank computation with the constant column. Keep the basis columns for \(V_j(C)\) in the candidate list and add their entrywise products with each of the \(n\) one-coordinate character columns. The resulting columns span \(V_{j+1}(C)\), since every nonconstant character of degree at most \(j+1\) is the product of a one-coordinate character and a character of degree at most \(j\). Select a maximal linearly independent subset of these columns and retain the corresponding index sets. At most \((n+1)m\) sign columns are tested at each step. Exact rank tests
have polynomial bit complexity by fraction-free elimination and the
determinant bound for sign matrices. When the evaluation matrix first reaches full row rank, the current degree is \(t(C)\) and the retained columns give the desired basis.
\label{pfend:pt:rank}\end{proof}

Take the union of the bases furnished for the label classes. It
contains \(k\le M\) distinct characters of degree at most \(t\). Prepare a separate register in a uniform superposition over the indices of these \(k\) characters. On branch \(S\), query its coordinates in a fixed order and use the dummy address for the remaining queries. After \(t\) queries the register is in the state \(|v_x\rangle=k^{-1/2}\sum_S\chi_S(x)|S\rangle\).
Let \(F=(\langle v_x\mid v_y\rangle)_{x,y\in D}\) be the Gram matrix of these states. A real symmetric matrix \(A\) is positive semidefinite if \(u^\top A u\ge0\) for every real vector \(u\). We write \(A\succeq B\) when \(A-B\) has this property. A Gram matrix is positive semidefinite because its quadratic form is the squared length of a linear combination of its vectors. We need a lower bound on the smallest eigenvalue of the Gram matrix for each label class. For a class of size \(m\), the character evaluation matrix contains a square sign submatrix \(W\) with linearly independent columns. Its determinant
is a nonzero integer and \(\|W\|_{\rm op}\le m\), so
\(\sigma_{\min}(W)\ge m^{-(m-1)}\) because the product of the singular values is \(|\det W|\ge1\) and each of the other \(m-1\) factors is at most \(m\). Summing all the column outer products
gives
\begin{equation}\label{pt:fibrebound}
 F[D_c,D_c]\succeq k^{-1}W W^\top\succeq\lambda I,\qquad
 \lambda=M^{-2M}.
\end{equation}
For string identification, use the same fixed state in this register for all rows and take \(t=0\) and \(\lambda=1\). This construction requires invertibility only of the principal blocks \(F[D_c,D_c]\) indexed by the label classes. Belovs and Yolcu use positive definite Gram matrices for exact state conversion under the Las Vegas query cost~\cite[Sec.~7.5]{BelovsYolcu}. In the worst-case model used here, if the original error meets the threshold in Proposition~\ref{pt:threshold}, $t$ auxiliary queries and one correction query suffice.

\phantomsection\label{struct:2-3}To describe the final query, let \(z_i(x)=(-1)^{x_i}\), with \(z_0(x)=1\), and write
\(Z_i=\operatorname{diag}(z_i(x):x\in D)\). For a probability distribution \(p=(p_i)_{i=0}^n\) on the query addresses, put \(K_{xy}=\sum_i p_i z_i(x)z_i(y)\).
The Hadamard (entrywise) product of two matrices of the same size is denoted by \(A\circ B\), with \((A\circ B)_{xy}=A_{xy}B_{xy}\).
We use real Gram matrices. To express a quantum algorithm with complex amplitudes in real coordinates, separate the real and imaginary parts of each amplitude. Each complex unitary then acts by its real orthogonal representation. The oracle remains the same on both copies
and all output probabilities are preserved.

To derive the two correction coefficients, fix a pair \(x,y\) with different labels. Denote the current inner product of their states by \(E_{xy}\).
A query multiplies the contribution at address \(i\) by the sign
\(s_i=z_i(x)z_i(y)\), whose mean under \(p\) is \(K_{xy}\).
Assign the contribution \(p_i(A_{xy}-s_i B_{xy})\) to address \(i\) before the query. Summing over addresses gives \(A_{xy}-K_{xy}B_{xy}\) before the query and \(K_{xy}A_{xy}-B_{xy}\) afterwards, since \(s_i^2=1\). Setting the pre-query sum equal to \(E_{xy}\) and the post-query sum equal to zero gives the two entries in the lemma below. To realize these choices for all pairs at once,
the matrix at each address must be positive semidefinite.

\begin{lemma}[One-query correction]\label{pt:repair}
Let \(G\) be the Gram matrix of unit states already prepared on the table.
Let \(H\) agree with \(G\) on pairs with the same label and be zero on pairs with different labels.
Write \(E=G-H\). Suppose \(|K_{xy}|<1\) at each nonzero entry of \(E\).
At these entries set \(A_{xy}=E_{xy}/(1-K_{xy}^2)\) and \(B_{xy}=K_{xy}A_{xy}\). Take both entries to be zero elsewhere.
If \(H+A-Z_i B Z_i\succeq0\) for each \(i\) with \(p_i>0\), one more query
suffices to recover the label exactly. In particular, suppose that
\(|E_{xy}|\le\delta\) and \(1-|K_{xy}|\ge\gamma>0\) on the support of \(E\). Then it suffices that
\begin{equation}\label{pt:correction-bound}
 H\succeq\lambda I,\qquad M\delta/\gamma\le\lambda .
\end{equation}
\end{lemma}

The two inequalities in the sufficient condition compare a lower bound on the within-class eigenvalues with an upper bound on the between-class correction.

\begin{proof}\phantomsection\label{pf:pt:repair}
Allocate the positive semidefinite matrices \(P_i=p_i(H+A-Z_i B Z_i)\) to the address
subspaces. They sum to \(H+A-K\circ B=G\). For each \(i\), realize
\(P_i\) as the Gram matrix of a family \(w_{i,x}\). The prepared states have the same Gram matrix as the states \(\sum_i |i\rangle w_{i,x}\). The common quadratic form gives equal squared norms for corresponding linear combinations. Hence the linear map sending one family to the other is well defined and isometric on their spans. Enlarge the workspace and extend the isometry to a unitary.
After the query the Gram matrix is \(\sum_i Z_iP_i Z_i=K\circ H+K\circ A-B\). Since \(B=K\circ A\), this reduces to \(K\circ H\). The spans of the final states for distinct labels are mutually orthogonal. A projective measurement onto these spans therefore recovers the label exactly. The construction also applies to singular Gram matrices.
In each row of \(A-Z_iBZ_i\), the absolute values sum to at most \(M\delta/\gamma\), because \(|A_{xy}|+|B_{xy}|=|E_{xy}|/(1-|K_{xy}|)\) wherever \(E_{xy}\ne0\).
For this symmetric matrix, the row-sum estimate also bounds its operator norm. The hypothesis \(M\delta/\gamma\le\lambda\) therefore implies \(H+A-Z_i B Z_i\succeq0\).
\label{pfend:pt:repair}\end{proof}

For a nonempty table, select \(s\le\min(n,M-1)\) coordinates that distinguish every pair of rows. Start with all rows in one group. While a group contains two distinct rows, select a coordinate where they differ and split each group according to the bit in that coordinate. Each choice increases the number of groups. Take the uniform distribution on the selected coordinates and address zero. Among these \(s+1\) addresses, any two distinct rows have matching signs at some address and opposite signs at another.
Hence \(1-|K_{xy}|\ge 2/(s+1)\) for \(x\ne y\).
Write \(e_q\) for the least worst-case error achievable with \(q\) queries.
The Gram matrix formulation below shows that this minimum is attained. The number of separating coordinates and the within-class eigenvalue bound determine an explicit error threshold for exact correction.

\begin{proposition}[Error threshold for conversion to an exact algorithm]\label{pt:threshold}
With the preceding choices set \(\eta=(\lambda/[2M(s+1)])^2\). Then \(e_q\le\eta\) implies \(Q_E(f)\le q+t+1\).
For string identification, \(q\le Q_E(f)-2\) implies
\(e_q>1/(4M^4)\).
\end{proposition}

\begin{proof}\phantomsection\label{pf:pt:threshold}
Take final states of a \(q\)-query algorithm with error \(e\le\eta\),
and let \(G\) be their Gram matrix. Realize the output measurement by projections after an isometry, and consider the projection for the label of \(x\). For an input \(y\) with a different label, the projected state has norm at most \(\sqrt e\). The same bound holds for the complementary projection of the state for \(x\). Applying Cauchy\textendash{}Schwarz to the inner product in each of the two orthogonal subspaces gives \(|G_{xy}|\le 2\sqrt e\).
Tensor each final state with its independently prepared \(t\)-query state from the preceding construction.
The new Gram matrix is \(G\circ F\), since inner products of tensor products multiply.
For each label \(c\), write \(G_c=G[D_c,D_c]\) and \(F_c=F[D_c,D_c]\).
The entrywise product of two Gram matrices is again a Gram matrix.
By \eqref{pt:fibrebound}, \(F_c-\lambda I\succeq0\), so \(G_c\circ(F_c-\lambda I)\succeq0\). The unit diagonal of \(G_c\) makes this last matrix equal to \((G\circ F)[D_c,D_c]-\lambda I\). Taking the direct sum over the labels gives \(H\succeq\lambda I\) for the block-diagonal
part \(H\) of \(G\circ F\) used in Lemma~\ref{pt:repair}.
For different labels, \(|(G\circ F)_{xy}|\le2\sqrt e\). In
Lemma~\ref{pt:repair} the row-sum bound is at most \(M(s+1)\sqrt e\),
which is at most \(\lambda/2\). Thus \eqref{pt:correction-bound} gives the exact algorithm. For
identification use \(s+1\le M\), \(t=0\) and \(\lambda=1\), and take the
contrapositive.
\label{pfend:pt:threshold}\end{proof}

\subsection{Computing the interval by Gram matrix feasibility}\label{struct:2-4}

A singular feasible matrix can lie on the boundary of the positive
semidefinite cone. Rounding can move it to either side of that boundary. For an integer query count \(0\le q\le n\) and a rational error tolerance \(0<\eta\le1\), acceptance certifies \(e_q\le\eta\) and rejection certifies \(Q_E(f)>q\). Both conclusions can hold when \(0<e_q\le\eta\). For the binary search we choose the threshold in Proposition~\ref{pt:threshold}. Acceptance then gives the upper bound \(Q_E(f)\le q+t+1\), and rejection gives the strict lower bound \(q<Q_E(f)\).

Finding a feasible point at error tolerance \(\eta\) certifies acceptance. To justify rejection, start with the amplitudes after \(q\) queries. Each belongs to the span of characters of degree at most \(q\). We restrict the Gram matrices to their possible ranges and eliminate the linear equalities.
In the remaining coordinates, we show that every exact solution gives
rise to a ball of known radius in the relaxed feasible set. An ellipsoid
search that rules out such a ball therefore rules out an exact solution.

For Boolean outputs, the probability of each of the two final measurement outcomes is a sum of squared amplitudes. Xu and Qiu~\cite{XQsos} used sum-of-squares representations of $f$ and $1-f$ to construct candidate final states and to seek the unitaries between queries. The feasibility test enforces the relations between successive queries directly on the state Gram matrices.

Barnum, Saks and Szegedy~\cite[Theorem~1]{BSS} characterize query algorithms in terms of their Gram matrices. Let \(G_0=\mathbf1\mathbf1^\top\). For \(1\le j\le q\)
introduce positive semidefinite pre-query matrices \(P_{j,i}\), and at the
end introduce positive semidefinite output matrices \(B_c\). At error
tolerance \(e\) the constraints are
\begin{align}
 \sum_{i=0}^n P_{j,i}&=G_{j-1},&
 G_j&=\sum_{i=0}^n Z_iP_{j,i}Z_i,\notag\\
 \sum_c B_c&=G_q,& (B_{f(x)})_{xx}&\ge1-e \quad(x\in D).
 \label{pt:sdp}
\end{align}
For necessity, decompose the states by address before each query and by output at the end. For sufficiency, use the isometry from the proof of Lemma~\ref{pt:repair} at each of these decompositions to match state families with equal Gram matrices.
All \(G_j\) have unit diagonal by induction.
Each positive semidefinite block in \eqref{pt:sdp} therefore has trace at most \(M\).
Taking $0\le e\le1$, the feasible set of Gram matrices and error bounds is closed and bounded in finite dimension. It is nonempty at $e=1$, so the minimum defining $e_q$ is attained.

We use the following feasibility test for both explicit string tables and block-weight tables.

\begin{lemma}[Finding a feasible point or excluding an inner ball]\label{pt:ellipsoid}
Let \(K\subseteq\mathbb R^h\) be closed and convex, contained in a ball of
known radius \(R\ge1\) centred at zero. Suppose that, for any rational trial point \(c\), one can either certify feasibility of \(c\) or find a nonzero rational vector \(u\) such that the central cut \(u^\top(y-c)\le0\) holds for every \(y\in K\), in time polynomial in the bit length of \(c\) and the input length. Given a positive rational \(r\le1\), one can
find a feasible point or certify that \(K\) contains no Euclidean ball of
radius \(r\), in time polynomial in the input length, \(h\), and the bit
lengths of \(R,r\).
\end{lemma}

The feasible set may be nonempty even if it contains no ball of the prescribed radius.

\begin{proof}\phantomsection\label{pf:pt:ellipsoid}
Enlarge \(R\) and shrink \(r\) to powers of two if necessary. In dimension
zero test the only point. In dimension one bisect until a feasible point
is found or the surviving interval has length less than \(2r\).
For \(h\ge2\), start with shape matrix \(J=R^2 I\), defining the ellipsoid
\(\{c+J^{1/2}u:\|u\|_2\le1\}\). For a cut normal \(u\), put \(v=Ju\) and
\(a=u^\top Ju\). The exact central-cut update is
\begin{equation}\label{pt:central-cut}
 c'=c-\frac{v}{(h+1)\sqrt a},\qquad
 J'=\frac{h^2}{h^2-1}\left(J-\frac{2vv^\top}{(h+1)a}\right).
\end{equation}
In unit-ball coordinates, take the first axis perpendicular to the cutting hyperplane. The new ellipsoid has radius \(h/(h+1)\) along this axis and \(h/\sqrt{h^2-1}\) in each orthogonal direction. For first coordinate
\(w\in[-1,0]\), the squared norm relative to the new ellipsoid is at most
\(1+2(h+1)w(w+1)/h^2\le1\). The exact cut thus preserves \(K\), and
\(J'\succeq J/4\). The logarithm of the volume ratio (new to old) is
\(-\sum_{k\ge1}h^{1-2k}/((2k-1)2k)\le-1/(2h)\), by expanding the
logarithms of the axis radii.

For the precision bound in each update, set \(\epsilon=1/(64h^2)\).
On cut number \(j\ge1\) use a grid whose spacing is a power of two between
\(4^{-j}/(512h^3)\) and \(4^{-j}/(256h^3)\), inclusive.
In the centre update in \eqref{pt:central-cut}, approximate \(1/\sqrt a\) to relative error at most \(\epsilon\) by integer square-root arithmetic and round each coordinate of the new centre down
to the grid. In the \(J'^{-1}\) norm, the cut-axis radius bounds the error from the reciprocal square-root approximation by \(\epsilon/h\). Inductively
\(\lambda_{\min}(J')\ge4^{-j}\), so the grid rounding adds at most
\(2^j\sqrt h\) times the grid spacing, hence at most \(\epsilon\).
Inflating to \(S=(1+2\epsilon)^2 J'\) covers the exact update around the
rounded centre. Round the entries of \(S\) down symmetrically to the
grid and add \(h\) grid spacings times \(I\). The resulting shape matrix lies
between \(S\) and \((1+\epsilon)S\) in the positive semidefinite order, since the rounding matrix has operator
norm at most \(h\) grid spacings and \(\lambda_{\min}(S)\ge4^{-j}\).
This completes the induction for the lower bound on the smallest eigenvalue. Rounding increases the log volume by at most \(h\log(1+2\epsilon)+(h/2)\log(1+\epsilon)\), leaving a net
decrease of at least \(1/(4h)\) per cut.

After more than \(4h^2\log(R/r)\) unsuccessful cuts the enclosing ellipsoid has smaller volume than a ball of radius \(r\). The maximum eigenvalue grows by at
most a factor of two per cut, and each centre displacement is bounded in
terms of the square root of that maximum and the grid error. Thus centre
and shape coordinates use \(O(j+\log R+\log h)\) bits for the integer and fractional parts in binary. Each step uses polynomially many exact
rational operations on numbers of polynomial bit length, including the
calculation at the prescribed grid precision.
\label{pfend:pt:ellipsoid}\end{proof}

\phantomsection\label{struct:2-5}To apply Lemma~\ref{pt:ellipsoid} to \eqref{pt:sdp}, we bound the radius of a ball in the relaxed feasible set whenever an exact \(q\)-query algorithm exists.

\begin{lemma}[A rational feasibility test for a prescribed number of queries]\label{pt:test}
For \(0\le q\le n\) and any rational \(0<\eta\le1\), there is a
deterministic procedure that certifies either \(e_q\le\eta\) or \(Q_E(f)>q\),
in time polynomial in the bit length of the labelled table and the bit length of \(\eta\). With the label classes already indexed, the bound is polynomial in \(n,M,q\) and the bit length of \(\eta\).
\end{lemma}

\begin{proof}\phantomsection\label{pf:pt:test}
For the empty table, set $e_q=0$ and return the certificate $e_q\le\eta$. We may now assume $M\ge1$ and $|f(D)|\ge1$.
For each \(j\le q\), let \(W_j\) be a sign matrix of full column rank whose columns form a basis of \(V_j(D)\), as in Lemma~\ref{pt:rank}. If
\(P_i\succeq0\) sum to \(G\), then
\(\ker G\subseteq\ker P_i\), by applying the identity to quadratic
forms. Starting from \(G_0\) and using \(Z_iV_j(D)\subseteq V_{j+1}(D)\), we find that the range of \(P_{j,i}\) lies in \(V_{j-1}(D)\) and the range of \(B_c\) lies in \(V_q(D)\). Write each block uniquely as \(WHW^\top\),
using \(W_{j-1}\) before query \(j\) and \(W_q\) at the output. Then \(WHW^\top\succeq0\) if and only if
\(H\succeq0\). Eliminate the \(G_j\) by substitution. The remaining equalities are linear in the independent entries of the reduced matrices \(H\) and have rational coefficients. There are at most \(O((q(n+1)+M)M^2)\) scalar variables, and the
system can be written using polynomially many bits.

For each \(W\), apply the determinant argument for \eqref{pt:fibrebound} to an invertible square submatrix. This gives \(\sigma_{\min}(W)\ge M^{-(M-1)}\). In any feasible solution, each original block \(WHW^\top\) has trace at most \(M\). Combining this trace bound with the singular-value bound gives \(\|H\|_{\rm op}\le M^{2M-1}\).
Solve the linear equalities by rational elimination, choosing free
coordinates from the original scalar entries. If there are \(h\) such
coordinates, a containing ball has radius \(R=(h+1)M^{2M+1}\).
To compute \(C\), express each \(H\)-entry in the free coordinates and sum the absolute values of its linear coefficients. Take the maximum of these sums and one. Cramer's rule bounds numerators and denominators by minors
of a polynomial-size integer system with polynomial entry bit lengths.
Thus \(C\) is computable in polynomial time and has polynomial bit
length, even if some of the original equalities were dependent.

To obtain an inner ball whenever \(Q_E(f)\le q\), choose a reference point satisfying the linear equalities and positive semidefinite constraints. At round \(j\), set each pre-query block to \(G_{j-1}/(n+1)\), and set each output block to \(G_q/|f(D)|\). To form the Gram matrix after \(j\) queries, average the character outer products over all address words of length \(j\). Each basis character in \(W_j\) has at least one such word, padded with the dummy address as needed. Its coefficients in the basis \(W_j\) form the corresponding coordinate vector. Consequently the reduced Gram matrix is at
least \((n+1)^{-j}I\), and every reduced pre-query or output block at the
reference point is at least \([M(n+1)^{q+1}]^{-1} I\). The character basis gives this positive lower bound even on promises where the ordinary \(M\)-dimensional blocks cannot be positive definite.

Mix an exact solution with this reference point, giving the latter weight \(\eta/4\). The reduced blocks of the mixture dominate \(\eta I/[4M(n+1)^{q+1}]\). For each listed input, the probability of the correct output is at least \(1-\eta/4\), leaving slack at least
\(3\eta/4\) in the problem with error threshold \(\eta\).
A perturbation of Euclidean norm at most \(r\) in the free coordinates changes each entry of
\(H\) by at most \(Cr\). The perturbation of \(H\) has operator norm at most \(MCr\), and each diagonal entry of \(WHW^\top\) changes by at most \(M^2Cr\), because \(W\) has at
most \(M\) sign columns. Thus a ball of radius \(r=\eta/[16M^3 C(n+1)^{q+1}]\) is contained in the feasible set at error tolerance \(\eta\).

To implement the separation test at a rational trial point, check the linear inequalities and the positive semidefinite constraints. If a linear inequality is violated, use its normal. If a reduced block has a direction \(a\) in which its quadratic form is negative, use the linear inequality \(a^\top H a\ge0\).
If the block is not positive semidefinite, symmetric elimination finds such a rational direction. For a negative diagonal entry, the quadratic form is negative at the corresponding coordinate vector. If a row with a zero diagonal entry has a nonzero off-diagonal entry \(h_{ij}\), the quadratic form is negative at \(e_i-h_{ij}e_j/(1+|h_{jj}|)\). A zero row may be discarded. For a positive pivot, continue with its Schur complement. Let \(I\) index these positive pivots, and let \(J\) be its complement in the index set of the original block \(H\). Extend the negative direction found at termination by zeros on discarded rows to obtain \(y\) on \(J\). With coordinates ordered as \((I,J)\), lift \(y\) to \((z,y)\) by solving \(H_{II}z=-H_{IJ}y\) if \(I\) is nonempty. The positive pivots make \(H_{II}\) invertible, and the quadratic form at the lifted vector equals the negative Schur-complement value. The Schur-complement entries are ratios of minors of \(H\), so the terminal direction above has polynomial bit length by Hadamard's bound after clearing denominators. Cramer's rule applied to the single lift system gives polynomial bit length for \(z\) as well.
A violated inequality with zero linear part certifies emptiness.
Apply Lemma~\ref{pt:ellipsoid} in the free coordinates, or directly test
the point if the free dimension is zero. A feasible point
certifies \(e_q\le\eta\) by \eqref{pt:sdp}. Exclusion of a ball of radius \(r\)
certifies \(Q_E(f)>q\). The radii of the containing ball and the inner ball both have polynomial bit length.
\label{pfend:pt:test}\end{proof}

\begin{proof}[Proof of Main Theorem~\ref{pt:interval}]\phantomsection\label{pf:pt:interval}
For the empty table return \([0,0]\). Otherwise compute \(t\) by
Lemma~\ref{pt:rank}. If the table has only one label, return \([0,0]\).
For all remaining tables, construct the separating coordinates and take
\(\eta\) from Proposition~\ref{pt:threshold}. Its bit length is
\(O(M\log(M+1))\). Initialize binary search with lower endpoint
\(q_-=-1\) and upper endpoint \(q_+=s\). Reading the \(s\) separating bits
identifies the row exactly, so \(Q_E(f)\le s\). Apply Lemma~\ref{pt:test}
at the integer midpoint. On rejection, replace \(q_-\) by the midpoint.
On acceptance, replace \(q_+\) by the midpoint. The rejection criterion
and Proposition~\ref{pt:threshold} preserve the inequalities
\(q_-<Q_E(f)\le q_++t+1\).
When \(q_+=q_-+1\), integrality gives \(q_+\le Q_E(f)\). The algorithm returns \([L,U]=[q_+,\min\{s,q_++t+1\}]\). Its width is at most \(t+1\), so Lemma~\ref{pt:rank} gives the logarithmic bound in \eqref{pt:width-guarantee}. The search uses only the two endpoint inequalities, so either outcome is
valid at a midpoint for which both conclusions of Lemma~\ref{pt:test}
hold. The search terminates after \(O(\log(s+1))\) feasibility tests and needs only the supplied rows and the recursively selected character bases.
\label{pfend:pt:interval}\end{proof}

\begin{example}[A four-row identification problem]\label{pt:fourrows}
Take the strings
\(000,100,010,001\). Orthogonality after one query would require \(1-2p_i=0\) for each \(i\in\{1,2,3\}\), by comparing \(000\) with the string with a single one at position \(i\). Here \(p_i\) is the probability assigned to the corresponding query address before the query. The required address probabilities sum to more than one. On input \(x\), two queries prepare a superposition with amplitude \(\chi_S(x)/2\) on each of the four even-sized subsets \(S\), namely
\(\varnothing,\{1,2\},\{1,3\},\{2,3\}\).
The sum of these characters evaluated on a difference vanishes unless
the difference is \(000\) or \(111\), as follows. For any other bitwise difference choose a position $i$ where it is one and a position $j$ where it is zero. Toggling both $i$ and $j$ in each index set pairs the four even-sized subsets and reverses the sign of the character in each pair. No two listed strings are
complements. Their states are therefore pairwise orthogonal, giving \(Q_E(f)=2\).

For these four singleton classes, $M=4$, $t=0$ and $\lambda=1$. Each nonzero row agrees with $000$ except at one coordinate, so the separating set has size $s=3$ and Proposition~\ref{pt:threshold} gives $\eta=(1/(2\cdot4\cdot4))^2=1/1024$. Start the binary search at $(q_-,q_+)=(-1,3)$. At the first midpoint $q=1$, take an algorithm attaining $e_1$. At least one of its three non-dummy addresses has probability $p_i\le1/3$. The corresponding overlap with the state for $000$ is $1-2p_i\ge1/3$. The bound $2\sqrt{e_1}$ on this overlap gives $e_1\ge1/36>\eta$, forcing rejection and updating the search pair to $(1,3)$. At the next midpoint $q=2$, let $H_{x,S}=\chi_S(x)$ for the four rows and the four even subsets above. Their terminal Gram matrix is $HH^\top/4=I_4$, so $e_2=0$. The test must accept and updates the pair to $(1,2)$. Using the acceptance guarantee $Q_E(f)\le q_++t+1$, the estimator returns $[2,\min\{3,2+0+1\}]=[2,3]$. The two-query witness itself gives the sharper upper endpoint $2$.
\label{exend:pt:fourrows}\end{example}

Appendix~\ref{app:width-parameter} gives code for computing $t$ by rank tests in rational arithmetic and illustrates the resulting width bound.

\subsection{Narrower intervals from unresolved rows}\label{struct:3-1}\label{loc:section}

Main Theorem~\ref{pt:interval} uses the degree needed to interpolate arbitrary
values on each label class. Parallel queries can make some states with
different labels orthogonal before the final correction. Only rows whose states have a nonzero inner product with a state of a different label need indicators within their own class. We determine the required degree from
the table and a supplied list of characters.

Let $D\subseteq\{0,1\}^n$ have $M$ distinct rows, with at least two
nonempty label classes $D_c$. Recall that $t$ is the largest interpolation degree of a label class and $\chi_S$ is the Walsh character indexed by $S$.
Let $\mathcal J$ list the allowed characters, each specified by a subset of $[n]$. Choose a nonempty subset $J\subseteq\mathcal J$ and give each $S\in J$ a positive real weight $w_S$, with the weights summing to one. Then $k=\max_{S\in J}|S|$ parallel queries prepare
\begin{equation}\label{loc:character-states}
 \lvert\phi_x\rangle=\sum_{S\in J}\sqrt{w_S}\,\chi_S(x)\lvert S\rangle,
 \qquad F_{xy}=\langle\phi_x\mid\phi_y\rangle
               =\sum_{S\in J}w_S\chi_S(x)\chi_S(y).
\end{equation}
Query the addresses in $S$, padding the sequence to length $k$ with the dummy address. We call a row $x$ an unresolved row if
some $y$ with $f(y)\ne f(x)$ satisfies $F_{xy}\ne0$. Form the evaluation matrix $X_{c,J}=(\chi_S(x))_{x\in D_c,S\in J}$ and denote its column space by $\operatorname{im}X_{c,J}$. We require
\begin{equation}\label{loc:criterion}
 e_x\in\operatorname{im}X_{c,J}\quad (c\in f(D),\ x\text{ an unresolved row in }D_c).
\end{equation}
Here $e_x$ has a one at row $x$ and zeros at all other rows of $D_c$.
Thus a linear combination of the selected characters must single out $x$
within its own label class. Its values on the other classes are unrestricted.

For example, label $11$ by one and the other three two-bit strings by zero.
Give the characters $1$ and $\chi_{\{1\}}$ equal weight. Then $F_{xy}$
equals one when the first bits agree and zero otherwise. Among pairs of differently labelled rows, only $10$ and $11$ have nonzero inner product. Among the rows labelled zero,
$(1-\chi_{\{1\}})/2$ singles out $10$. Among the rows labelled one, the constant
column singles out $11$. The evaluation matrix has identical rows for inputs $00$ and $01$. Their states are both orthogonal to the state for $11$, so condition~\eqref{loc:criterion}
requires no separate indicators for these rows. For the width bound, we minimize the degree over choices of supplied characters and positive weights. Within each class, the characters must span the indicators of the rows these weights leave unresolved.

\begin{proposition}[Additive interval from interpolation on unresolved rows]\label{loc:interval}
Suppose that, for each label class $D_c$, the restrictions to $D_c$ of
the characters in $\mathcal J$ of degree at most $t$ span $\mathbb R^{D_c}$.
Let $k_*$ be the least integer $k$ for which some nonempty
$J\subseteq\{S\in\mathcal J:|S|\le k\}$ and positive weights
$(w_S)_{S\in J}$ summing to one satisfy \eqref{loc:criterion}.
A deterministic algorithm in the classical bit model computes $k_*$
and integers $L,U$ such that $L\le Q_E(f)\le U$ and $U-L\le k_*+1\le t+1$.
Its running time is polynomial in the total bit length of the labelled table and the supplied character list. With the label classes already indexed, it is polynomial in $n,M,|\mathcal J|$. If weights supported on sets of size at most $k$ leave no unresolved rows, the parallel queries already give $Q_E(f)\le k$. The existence of such weights can also be tested in polynomial time.
\end{proposition}

When the parallel states already separate some differently labelled rows, the degree needed for the unresolved rows can be smaller than the interpolation degree of entire classes.

For fixed weights, the class Gram matrix has a positive lower bound on the span of the unresolved row indicators. Every between-class correction is supported on that span, so the final query in Lemma~\ref{pt:repair} can be applied there. For each trial $k$, linear programs remove characters that must receive zero weight and find rational weights on the surviving support. Appendix~\ref{supp:unresolved} proves that this procedure finds $k_*$ and bounds the bit length of the required error tolerance.

When all characters of degree at most $k$ are available, varying the nonnegative weights in~\eqref{loc:character-states} gives the Gram matrix of every state family obtainable with $k$ parallel phase queries.
Group address sequences by the set $S$ of input coordinates occurring an odd number
of times. All sequences in a group acquire the phase $\chi_S(x)$.
State components from different groups lie in orthogonal address subspaces. For each group, the squared norm of its state component gives the weight $w_S$. A final input-independent unitary preserves this Gram matrix. Montanaro, Jozsa and Mitchison~\cite{MJM} used the Fourier structure of nonadaptive queries to characterize the exact nonadaptive query complexity of symmetric total Boolean functions. Here the parallel queries prepare an auxiliary state within a sequential algorithm.
The interpolation and orthogonality programs in Appendix~\ref{supp:unresolved} admit rational witnesses whenever real solutions exist. For growing $k$, the running time depends on
the size of the supplied character list.

\begin{example}[Constant width with growing interpolation degree]\label{loc:family}
For $m\ge3$ take $m$ pairs of input bits $(a_i,b_i)$. Give $0^{2m}$
output one. The rows labelled zero are the $m$ rows $u_j$ with pair $j$
equal to $11$ and all other pairs equal to $00$, together with all $2^m$
rows satisfying $b_i=1-a_i$ for every $i$. If the allowed characters include all one-coordinate characters and, for each label class, a set of characters of degree at most $m$ whose restrictions form a basis on that class, then $t=m$ in Main Theorem~\ref{pt:interval} and $k_*=1$ in Proposition~\ref{loc:interval}.
Indeed, on the $2^m$ complementary-pair rows every character of degree
less than $m$ restricts to a sign times a Walsh character of degree less than $m$
in the $a_i$. Each such character omits at least one free bit. Flipping that bit leaves the character unchanged and reverses full parity, so their inner product is zero. The span of these lower-degree characters therefore omits full parity. This gives $t\ge m$, while the size bound in
Main Theorem~\ref{pt:interval} gives $t\le\lfloor\log_2(2^m+m)\rfloor=m$.

Give the $2m$ one-coordinate characters equal weights. The state of every row with complementary bits in each pair is orthogonal to the state for $0^{2m}$. On the remaining rows $u_j$ labelled zero,
the $m$ functions $(\chi_{\{a_i\}}+\chi_{\{b_i\}})/2$ form the matrix
$\mathbf1\mathbf1^\top-2I$, whose eigenvalues are $m-2$ and $-2$.
These functions vanish on the complementary-pair rows, so their span
contains the coordinate indicators of all $u_j$ among the rows labelled zero. In the class with the single row labelled one, every character spans the required
indicator. Degree zero fails because it leaves every differently labelled pair unresolved and spans only constant vectors on the rows labelled zero.
Main Theorem~\ref{pt:interval} now bounds $U-L$ by $m+1$, and Proposition~\ref{loc:interval} improves the bound to $2$. The refined interval therefore contains at most three integers, independently of $m$.

The exact query complexity grows with $m$. Restrict the table to rows whose bits agree
within every pair. On this restriction a query to either bit of pair $j$ can be simulated by one query to bit $j$ of an $m$-bit string of weight zero or one. For an exact $T$-query algorithm on this promise, let $p_{rj}$ be
the probability of address $j$ just before query $r$ on the all-zero input.
Compare the zero oracle with the oracle whose only one is at $j$. A telescoping sum bounds the distance between the resulting final states by $2\sum_{r=1}^T\sqrt{p_{rj}}$. The two inputs have different outputs, so exactness makes their final states orthogonal and their distance $\sqrt2$.
Squaring, applying Cauchy\textendash{}Schwarz and summing over $j$ gives
$2m\le4T\sum_{r,j}p_{rj}\le4T^2$. In particular
$Q_E(f)\ge\lceil\sqrt{m/2}\rceil$.

For example, the eight-bit table ($m=4$) has $Q_E(f)=2$. The preceding
lower bound gives two. For the upper bound, start in a uniform superposition over the four pair indices and the two addresses within each pair. After one query,
measure the second register in the basis of symmetric and antisymmetric superpositions of the two addresses.
Every complementary-pair row gives the antisymmetric result and hence
output zero. On all other rows the symmetric result leaves the pair-index
register in the uniform state with one sign reversed at $j$ for $u_j$,
or with all signs unchanged for the all-zero input. Reflection about the
uniform state sends the former vector exactly to $\lvert j\rangle$. Its four amplitudes before reflection are $-1/2,1/2,1/2,1/2$ in an
appropriate order, with mean $1/4$. The all-zero input leaves the register
uniform. Measure an index $i$ and read $a_i$ with one further query,
using the dummy address as a phase reference. The observed bit is one on every $u_j$ and zero on $0^8$, so this branch outputs $1-a_i$.
\label{exend:loc:family}\end{example}

\subsection{Extension to block-weight tables}\label{struct:5-1}
\label{orb:section}

Suppose the $N$ input bits are divided into $b$ blocks of sizes
$n_1,\ldots,n_b\geq1$, and write
$w(x)=(|x^{(1)}|,\ldots,|x^{(b)}|)$, where $x^{(j)}$ is the substring in block $j$. Its weight is the number of ones in that block. The block sizes satisfy $N=\sum_{j=1}^b n_j$. The classical algorithm receives a list of $m$ distinct weight vectors $w$ with their labels. The layer indexed by $w$ consists of all strings with block-weight vector $w$. Let $D$ be the union of the corresponding layers and write $M=|D|$. Then
$M=\sum_w\prod_{k=1}^b\binom{n_k}{w_k}$, which can be exponential
in $N$ even for $m=1$. For example, the weight-$1$ layer of a three-bit block consists of the strings $100,010,001$. A constant label on this layer can be reported without a query. Identifying the unknown string requires distinguishing all three inputs. In the symmetric case of
a single block, the table may list any subset of the weights.

For fixed $b$ and $T$, the first algorithm \hyperref[pf:orb:fixed]{decides exactly} whether $T$ queries suffice for Boolean labels. For fixed $b$, the second computes an interval for $Q_E$ even when the query count grows with $N$. For a nonempty set $E$ of block-weight vectors, let $t_b(E)$ be the
least degree $d$ such that every real-valued function on $\{x:w(x)\in E\}$ has a polynomial interpolant of degree at most $d$ in the $N$ individual bits. Proposition~\ref{orb:interpolation} gives a formula for computing $t_b(E)$ directly from $E$. This degree, defined on individual bits, controls the interval width even when the input lists only block weights.

\Needspace{7\baselineskip}
\begin{theorem}[Algorithms for block-weight tables]\label{orb:algorithms}\label{orb:fixed}
\textup{(i) Fixed number of queries.} For a Boolean block-weight table and an integer $T\geq0$, there is a
deterministic algorithm deciding whether $Q_E\leq T$. It uses at most
$F(b,T)(m+1)\bigl(1+\log(N+1)+\log(m+1)\bigr)^C$ bit operations,
for a computable function $F$ and an absolute constant $C$. The decision is exact even when the semidefinite constraints have no strictly feasible solution.

\smallskip\noindent\phantomsection\label{orb:interval}\textup{(ii) Additive interval.} The empty weight list gives the interval $[0,0]$. For a nonempty list,
let $W_c$ be the set of listed block-weight vectors with label $c$, where $c$ ranges over the labels that occur.
There is a deterministic algorithm, using
$(N+1)^{O(b)}\operatorname{poly}(\text{list bit length})$ bit
operations, that returns integers $L\le Q_E\le U$ with $U-L\le 1+\max_c t_b(W_c)$.
The labels may belong to any finite set. For string identification on the domain specified by the same unlabelled weight list, the algorithm returns an interval of width at most one in the same time. Both algorithms group matrix entries into orbits under permutations within the blocks.
If $b=1$ and each label occurs only at weights in $[0,r]$ or only at
weights in $[N-r,N]$ (the choice of end may depend on the label),
the width for the labelled task is at most $r+1$, for $0\le r\le N/2$.
\end{theorem}

To compare the two running-time bounds, consider a single block of size $N=2^k$ with two listed weights and Boolean labels. The block size takes $k+1$ binary digits.
For fixed $T$, Theorem~\ref{orb:fixed}\textup{(i)} gives a polynomial bound in
$k+1$. Theorem~\ref{orb:interval}\textup{(ii)} allows the number of queries to grow with $N$ and gives
a polynomial bound in $2^k$ on the same list. If the list contains all $N+1$ weights, the latter bound is polynomial in the list length as well.

For part~\textup{(i)}, average the Gram matrices of the Walsh coefficients over permutations within each block. For fixed $b,T$ the resulting positive semidefinite constraints reduce to a real feasibility problem with bounded numbers of variables and constraints after the label equalities are reduced to a basis. For part~\textup{(ii)}, interpolation on the layers provides the auxiliary characters, and an eigenvalue bound on each label class controls the precision needed for the final correction. Appendix~\ref{struct:5-2} proves part~\textup{(i)}. For part~\textup{(ii)}, Appendix~\ref{struct:5-3} gives the interpolation formula and Appendix~\ref{struct:5-4} proves the interval and bit-complexity bounds.

\begin{example}[Identification on a central layer]\label{orb:parity}
On any domain $D$ of fixed Hamming-weight parity, choose a subset
of minimum size from each pair of complementary index sets, breaking
ties arbitrarily. Prepare their uniform character superposition in
$\lfloor N/2\rfloor$ queries. For distinct $x,y\in D$, the string $x\oplus y$ has even Hamming weight. A character and its complementary character therefore agree on $x\oplus y$. The inner product of the two query states equals the average of all characters on this nonzero string, which is zero. This is the known-parity interrogation
algorithm of Copeland and Pommersheim for the even-parity class~\cite[Sec.~4]{CP}. For $N\ge1$, flipping a fixed bit translates the odd-parity class to the even one. To simulate the known bit flip, change the sign at the query address of the flipped bit. Restrict the identification algorithm for the relevant parity class to $D$. For the lower bound, suppose a procedure identifies
$x\in D$ exactly in $q$ queries. Its normalized final states are
pairwise orthogonal. For each fixed $y\in D$, the inner product of the final state on $x$ with the final state on $y$ is the indicator of $x=y$ on $D$. This inner product has degree at most $q$ in $x$.
For a single layer $w=\lfloor N/2\rfloor$,
Proposition~\ref{orb:interpolation} gives $t_1(\{w\})=w$.
Thus identification on that layer takes exactly $\lfloor N/2\rfloor$
queries. Computing a single label shared by all strings on the same layer takes zero queries.
\label{exend:orb:parity}\end{example}

\subsection{Threshold decision for explicit string tables}\label{struct:9-1}\label{sec:scope}
For $T\ge n$, the answer is yes because reading all $n$ bits suffices. For $0\le T<n$, set $q=T$ and $e=0$ in \eqref{pt:sdp}. The resulting Gram matrix constraints characterize $Q_E(f)\le T$~\cite[Theorem~1]{BSS}. A certificate $e_T\le\eta$ from Lemma~\ref{pt:test} permits positive error. Given an explicit table of strings with labels in a finite set and a nonnegative integer $T$ in binary, can a deterministic algorithm decide $Q_E(f)\le T$ exactly in time polynomial in their combined bit length? The hardness result in Section~\ref{bar:section} concerns weight circuits, whose expansion into explicit string tables can increase the description length exponentially.

For string identification on a nonempty affine subspace $D=a+V$ of $\mathbb F_2^n$, the threshold can be tested in polynomial time even when $T$ is part of the input. Translation by $a$ changes the oracle by known phases. On $V$, address $i$ acts by the character $v\mapsto(-1)^{v_i}$, and the dummy address acts trivially. By the group-oracle discrimination criterion of Copeland and Pommersheim~\cite[Theorem~4.2]{CP}, $T$ queries suffice exactly when every linear functional on $V$ is a sum of at most $T$ coordinate functionals $v\mapsto v_i$. Breadth-first search from zero in the dual space $V^*$, adding one coordinate functional per edge, computes $Q_E(f)$ as the largest distance from zero. The graph has $|D|$ vertices and can be constructed from a basis of $V$ obtained from the table.

The same distances also decide the threshold for certain repeated labels. Suppose that after translation the label classes are the distinct cosets of one subspace $H\le V$. Group the functionals in $V^*$ by their restrictions to $H$. In each group, record the greatest distance of any member from zero. By the coset-identification criterion~\cite[Theorem~5.9]{CP}, $T$ queries suffice exactly when there is a character of $H$ whose extensions to $V$ are all products of at most $T$ address characters. Hence $Q_E(f)$ is the minimum of these maxima. The subspace $H$ is the translated label class containing zero, so the grouping can also be computed from the explicit table.

For a general string identification table, if the interval contains two consecutive integers and the proposed query count grows with the list, can one determine in polynomial time which integer equals $Q_E$? When labels repeat, under which structural conditions can one efficiently decide whether the exact query complexity equals the lower endpoint of the computed interval?

\section{Exact query complexity and bounded exact degree on weight tables}\label{struct:7-1}\label{sym:section}\label{sec:symbridge}

Let $W\subseteq\{0,\ldots,n\}$ be the set of promised Hamming weights, with a label $y_w\in\{0,1\}$ at each $w\in W$. The promise contains every string of each such weight. The bounded exact degree $d$ is the minimum degree of a real polynomial $P$ such that $P(w)=y_w$ for every $w\in W$ and $0\le P(j)\le1$ at every integer $j\in[0,n]$. Set $d=0$ for the empty promise or when all labels agree. Otherwise $1\le d\le n$, since extending the labels to all $n+1$ weights and interpolating gives a feasible polynomial of degree at most $n$. We impose the range constraint at unpromised integer weights because quantum acceptance probabilities must be valid on every input.

For a symmetric promise, the bounded exact degree equals the bounded multilinear representation degree defined in~\cite[preprint, Definition~2.3]{PYY}. Averaging a multilinear representation over each layer gives a univariate polynomial of no higher degree. Conversely, substitute $w=\sum_i x_i$ in $P$ and replace each positive power of $x_i$ by $x_i$. This gives a multilinear polynomial with the same values on the Boolean cube and no increase in degree. The two degree parameters in this paper answer different interpolation questions. In Main Theorem~\ref{pt:interval}, $t$ is the largest degree needed to interpolate arbitrary values within any one label class. For the bounded exact degree, a single polynomial must match all prescribed labels and satisfy the range constraint at every integer weight.

\Needspace{9\baselineskip}
\begin{mainresult}[Exact quantum query complexity and bounded exact degree]\label{sym:degree}
In the sequential phase-query model with a dummy address, the exact query complexity satisfies $\lceil d/2\rceil\le Q_E(f)\le\min\{n,2^{28}d\}$. If $d^2\le n/2$, one may take the upper bound $\min\{n,\lceil3d/2\rceil\}$.
From the $|W|$ listed weights and their labels, a deterministic algorithm computes $d$ and hence the endpoints using a number of bit operations polynomial in $|W|,d,\log(n+1)$.
\end{mainresult}

A scan detects empty and constant tables. In both cases $d=Q_E(f)=0$, including when $n=0$. For the remaining tables, $n\ge1$ and $1\le d\le n$. \phantomsection\label{grid:lower}For the lower bound, a phase query multiplies an amplitude by $1-2x_i$ at address $i$. A fixed unitary forms linear combinations of the amplitudes, so after $T$ queries each amplitude has degree at most $T$. On the Boolean cube one may use $x_i^2=x_i$. Taking squared moduli and summing gives an acceptance probability of degree at most $2T$~\cite{bbcmdw}. For a uniformly random string of weight $w$, the bits at the $r$ distinct positions in a multilinear monomial are all one with probability $\binom{w}{r}/\binom{n}{r}$. Thus averaging over a layer gives a polynomial in $w$ of degree at most $2T$. It satisfies the constraints defining $d$, so $d\le 2T$.\label{grid:lowerend}

For example, the five-bit total function $\mathrm{EXACT}^{5}_{3,4}$ accepts weights three and four. Its six labels are $(0,0,0,1,1,0)$. Their fifth forward difference at zero is $5$, so $d=5$ and Main Theorem~\ref{sym:degree} gives $[3,5]$. The four-query algorithm of Ambainis, Iraids and Nagaj~\cite{AIN} for $\mathrm{EXACT}^{7}_{3,4}$ applies after padding the five-bit input with two zeros. Xu et al.~\cite{XuFive} excluded three queries by a rational dual certificate, giving the exact value $Q_E=4$.

For a nonconstant table, the bounded exact degree estimates the query complexity to within a constant factor. To see where the linear upper bound matters, take a feasible polynomial $P$ of degree $d$. Then $P(w)(P(w)-1)$ is a nonzero polynomial vanishing at each promised weight, so $|W|\le 2d$. If $|W|\ge cn$ for a fixed $c>0$, reading all $n$ bits already gives $Q_E(f)\le 2d/c$. The upper bound in Main Theorem~\ref{sym:degree} also applies when the promised weights form a vanishing fraction of all layers.

The upper bound uses Lemma~\ref{sym:realize}, which requires the polynomial to take values in $[0,1]$ throughout $[0,n]$. Imposing this constraint only at integer weights does not suffice. For example, when $n=2$ and $y_0=0$, $y_1=1$, the polynomial $P(w)=w(3-w)/2$ takes the values $0,1,1$ at the three integers but has $P(3/2)=9/8$. For a nonconstant promise, the \hyperref[grid:simple]{upper-bound proof} splits according to $\tau=d^2/n$. Table~\ref{tab:degree-branches} summarizes the cases for a feasible polynomial $P$ of degree $d$. When $\tau>1/2$, set $m=\lfloor\sqrt{n/(2^{44}\tau)}\rfloor$. For $m\ge4$, put $\ell=n/m^2$ and $k=\lceil4\ell\rceil$.

\begin{center}\begin{minipage}{\linewidth}\small
\captionof{table}{Branches of the query upper bound for a nonconstant promise.}\label{tab:degree-branches}\smallskip
\renewcommand{\arraystretch}{1.15}\setlength{\tabcolsep}{4pt}
\begin{tabular}{@{}>{\raggedright\arraybackslash}p{.21\linewidth}>{\raggedright\arraybackslash}p{.48\linewidth}>{\raggedright\arraybackslash}p{.24\linewidth}@{}}
\toprule Case & Computation on promised weights & Cost or degree \\
\midrule
$\tau\le1/2$ & Compress $2P-1$ by the cubic $C$ on the entire promise (Lemmas~\ref{sym:mesh} and~\ref{sym:realize}). & $\lceil3d/2\rceil$ queries \\
$\tau>1/2$, $m<4$ & Read the input and look up its weight. & $n<4\cdot2^{22}d$ queries \\
$\tau>1/2$, $m\ge4$ & Search and test at both ends. Every continuing promised input has $k<w<n-k$ (Lemma~\ref{sym:peel}). & $40000d+12\sqrt{nk}$ queries \\
Same branch, interior & Correct at the left and right ends using Lemma~\ref{sym:cutoff}. Both updates preserve all remaining labels. Compress and apply Lemma~\ref{sym:realize}. & $\deg P_*\le351d$, at most $10706d$ further queries \\
\bottomrule\end{tabular}
\end{minipage}\end{center}

\subsection{Polynomial realization and bounds between integer weights}\label{struct:7-2}

\begin{lemma}[Polynomial realization in weight coordinates, {\cite[Lemma~3.2]{xulwz}}]\label{sym:realize}
Let $n,T$ be nonnegative integers. If a real polynomial $B$ of degree at most $2T$ satisfies $0\le B(w)\le1$ for every real $w\in[0,n]$, then a phase-query algorithm with dummy address zero accepts each $x\in\{0,1\}^n$ with probability $B(|x|)$ using at most $T$ queries.
\end{lemma}
For $n\ge1$, set $p(u)=B(nu)$. Then $\deg p\le2T$ and $0\le p(u)\le1$ for all $u\in[0,1]$. The cited lemma gives acceptance probability $p(|x|/n)=B(|x|)$. For $n=0$, a fixed measurement accepts the unique input with probability $B(0)$ using no queries. At each promised weight where $B$ matches the Boolean label, the output is exact.

\phantomsection\label{sec:between-weights}For the bounds between consecutive weights, write $\|S\|=\max_{0\le v\le n}|S(v)|$, taking the maximum over real $v$. Derivative estimates control the difference between $S(v)$ and its value at the nearest integer.
Coppersmith and Rivlin~\cite{CR} studied how large a polynomial bounded at equally spaced nodes can become between those nodes. Here we need explicit bounds both near the endpoints and in the interior.
We use the Markov brothers' inequalities and Bernstein's inequality~\cite[Ch.~5, Secs.~5.1--5.2]{BorweinErdelyi} in the forms
\begin{equation}\label{sym:derivative-bounds}
 \|S^{(k)}\|\le \left(\frac2n\right)^k
       \frac{D^{2k}}{(2k-1)!!}\|S\|,\qquad
 |S'(v)|\le\frac{D\|S\|}{\sqrt{v(n-v)}}\quad(0<v<n)
\end{equation}
for polynomials of degree at most $D$ and $1\le k\le D$. Here $(2k-1)!!$ is the product of the odd integers from $1$ to $2k-1$. In the sharp order-$k$ bound, replace each factor $D^2-j^2$ by $D^2$ to obtain the first inequality.
We also need a bounded polynomial factor that introduces a prescribed zero while preserving the value at weight zero. For the Chebyshev polynomial $T_m(\cos u)=\cos(mu)$, define
\begin{equation}\label{sym:anchor-factor}
 H_a(w)=\frac{1+T_m\!\left(1-\frac{w}{a}(1-\cos(\pi/m))\right)}2,\qquad
 m=\left\lceil\frac{\pi}{2\arcsin\sqrt{a/n}}\right\rceil,\qquad 0<a\le n.
\end{equation}
The choice of $m$ gives $1-\cos(\pi/m)\le2a/n$, so the argument of $T_m$ stays in $[-1,1]$ for $0\le w\le n$. Thus $0\le H_a\le1$, $H_a(0)=1$, $H_a(a)=0$, and $m\le3\sqrt{n/a}$.

We bound the polynomial at an interior real point using endpoint factors that preserve its value there.

\begin{lemma}[Bounds between integer weights]\label{sym:mesh}
Let $n\ge1$ be an integer and let $p$ have degree at most $d\ge1$, with $|p(j)|\le1$ at every integer
$0\le j\le n$. Write $\tau=d^2/n$ and $K=10^6$. If $\tau\le1/2$, then
$\|p\|\le2$. If $\tau\ge1/2$, then $|p(v)|\le2$ at every real point
with $\min(v,n-v)\ge K\tau$. When additionally $K\tau\le n/4$,
$\|p\|\le2\exp(3000\tau)$.
\end{lemma}
The low-degree bound of two holds throughout the interval. In the second regime, the proof first bounds the polynomial in the interior, then extrapolates to the full interval under the additional hypothesis.
\begin{proof}\phantomsection\label{pf:sym:mesh}
For $\tau\le1/2$, compare a maximizer of the polynomial's absolute value on the weight interval with its nearest integer.
Their distance is at most $1/2$, so the first bound in~\eqref{sym:derivative-bounds} with $k=1$ gives $\|p\|\le1+\tau\|p\|$.
For the second assertion fix $v$ and $b=\min(v,n-v)\ge K\tau$. The factors $1-H_v(w)$ and $1-H_{n-v}(n-w)$ both equal one at $v$. The first vanishes at $0$ and the second at $n$. Their degrees sum to at most $6\sqrt{n/b}$.
Put $k=\lceil128\tau\rceil\le130\tau$. Multiplying $p$ by the $k$th power of each factor gives a polynomial $S$.
Its degree is at most $D=d+6k\sqrt{n/b}\le2d$. It has a zero of multiplicity at least $k$ at each endpoint, and $|S(j)|\le1$ at each integer in the interval.

If $S\ne0$, take $y$ where $|S(y)|=\|S\|$ and put $u=\min(y,n-y)$. The endpoint zeros force this maximizer away from both ends.
Taylor's formula at the nearer endpoint, the order-$k$ bound in~\eqref{sym:derivative-bounds}
and $k!(2k-1)!!=(2k)!/2^k$ give
\begin{equation}\label{sym:taylor-distance}
 1\le\frac{(4D^2u/n)^k}{(2k)!},
 \qquad u\ge\frac{nk^2}{e^2D^2}\ge512\tau\ge128D^2/n.
\end{equation}
Here $(2k)!\ge(2k/e)^{2k}$ and $e^2<8$.
In particular $u\ge256$. From $y$ to its nearest integer,
$z(n-z)\ge nu/4$ throughout the segment. The Bernstein bound in~\eqref{sym:derivative-bounds} and the length bound $1/2$ imply
$\|S\|\le1+D\|S\|/\sqrt{nu}\le1+\|S\|/2$.
Thus $|p(v)|=|S(v)|\le2$, with both values zero when the auxiliary polynomial vanishes identically.

Put $a=K\tau\le n/4$. The affine coordinate $(2w-n)/(n-2a)$ maps $[a,n-a]$ onto $[-1,1]$. The images of $0$ and $n$ have absolute value $(1-2a/n)^{-1}\le1+4a/n$. The extremal property of the Chebyshev polynomial then gives $\|p\|\le2T_d((1-2a/n)^{-1})$.
Suppose a polynomial satisfying the stated degree bound is bounded by one on $[-1,1]$ but exceeds $|T_d|$ in magnitude at an exterior point. Rescale it to match the Chebyshev polynomial there. The difference would then have at least $d$ further zeros by alternation at the $d+1$ extrema of $T_d$. Thus $\|p\|\le2\exp(d\sqrt{8a/n})\le2\exp(3000\tau)$.
\label{pfend:sym:mesh}\end{proof}

The cubic $C(z)=(3z-z^3)/2$ fixes $\pm1$ and maps $[-2,2]$ into $[-1,1]$.
For odd $m$, define
\begin{equation}\label{sym:chebyshev-compression}
 C_m(z)=(-1)^{(m-1)/2}T_m\big(z\sin(\pi/(2m))\big).
\end{equation}
If $B\sin(\pi/(2m))\le1$, this polynomial maps $[-B,B]$ into $[-1,1]$ and satisfies $C_m(1)=1$ and $C_m(-1)=-1$. Both facts follow from the cosine formula for $T_m$.

\phantomsection\label{struct:7-4}\label{grid:simple}Choose a feasible polynomial $P$ of minimum degree $d$. If $\tau=d^2/n\le1/2$, apply
Lemma~\ref{sym:mesh} to $2P-1$. The polynomial $[1+C(2P-1)]/2$
takes values in $[0,1]$ on the entire real interval and matches the prescribed labels at the promised weights. By Lemma~\ref{sym:realize}, at most $\lceil3d/2\rceil$ queries suffice to realize this acceptance probability.

\subsection{Exact endpoint tests and polynomial correction}\label{struct:7-3}

The endpoint test distinguishes a given endpoint from every listed weight with the opposite label. After searching for positions containing ones, the outer-layer procedure uses this test to certify a label. The test and the later polynomial correction share the following factorization.
A real polynomial $U$ with $U(0)=1$ factors as $\prod_r(1-w/r)$.
For each pair of nonreal conjugate roots, replace the product of their factors by $(1-w\operatorname{Re}(1/r))^2$. This subtracts the nonnegative term $w^2\operatorname{Im}(1/r)^2$ from that product. Any factor of the form $1-aw$ with $a\le0$ has magnitude at least one for $w\ge0$ and may be deleted.
The remaining product has only positive real roots and still equals one at zero. It retains every original positive real root, and its magnitude on $[0,n]$ never exceeds that of the original polynomial. For the endpoint test, retaining the positive roots preserves the zeros at all listed weights that the algorithm must reject.

\begin{lemma}[Exact discrimination of weight zero from a set of positive weights]\label{sym:single}
Let the listed weights be exactly $\{0\}\cup Z$, where
$\varnothing\ne Z\subseteq\{1,\ldots,n\}$. Give weight zero label one and every
weight in $Z$ label zero. If a real polynomial of degree at most $d$
matches the labels and takes values in $[0,1]$ at every integer weight, an exact algorithm distinguishes the two labels using at most $20000d$ queries.
\end{lemma}
For this promise, suppose a real polynomial equals one at zero, vanishes on $Z$ and is bounded in modulus by one on the entire real interval $[0,n]$. After interchanging the two output labels, we obtain an exact test whose query count is at most the degree of this polynomial~\cite[Lemma~3.3, part~2]{xulwz}. We construct such a polynomial from the integer-grid hypothesis.
\begin{proof}\phantomsection\label{pf:sym:single}
We may replace $d$ by the least feasible degree. Choose a feasible polynomial $P$ of that degree and modify its factors as above to obtain $p$ with positive real roots. Then $p(0)=1$, $p|_Z=0$, and
$|p(j)|\le1$ at the integers. If $\tau=d^2/n\le1/2$,
Lemma~\ref{sym:mesh} gives $\|p\|\le2$. By Lemma~\ref{sym:realize}, the polynomial
$C(p)^2$ gives an exact algorithm using at most $3d$ queries.
If $d\ge n/2000$, querying all $n$ bits suffices.
The remaining case has $\tau>1/2$ and $d<n/2000$. Put $b=\lceil K\tau\rceil$
and delete from $p$ the factors whose positive roots are at most $b$.
The remaining product $R$ satisfies $|R|\le1$ on $[0,2b]\cap[0,n]$,
since its roots exceed $b$. For $w\ge2b$, each deleted factor has magnitude at least one. The two estimates bound the magnitude of $R$ by one on the entire grid.

Set $h=\lceil128\tau\rceil\le130\tau$ and $S(w)=R(w)(1-w/n)^h$.
Since $h\le130d^2/n<d$, the degree of the resulting polynomial is at most $2d$.
If $\|S\|>1$, let $y$ be a point where this norm is attained. Then $y>2b$.
Applying the Taylor estimate~\eqref{sym:taylor-distance} at the endpoint $n$ with multiplicity $h$ gives $n-y\ge512\tau$. Also $y>2b\ge512\tau$. Comparing $S(y)$ with its value at the nearest integer as in Lemma~\ref{sym:mesh} gives $\|S\|\le2$.
Impose each required zero $a\in Z\cap[1,b]$ by multiplying $S$ by
$H_a$ from \eqref{sym:anchor-factor}. The product $V$ remains bounded
by two, equals one at zero, and vanishes on $Z$. The added factors have total degree at most $3\sqrt n\sum_{a=1}^{b}a^{-1/2}\le6\sqrt{nb}$, giving $\deg V\le2d+6\sqrt{nb}$. Since $b\le(K+2)\tau$, Lemma~\ref{sym:realize} gives an algorithm with acceptance probability $C(V)^2$ using at most
$3(2d+6\sqrt{nb})\le20000d$ queries.
\label{pfend:sym:single}\end{proof}

Counting the verified ones gives a candidate weight. If the candidate weight is listed, an endpoint test can certify its label before the algorithm handles the interior. The degree parameter in the following bound is the bounded exact degree of the full table.

\begin{lemma}[Reducing the promise to its interior weights]\label{sym:peel}
For an integer $1\le k\le n$, let $f_{\rm mid}$ be the restriction of $f$ to the promised weights $k<w<n-k$. Then
\begin{equation}\label{sym:outer-layer-cost}
 Q_E(f)\le Q_E(f_{\rm mid})+40000d+12\sqrt{nk}.
\end{equation}
\end{lemma}
Every continuing branch on a promised input satisfies the interior promise.
\begin{proof}\phantomsection\label{pf:sym:peel}
If exactly $j$ ones remain, at most $3\sqrt{n/j}$ queries suffice to find and verify the position of one of them. To see this,
put $\theta=\arcsin\sqrt{j/n}$ and $v=\lceil\pi/(4\theta)-1/2\rceil$. Assign squared amplitude $\sin^2(\pi/(4v+2))/(j/n)$ to the uniform superposition over input addresses and assign the remaining probability to the dummy address. This ratio lies in $[0,1]$ because $\pi/(4v+2)\le\theta$. If exactly $j$ ones remain, the initial angle is $\pi/(4v+2)$ and its squared sine is the success probability. After $v$ Grover iterations this angle is $\pi/2$ by exact amplitude amplification~\cite[Sec.~2]{bhmt}. Including one query to verify the candidate gives $v+1\le\pi/(4\theta)+3/2<3\sqrt{n/j}$.
Queries to previously found positions can be routed through the dummy address, so the denominator remains $n$. Even when the actual count differs from $j$, we record only previously unrecorded positions verified to contain a one.

For $j=k,k-1,\ldots,1$, run one such search per round. Record only newly verified positions containing a one, and proceed to the next round even if the search fails. If the actual weight $w$
is at most $k$, then at the start of the round with parameter $j$ at most $j$ ones remain. If exactly $j$ remain, the search succeeds with certainty. Otherwise, at most $j-1$ ones remain at the start of the round. Thus the final
verified count $s$ equals $w$ whenever $w\le k$, and $s\le w$ on every input.
If $s$ is a listed weight, remove the verified positions and test the remaining $n-s$ bits. The test accepts weight zero and rejects weight $w'-s$ for each listed $w'>s$ with label $1-y_s$.
Choose a feasible polynomial $P$ of degree $d$. Either $P(s+u)$ or $1-P(s+u)$ matches these test labels and lies in $[0,1]$ for $u=0,\ldots,n-s$. If there are no weights to reject, return
$y_s$ immediately. Otherwise apply Lemma~\ref{sym:single} and return $y_s$
on acceptance. Acceptance certifies the original label even when the weight of the remaining string falls outside the test promise. Indeed, the test rejects every remaining string from an input with the opposite original label. If $w\le k$ is promised, then $s=w$ and the algorithm returns $y_w$ at this stage.

The searches use at most $3\sqrt n\sum_{j=1}^k j^{-1/2}\le6\sqrt{nk}$
queries. Apply the reflected procedure on a fresh work register to handle $w\ge n-k$. A phase query marking the zeros uses one call to $O_x$ followed by a phase flip on every input address $1,\ldots,n$. This leaves the dummy address fixed. Any branch that continues on a promised input now has $k<w<n-k$, so running an exact algorithm for $f_{\rm mid}$ proves the bound.
\label{pfend:sym:peel}\end{proof}

Now suppose $\tau=d^2/n>1/2$ and choose a feasible polynomial $P$ of minimum degree $d$. Put $A=2^{44}$ and
$m=\lfloor\sqrt{n/(A\tau)}\rfloor$. If $m<4$, then $n<4\sqrt A\,d$,
so querying all bits gives the stated upper bound. In the remaining case $m\ge4$, set $\ell=n/m^2$.
Then
\begin{equation}\label{sym:parameters}
 A\tau\le \ell\le4A\tau,\qquad 4\ell\le n/4,\qquad
 d/m=\sqrt{\ell\tau}\ge 2^{22}\tau,\qquad K\tau\le n/4 .
\end{equation}
Set $k=\lceil4\ell\rceil$ and handle the outer weights $w\le k$ and $w\ge n-k$
by Lemma~\ref{sym:peel}. It remains to compute the function exactly on the promised interior weights. Consider the polynomial $c+(P-c)(1-H)$ for $c\in\{0,1\}$. It preserves the value $c$ wherever $P=c$ and the value $1-c$ wherever $P=1-c$ and $H=0$. Taking $H$ close to one near the left endpoint also bounds the deviation from $c$ there. We construct the left-end correction with these properties and obtain the right-end correction by reflection.

\begin{lemma}[Endpoint correction]\label{sym:cutoff}
Choose $U\in\{P,1-P\}$ so that $U(0)\ge1/2$.
In the case $d^2/n>1/2$, with $m\ge4$ and $\ell=n/m^2$ as in the derivation of \eqref{sym:parameters}, there is a real polynomial $H$ of degree
at most $175d$ satisfying
\begin{equation}\label{sym:correction-bounds}
 \begin{aligned}
   \|H\|&\le1, & |1-H(w)|&\le e^{-3003\tau} && (0\le w\le K\tau),\\
   && H(b)&=0 && (4\ell<b\le n,\ U(b)=0).
 \end{aligned}
\end{equation}
\end{lemma}
The prescribed zeros protect the interior labels that the update could change. Near the endpoint, the bound on the multiplier controls how far the updated value can lie from the chosen label.
\begin{proof}\phantomsection\label{pf:sym:cutoff}
Apply the factorization used for the endpoint test to $U(w)/U(0)$ to obtain a product with positive real roots. Delete all factors with roots $r\le4\ell$ and denote the remaining product by $F$. It equals one at zero, keeps the required zeros above $4\ell$ and
has only roots $r>4\ell$. For $8\ell\le w\le n$ all newly deleted factors have
magnitude at least one. For $0\le w\le8\ell$, each retained factor has magnitude
at most one. Thus $|F(j)|\le2$ for every integer $0\le j\le n$. Applying Lemma~\ref{sym:mesh}
to $F/2$ with the same upper degree bound $d$ yields
$\|F\|\le4e^{3000\tau}$. Chebyshev extrapolation from $[0,n]$ to $-\ell$
and $\operatorname{arcosh}(1+2\ell/n)\le2/m$ give
$F(-\ell)\le4e^{3000\tau+2d/m}$. Since $(1-u)^{-1}\le(1+u)^2$ for
$0\le u\le1/4$, multiplying this inequality over the roots with $u=\ell/r$
gives $0<F(\ell)^{-1}\le F(-\ell)^2$. The preceding extrapolation bound
gives $F(-\ell)^2\le16e^{6000\tau+4d/m}$.

For each real $w\in[0,n]$, write $w=n\sin^2(\theta/2)$ with $0\le\theta\le\pi$. The normalized Fej\'er kernel is
\begin{equation}\label{sym:fejer-kernel}
 J(w)=\left(\frac{\sin(m\theta/2)}{m\sin(\theta/2)}\right)^2
      =\frac{1-T_m(1-2w/n)}{2m^2w/n},\qquad J(0)=1.
\end{equation}
It is a polynomial of degree $m-1$. Its distinct roots in $(0,n)$ are the values
$n\sin^2(j\pi/m)$ for $1\le j<m/2$, each with multiplicity two. When $m$ is even, $n$ is also a simple root. These zeros account for the full degree. The smallest positive zero
is at least $4\ell$, since $\sin(\pi/m)\ge2/m$. The geometric-sum representation gives $0\le J(w)\le1$. In
\eqref{sym:fejer-kernel} the squared sine in the numerator is at most one
and the squared denominator is $w/\ell$, so $J(w)\le\ell/w$ for $0<w\le n$.
Also $J(\ell)=\sin^2(m\arcsin(1/m))\ge1/2$, because
$1\le m\arcsin(1/m)\le\pi/3$ for $m\ge4$.

The factor $F$ supplies the required zeros. Multiplying it by a power of the kernel $J$ controls growth away from the left endpoint, but the product can vary near zero. Multiply this product by a Taylor polynomial for its reciprocal to keep the correction close to one near zero and preserve the zeros above $4\ell$.
Put $s=\lceil20(1+d/m)\rceil$, $h=8s$ and $E=FJ^h$.
Expand $1/E=\sum_{i\ge0}a_iw^i$ at zero. Expanding the reciprocal of each positive-root factor as a geometric series shows that each coefficient $a_i$ is nonnegative.
The series converges for $|w|<4\ell$. The polynomial
$H(w)=E(w)\sum_{i=0}^{s-1}a_iw^i$ vanishes at the required zeros above $4\ell$, and $0\le H\le1$ on $[0,4\ell)$, since the
partial reciprocal sum is at most the full sum. By continuity, the same bounds hold at $4\ell$.
The bounds on $\|F\|$ and $1/F(\ell)$ give
$\|F\|/F(\ell)\le64e^{9000\tau+4d/m}$. By \eqref{sym:parameters},
this upper bound is at most $e^s$.
For $4\ell\le w\le n$, the truncated reciprocal series is at most $(w/\ell)^{s-1}/E(\ell)$ because its coefficients are nonnegative. Hence $|H(w)|\le e^s 2^h(w/\ell)^{s-h}$.
As $h=8s$ and $w/\ell\ge4$, the right-hand side is at most
$e^s 2^{8s}4^{-7s}<1$.
For $0\le w\le K\tau$, we have $w/\ell\le K/A<2^{-24}$, and $0<E(w)\le1$.
The omitted tail gives $0\le 1-H(w)\le(w/\ell)^s/E(\ell)$.
Since $\|F\|\ge F(0)=1$ and $J(\ell)\ge1/2$, this is at most
$e^s2^{8s}2^{-24s}$. Finally, $s\ge20d/m\ge20\cdot2^{22}\tau$ makes
this bound at most $e^{-3003\tau}$.
For the degree bound, $ms\le20d+21m\le21d$ since $m/d\le1/(2^{22}\tau)$, and $s\le6d$ since $m\ge4$ and $d\ge21$ by \eqref{sym:parameters}.
Thus $\deg H\le d+8ms+s\le175d$.
\label{pfend:sym:cutoff}\end{proof}

\begin{proof}[Completion of the upper bound in Main Theorem~\ref{sym:degree}]\phantomsection\label{pf:sym:degree}
Write $H_L$ for the polynomial constructed at the left endpoint. Put $c_L=1$ when $U=P$ and
$c_L=0$ when $U=1-P$. Apply Lemma~\ref{sym:cutoff} independently
to the reflected polynomial $P(n-w)$ to obtain $H_R$ (as a function
of the original $w$) and a label $c_R$. Define
\begin{equation}\label{sym:corrected-polynomials}
 P_L=c_L+(P-c_L)(1-H_L),\qquad
 P_* =c_R+(P_L-c_R)(1-H_R).
\end{equation}
Fix a promised weight $w$ with $k<w<n-k$, where $k=\lceil4\ell\rceil$. If $P(w)=c_L$, the first update fixes $P(w)$. If $P(w)\ne c_L$, then $U(w)=0$ and $H_L(w)=0$. Hence $P_L(w)=P(w)$. The right correction was constructed from $P(n-w)$, so $H_R(w)=0$ whenever the original label differs from $c_R$. Where the label equals $c_R$, the second update fixes $P_L(w)=c_R$. Thus $P_*(w)=P(w)$ on the entire interior promise.

Lemma~\ref{sym:mesh} gives $|P|\le2e^{3000\tau}$ throughout $[0,n]$ and
$|P|\le2$ on $[K\tau,n-K\tau]$. Apply \eqref{sym:correction-bounds}
and its reflection to the two updates in \eqref{sym:corrected-polynomials}.
On $[0,K\tau]$ the left correction gives
$|P_L|\le1+(2e^{3000\tau}+1)e^{-3003\tau}\le4$, followed by
$|P_*|\le1+2(4+1)=11$. On $[K\tau,n-K\tau]$ the same estimates give $|P_L|\le7$ and
$|P_*|\le17$. On $[n-K\tau,n]$ we first have
$|P_L|\le3+4e^{3000\tau}$, then $|P_*|\le1+(4+4e^{3000\tau})e^{-3003\tau}\le9$.
Consequently $2P_*-1$ has norm at most $35$ and degree at most $351d$.
Use the polynomial $C_{61}$ from \eqref{sym:chebyshev-compression}, for which $35\sin(\pi/122)<1$.
By Lemma~\ref{sym:realize}, the polynomial $[1+C_{61}(2P_*-1)]/2$ gives an exact algorithm using at most
$\lceil61\cdot351d/2\rceil\le10706d$ queries on the interior promise.

The searches and endpoint tests together use at most $40000d+12\sqrt{n\lceil4\ell\rceil}$
queries by \eqref{sym:outer-layer-cost} with $k=\lceil4\ell\rceil$. As $\tau>1/2$ and $\ell\le4A\tau$,
$\lceil4\ell\rceil\le(16A+2)\tau$. The total number of queries is at most
$(40000+12\sqrt{16A+2}+10706)d<2^{28}d$. The cases $\tau\le1/2$ and $m<4$ satisfy the same bound.
\label{pfend:sym:degree}\end{proof}

\subsection{Computing the bounded exact degree}\label{struct:7-5}

Qiu and Zheng~\cite[Sec.~III, Lemma~6 and Theorem~1]{QZdegree} compute the degree by linear programming from a vector with one entry per weight. At zero error, their constraints give the bounded exact degree defined here. With only the promised weights listed and $n$ in binary, we test the same constraints without scanning all $n+1$ weights. The \hyperref[pf:sym:degree-2]{algorithm for computing $d$} uses exact linear programming. Its running time is polynomial in the numerical value of $d$ as well as in the bit length of the table. Example~\ref{sym:free} has just two listed weights but $d=\Theta(\sqrt n)$.

\begin{proof}[Bit complexity in Main Theorem~\ref{sym:degree}]\phantomsection\label{pf:sym:degree-2}
The number of integer weights, $n+1$, can be exponential in the binary length of $n$. For a trial degree $k\le n$, write the candidate polynomial in the binomial basis as
$B(w)=\sum_{i=0}^k c_i\binom{w}{i}$. The $|W|$ label equalities and
the $2(n+1)$ integer-grid inequalities describe a rational polytope.
Each defining row, together with its right-hand side, has encoding length
$O((k+1)^2\log(n+2))$. Every feasible coefficient vector satisfies
$|c_i|\le 2^i$. Indeed, the $i$th forward difference at zero is
$c_i=\sum_{j=0}^i(-1)^{i-j}\binom ij B(j)$, and $|B(j)|\le1$ on the grid.

Given candidate coefficients, a strong separation oracle either certifies that they satisfy all constraints or returns one they violate. Here the oracle runs in time polynomial in $|W|,k,\log(n+1)$ and the bit length of the candidate coefficients. Test the $|W|$ label equalities directly. To check the grid inequalities, find the maximum and minimum of $B$ on the integer weights from $0$ to $n$. For a nonconstant $B$, isolate
the real roots of $B'$ in $[0,n]$ in rational intervals of length less
than $1/2$. Check both endpoints $0,n$ and all integers in $[0,n]$
within distance one of any isolating interval. By monotonicity between consecutive critical points, $B$ attains its maximum and minimum over the integer weights among these candidates. For constant $B$ a single evaluation suffices.
A constant nonzero derivative has no roots. For a nonconstant derivative, take its square-free part to retain each distinct root once. Isolate its real roots by bisection with Sturm counts in polynomially many bit operations~\cite{EMT}. After denominators are cleared, the coefficient bit length is polynomial in the input length. A standard root separation bound shows that polynomially many bisections suffice to separate two roots. The coefficients of the subresultant Sturm sequences also have polynomial bit length.
At each bisection, record the midpoint separately if it is a root. Check both open half-intervals and subdivide only those that contain roots. Exact rational comparisons in the label and grid tests either certify feasibility of the candidate or return a violated row that strictly separates it from the polytope.
The row-length bound above makes the polytope well-described, so the strong nonemptiness theorem~\cite[Theorem~6.4.1]{GLS} yields an exact feasibility test even when the polytope has empty interior. Testing $k=0,1,\ldots,d$
gives the claimed running time in terms of the degree $d$ actually found.
\label{pfend:sym:degree-2}\end{proof}

\begin{example}[Distinguishing weights zero and one]\label{sym:free}
For $n\ge1$, let the promise consist of weights zero and one, with labels zero and one, respectively. The interpolant $w\mapsto w$ has degree one. For this promise, the free real degree used by Xu et al.~\cite{xulwz} to enumerate functions is one, since the interpolant is unrestricted at unpromised weights. Now let $P$ attain the bounded exact degree $d$. Either $d^2/n>1/2$ or Lemma~\ref{sym:mesh} gives
$\|P\|\le2$ and $\|P'\|\le4d^2/n$. The mean value theorem on $[0,1]$
then gives $d\ge\sqrt n/2$. For the query upper bound, the search in Lemma~\ref{sym:peel} with $j=1$ finds a position containing a one whenever the weight is one. Verifying the returned position distinguishes
the two weights in $O(\sqrt n)$ queries. Since $d\le2Q_E(f)$, we also have $d=O(\sqrt n)$. Thus both $d$ and $Q_E(f)$ are $\Theta(\sqrt n)$ on this promise of two weights.
\label{exend:sym:free}\end{example}

\subsection{Lower bounds from the promised layers}\label{struct:6-1}\label{sup:section}

Consider a nonconstant symmetric partial Boolean function with promised weight set $W$. Its bounded exact degree reflects the positions of the promised weights. The first inequality in Theorem~\ref{sup:support} uses only their number $|W|$. The bound can be strengthened using the span $\Delta=\max W-\min W$ and the initial and final runs of equal labels. List the promised weights in increasing order. A run is a maximal sequence of consecutive entries with the same label. Consecutive listed weights may differ by more than one. A single pass through the sorted list determines the span and both run lengths.

\begin{theorem}[Lower bounds from the promised layers]\label{sup:support}
Every such function satisfies $Q_E(f)\ge\lceil(|W|-1)/2\rceil$.
If the first and last listed labels differ, then $Q_E(f)$ is at least the larger of the two counts of promised weights, one count for each label. Suppose instead that both endpoint labels are $A$, and write $B$ for the other label. Let $u$ and $v$ be the numbers of promised weights with labels $A$ and $B$, respectively. Let
$\ell_-,\ell_+$ be the lengths of the initial and final runs of $A$ in the ordered list of promised weights. Put $k=\min(\ell_-,\ell_+)$. Then
\begin{equation}\label{sup:equal-end-bound}
 Q_E(f)\ \ge\
 \max\left\{v,\ u-k,\ \min\left(v+k-1+\mathbf1_{\{\ell_-\ne \ell_+\}},
                                      \lfloor \Delta/2\rfloor+1\right)\right\}.
\end{equation}
In particular, different endpoint labels or different lengths of the first and last runs imply $Q_E(f)\ge\lceil |W|/2\rceil$.
\end{theorem}

The end runs can improve the lower bound even when their lengths agree. For example, let the promise consist of weights $1,3$ with label
$A$, the weights $5,7,8,10$ with label $B$, and $13,16$ with label $A$.
Counting the eight promised layers gives $Q_E(f)\ge4$.
The first run consists of weights $1,3$.
The indicator $\mathbf1_{\{\ell_-\ne \ell_+\}}$ equals one when the two runs have different lengths and zero otherwise. Here $u=v=4$, $\ell_-=\ell_+=k=2$ and $\Delta=15$. The bound using both runs, \eqref{sup:equal-end-bound}, gives
$\max\{4,2,\min(5,8)\}=5$, so no four-query algorithm computes the function exactly.

As an example on all $n$-bit strings, with $n\ge2$, label weights $0$ and $n$ by $A$ and all
interior weights by $B$. Here $v=n-1$, so the first term gives $Q_E(f)\ge n-1$.
This bound is attained. Querying an equal superposition of addresses $1$ and $i$
reveals $x_1\oplus x_i$. The $n-1$ comparisons determine whether all bits agree and hence whether the label is $A$.

\subsubsection{Endpoint lower bounds and interpolation on both sides of a root set}\label{struct:6-2}\label{sup:tools}

In the \hyperref[pf:sup:support]{proof of the layer bounds}, restricting the promise and applying the endpoint estimate gives the bound for opposite endpoint labels and the terms $v$ and $u-k$ for equal endpoint labels. The remaining term in the equal-endpoint bound uses interpolation on both sides of the root set. For a total symmetric Boolean function with $f(0^m)=1$, Cornelissen et al. show that the number of weights labelled zero is a lower bound on its nondeterministic quantum query complexity~\cite[Theorem~4.1]{Cornelissen}.

\begin{lemma}[Lower bound from an endpoint input]\label{sup:anchor}
Let $f$ be a symmetric partial function on $m\ge0$ bits. Suppose the all-zero or the all-one string is promised and has label $c$. Then $Q_E(f)$ is at least the number of promised weights with a label different from $c$.
\end{lemma}
\begin{proof}\phantomsection\label{pf:sup:anchor}
Bit complementation sends $w$ to $m-w$ and requires only a fixed phase flip on all input addresses after each query. The dummy address is unchanged, so we may take the endpoint to be zero.
Let $S$ consist of the promised weights whose label differs from $c$. If $S$ is empty, the bound is zero, including when $m=0$. Otherwise restrict to $\{0\}\cup S$ and output one exactly when the original label differs from $c$. Any exact $T$-query algorithm for $f$ thus computes this Boolean function in $T$ queries. By Xu et al.~\cite[Lemma~3.3, part~1]{xulwz}, a polynomial of degree at most $T$ equals one at zero and vanishes on $S$, so $T\ge|S|$.
\label{pfend:sup:anchor}\end{proof}

When the two end runs have the same label, their weights become interpolation nodes on opposite sides of the roots. The next lemma translates the number of nodes on each side into a degree bound.

\begin{lemma}[Interpolation on the two sides of a root set]\label{sup:difference}
Let $F(z)=\prod_{s\in S}(z-s)$ for a finite nonempty set $S$ of real numbers.
Suppose a real polynomial $J$ agrees with $1/F^2$ at $k\ge1$ distinct nodes below $\min S$ and at $k$ distinct nodes above $\max S$. Then $\deg J\ge2k-2$.
If either side contains an additional interpolation node, $\deg J\ge2k-1$.
\end{lemma}
When the two end runs have unequal lengths, the longer run supplies the extra interpolation node used in \eqref{sup:equal-end-bound}.
\begin{proof}\phantomsection\label{pf:sup:difference}
On the left of $S$ every derivative of $1/F^2$ is strictly positive.
On the right, its derivative of order $j$ is nonzero and has sign $(-1)^j$.
Both statements follow by differentiating the product of inverse squares.
For $k=1$, positivity at either node gives the first assertion. If one side contains a second node, strict monotonicity on that side rules out a constant interpolant.
Assume $k\ge2$.

Order the $2k$ nodes as $z_1<\cdots<z_{2k}$ and start the divided-difference table with $D_i^{(0)}=1/F(z_i)^2$. Obtain $D_i^{(j)}$ by dividing the increment $D_{i+1}^{(j-1)}-D_i^{(j-1)}$ by the node spacing $z_{i+j}-z_i$. For instance, with $S=\{0\}$ and nodes $-2,-1,1,2$, the successive slopes
are $3/4,0,-3/4$. Since these slopes differ, no linear polynomial agrees at all four nodes.
By the mean value theorem for divided differences~\cite[Sec.~8]{deBoor}, $D_i^{(j)}$ equals the $j$th derivative at an intermediate point divided by $j!$ whenever the nodes defining this entry lie on one side of $S$. The derivative signs therefore determine the signs of all entries computed from nodes on that side.

To track signs for entries involving both sides of $S$, take two entries of opposite signs in a row. Subtract the left entry from the right and write the difference as a sum of successive increments. At least one increment has the sign of the right entry. Dividing that increment by the positive node spacing preserves its sign in the next row of divided differences. Applying this observation between successive selected entries of opposite signs yields distinct entries in the next row, in the same order.

For $1\le j\le k-1$, row $j$ contains a subsequence of $j+1$ nonzero entries with alternating signs, starting with a positive entry. In row $1$ the first entry is positive and the last is negative. For the induction step from row $j-1$ to row $j$, $2\le j\le k-1$, the gaps produce $j-1$ entries with signs alternating from $-$ to $(-1)^{j-1}$. In row $j$, the first entry uses only left nodes and is positive. The last uses only right nodes and has sign $(-1)^j$. These two entries extend the selected sequence at both ends. At each end, the new entry and its selected neighbour have opposite signs and therefore occupy distinct positions. Beyond row $k-1$, taking the gaps at each step reduces the sequence length by one. A nonzero divided difference remains in row $2k-2$.

If there are $k+1$ nodes to the right of $S$, apply the same induction through row $k-1$. In row $k$, the gaps give $k-1$ alternating entries, ending with sign $(-1)^{k-1}$. The last entry in that row uses only right nodes and has sign $(-1)^k$, extending the sequence to length $k$. A nonzero divided difference therefore remains in row $2k-1$.
An extra left node is reduced to this case by reflection.
Since $J$ agrees with the interpolation data at the chosen nodes, the same divided differences are nonzero for $J$. All divided differences of order greater than the degree of a polynomial vanish.
\label{pfend:sup:difference}\end{proof}

\subsubsection{Layer bounds and extremal complexities of total symmetric functions}\label{struct:6-3}\label{sup:application}

\begin{proof}[Proof of Theorem~\ref{sup:support}]\phantomsection\label{pf:sup:support}
Fix $\min W$ input bits to one and another $n-\max W$ bits to zero. The restriction has $\Delta$ free input bits. Their promised weights include both endpoints $0,\Delta$ and retain the original label sequence. To simulate a query on a fixed coordinate, route it through the dummy address and apply the known phase. Thus a $T$-query algorithm for the original function also computes the restriction.
If the endpoint labels differ, apply Lemma~\ref{sup:anchor} at each end.

Suppose both endpoint labels are $A$, and let $S$ be the set of weights labelled $B$ in the restriction. Write $s_-=\min S$, $s_+=\max S$.
Lemma~\ref{sup:anchor} gives $T\ge v$. Fixing another $s_-$ input bits to one makes the first $B$ layer the weight-zero layer of a further restriction. This restriction contains $u-\ell_-$ layers labelled $A$, so $T\ge u-\ell_-$. The same argument after reflecting the weights gives $T\ge u-\ell_+$. Thus $T\ge\max\{v,u-k\}$.

It remains to account for the lengths of the two $A$ runs. On a layer labelled $B$, the probability of output $A$ is zero, so each contributing amplitude vanishes. When $2T\le\Delta$ and $T-v\le k-1$, we construct a polynomial that agrees with $1/\prod_{s\in S}(w-s)^2$ at every listed weight in the two outer $A$ runs.
Assume first that $2T\le \Delta$, and write $P_A(w)$ for the layer-averaged
probability of output $A$. The layer average is a sum of symmetrized squares of the real and imaginary parts of the amplitudes. For $\Delta$ bits and $T$ queries, Blekherman's decomposition~\cite[Theorems~2.3 and B.11]{LPDWY} gives the weight-polynomial formula used by Xu et al.~\cite[Eq.~(1)]{xulwz},
\begin{equation}\label{sup:sos}
 P_A(w)=\sum_{j=0}^T (w)_j(\Delta-w)_j\sum_\ell p_{j\ell}(w)^2,
 \qquad \deg p_{j\ell}\le T-j,
 \qquad (z)_j=\prod_{i=0}^{j-1}(z-i).
\end{equation}
The empty product is one. To check the normalization against Proposition~\ref{orb:interpolation}, start the chain at a unit vector $v_0$ in the kernel of the lowering map on level $j$. Build the chain by repeatedly applying $\mathcal U$, which adds one element.
On layer $w$ its scaled chain vector $\mathcal U^{w-j}v_0/(w-j)!$ has squared norm $\binom{\Delta-2j}{w-j}$ by the norm recurrence obtained from~\eqref{orb:chain-recurrence}. Expand each amplitude along these chains. The coefficient of the scaled vector is a polynomial in $w$ of degree at most $T-j$.
Squaring, averaging over the $\binom{\Delta}{w}$ strings on the layer and using
orthogonality gives the factor
$\binom{\Delta-2j}{w-j}/\binom{\Delta}{w}=(w)_j(\Delta-w)_j/(\Delta)_{2j}$ on $j\le w\le \Delta-j$.
At integer weights $w$ outside this range, the chain contributes nothing and $(w)_j(\Delta-w)_j=0$.
Absorb the positive constant denominator in the squared polynomial and sum.

Put $q=T-v\ge0$. For $q\ge k$, the bound
$T\ge v+k-1+\mathbf1_{\{\ell_-\ne \ell_+\}}$ follows because the indicator is at most one. Suppose $q\le k-1$.
Let $H=\max(s_-,\Delta-s_+)$ and $F(w)=\prod_{s\in S}(w-s)$. Since the end runs contain distinct integer weights, $s_-\ge \ell_-$, $\Delta-s_+\ge \ell_+$ and $H\ge k$.
At every $B$ weight in $[j,\Delta-j]$ the factor $(w)_j(\Delta-w)_j$ is strictly
positive and the sum of nonnegative terms \eqref{sup:sos} vanishes.
Thus each $p_{j\ell}$ vanishes at every $s\in S\cap[j,\Delta-j]$. For $j\le H$, at least one of the two end intervals $0\le w<j$ and $\Delta-j<w\le\Delta$ contains no $B$ weight. If the other contains a $B$ weight, it also contains at least $k$ distinct $A$ weights from that end run. Each interval contains exactly $j$ integer weights. Thus at most $\max(j-k,0)$ roots lie outside $[j,\Delta-j]$. In particular,
for $j\le q$ the interval $[j,\Delta-j]$ contains all $v$ roots, so $F$ divides $p_{j\ell}$.
For $q<j\le H$, the number of roots in this interval is at least
$v-\max(j-k,0)>T-j$, so each $p_{j\ell}$ at this $j$ is identically zero.
For $j>H$ the prefactor $(w)_j(\Delta-w)_j$ vanishes at every listed $w<s_-$ or $w>s_+$. These are precisely the $A$ layers in the two end runs.

For each $j\le q$, the quotient $p_{j\ell}/F$ has degree at most $T-j-v=q-j$. Summing $(w)_j(\Delta-w)_j\sum_\ell (p_{j\ell}(w)/F(w))^2$ over $j=0,\ldots,q$ therefore gives a polynomial $J$ of degree at most $2q$. On all $\ell_-+\ell_+$ outer nodes we have $1=P_A(w)=F(w)^2J(w)$. At each of these nodes $F(w)\ne0$, so $J(w)=1/F(w)^2$. At least $k$ such nodes lie on each side of $S$, and one side has more if $\ell_-\ne \ell_+$.
Lemma~\ref{sup:difference} gives $2q\ge2k-2+\mathbf1_{\{\ell_-\ne \ell_+\}}$.
Since $q$ is integral, this proves $T\ge v+k-1+\mathbf1_{\{\ell_-\ne \ell_+\}}$.
Adding this inequality to $T\ge u-k$ gives $2T\ge |W|-1+\mathbf1_{\{\ell_-\ne \ell_+\}}$.
Finally, if $2T>\Delta$, then $T\ge\lfloor \Delta/2\rfloor+1$ and
$|W|\le \Delta+1\le2T$. Taking the smaller of the bounds obtained in the two
regimes gives the inner minimum in the theorem. The bounds $T\ge v$ and $T\ge u-k$
hold in both regimes, so both enter the outer maximum.
\label{pfend:sup:support}\end{proof}

For nonconstant symmetric total functions, Beals et al. obtained the lower bound $n/2-O(n^{0.548})$ for all $n$, and $n/2$ when $n+1$ is prime~\cite[Corollary~4.7]{bbcmdw}. A more recent degree bound due to Sun and Wang gives $n/2-O(n^{1/3}(\log n)^{2/3})$ for all sufficiently large $n$~\cite{SunWang}.
Theorem~\ref{sup:support} gives the lower bound $\lceil n/2\rceil$ for every $n$.

\begin{corollary}[Extremal exact quantum query complexities of total symmetric functions]\label{sup:total}
For every $n\ge1$, the minimum and maximum of $Q_E(f)$ over nonconstant
symmetric total Boolean functions on $n$ bits are $\lceil n/2\rceil$
and $n$, respectively.
\end{corollary}
\begin{proof}\phantomsection\label{pf:sup:total}
The full weight table of a symmetric total function contains all $|W|=n+1$ layers. Reading every bit gives the universal upper bound. The known values $Q_E(\mathrm{PARITY}_n)=\lceil n/2\rceil$ and $Q_E(\mathrm{AND}_n)=n$ show that both extrema are attained~\cite[Secs.~6.1--6.2]{bbcmdw}. For the parity function, prepare an equal superposition of two distinct addresses and make a phase query. A measurement along the sum and difference of the two address vectors reveals the parity of the two input bits. Compute the parity of each disjoint pair and read the unpaired bit when $n$ is odd. This uses $\lceil n/2\rceil$ queries. For $\mathrm{AND}_n$, exactly $n$ layers have a label different from that of the all-one endpoint, so Lemma~\ref{sup:anchor} gives equality at the upper bound.
\label{pfend:sup:total}\end{proof}

\subsection{Combining bounds on an eleven-bit weight table}\label{sec:combined-bounds}

For finite $n$, applying the layer bounds of Theorem~\ref{sup:support} to the given table or one of its restrictions can strengthen the degree lower bound. We combine the best bound from these restrictions with the degree bounds for the full table. Example~\ref{sym:eleven-example} compares this interval with the bounds $7\le Q_E(f)\le9$ obtained for the eleven-bit table.

\begin{corollary}[Combined bounds for a symmetric weight table]\label{sym:combined}
Given the distinct labelled weights of a nonconstant symmetric partial Boolean function, one can compute an interval $[L,U]$ in a number of bit operations polynomial in $|W|,d,\log(n+1)$. For a subset $S\subseteq W$ containing both labels, define $b(S)$ using Theorem~\ref{sup:support}. If the endpoint labels differ, take the larger label count. If they agree, apply \eqref{sup:equal-end-bound} to the subtable. All counts, runs and spans are evaluated on $S$ in increasing order. Put $b(S)=0$ for an empty or constant subtable. The lower endpoint is
\begin{equation}\label{sym:combined-lower-endpoint}
 L=\max\left\{\lceil d/2\rceil,\ \max_{S\subseteq W} b(S)\right\},
\end{equation}
where $d$ is the bounded exact degree of the full table. Evaluating $O(|W|^2)$ specified restrictions suffices to compute the inner maximum. For the upper endpoint take $U=\min\{n,\lceil3d/2\rceil\}$ if $2d^2\le n$ and $U=\min\{n,2^{28}d\}$ if $2d^2>n$.
In time polynomial in the numerical value of $n$ and the list length, one can also compute the interval of Theorem~\ref{orb:interval}\textup{(ii)}. Intersect the two intervals by taking the larger lower endpoint and the smaller upper endpoint. The resulting interval contains $Q_E(f)$ and has width at most
$1+\max_c t_1(W_c)$, where $W_c$ is the set of weights labelled $c$.
\end{corollary}
\begin{proof}\phantomsection\label{pf:sym:combined}
An algorithm for the full table also computes every restriction using the same number of queries, so $b(S)\le Q_E(f)$. Main Theorem~\ref{sym:degree} gives the degree bounds and an algorithm for computing $d$. We show how to maximize $b(S)$ without enumerating all subsets.

First suppose the two ends of $S$ have opposite labels. Restoring all intervening listed weights preserves the end labels and cannot decrease either label count. For each pair of oppositely labelled endpoints, it therefore suffices to examine all listed weights from one endpoint to the other.

Now suppose the two endpoint weights in $S$ have label $A$, and write $B$ for the other label. Let $p,q$ be the first and last weights of $S$ with label $B$, allowing $p=q$. Enlarge $S$ to include every weight of the full table labelled $A$ and every weight in $[p,q]$ labelled $B$. Both ends of the enlarged subtable still have label $A$. The count $v$ of $B$ weights and the span can only increase. Each end run grows by at most the total number of added $A$ weights. The minimum end-run length $k$ therefore increases by at most the increase in $u$, so $u-k$ cannot decrease. Adding $B$ weights inside $[p,q]$ leaves both end runs intact. The term $k-1+\mathbf1_{\{\ell_-\ne\ell_+\}}$ is the minimum of
$\ell_-$, $\ell_+$ and $\lfloor(\ell_-+\ell_+-1)/2\rfloor$.
Each of these three quantities is nondecreasing in both run lengths, so their minimum is as well. For equal endpoint labels, enlarging the subtable therefore cannot decrease any entry in the outer maximum of Theorem~\ref{sup:support}.

For each choice of $A$, examine each pair $p\le q$ of $B$ weights with an $A$ before $p$ and an $A$ after $q$. In the enlarged subtable, the end runs consist of all $A$ weights before $p$ and after $q$, respectively. The span is the difference between the largest and smallest weights labelled $A$, and $v$ counts the $B$ weights in $[p,q]$. After sorting the weights, store the cumulative count of each label at each position. Subtracting two cumulative counts gives the count in an interval. Whether the endpoint labels agree or differ, evaluating a pair takes a constant number of operations on $O(\log(n+2))$-bit integers. There are $O(|W|^2)$ pairs.

Every enumerated candidate is a subset of $W$. Conversely, each nonconstant subset yields a candidate whose lower bound is at least that of the subset. The maximum over the candidates therefore equals the inner maximum in \eqref{sym:combined-lower-endpoint}. Empty and constant subsets contribute zero. Both intervals contain $Q_E(f)$, so their intersection inherits the stated width bound. For fixed $T$, Theorem~\ref{orb:fixed}\textup{(i)} tests whether $Q_E(f)\le T$.
\label{pfend:sym:combined}\end{proof}

\begin{example}[An eleven-bit weight table]\label{sym:eleven-example}
Consider the eleven-bit partial function $f$ with label zero at weights $0,2,3,9,10$ and label one at $5,6,7,8,11$. The other weights are unpromised. Its bounded exact degree is ten, and $7\le Q_E(f)\le9$.
\label{exend:sym:eleven-example}\end{example}

\begin{proof}\phantomsection\label{pf:sym:eleven-example}
To find its bounded exact degree $d$, write $a=P(1)$ and $b=P(4)$. The promise leaves these two values free in $[0,1]$. For any choice of $a,b$, let $P$ be the interpolant of degree at most eleven on the twelve integer weights. In the Newton basis $\binom{w}{j}$, its coefficient $c_j$ is the $j$th forward difference at zero. The coefficients of the two highest-order basis elements are $c_{10}=-117-10a+210b$ and $c_{11}=166+11a-330b$. Taking $a=0$ and $b=83/165$ gives $c_{11}=0$, so a polynomial of degree at most ten satisfies all the integer-weight constraints. Degree at most nine would require $c_{10}=c_{11}=0$, forcing $a=-125/33<0$. Hence $d=10$, and the degree lower bound for $f$ is $\lceil d/2\rceil=5$.

The original list has opposite endpoint labels and five weights of each label, so the larger label count gives a lower bound of five. Now omit weight eleven and denote the resulting restriction by $f'$. Its ordered weights have labels $0,0,0,1,1,1,1,0,0$. The initial and final zero runs have lengths three and two, the label counts are five and four, and the span is ten. Counting the nine remaining layers gives a lower bound of four. Using both end runs, Theorem~\ref{sup:support} gives $Q_E(f')\ge\max\{4,3,\min(6,6)\}=6$. Every exact algorithm for $f$ works on the smaller promise, so $Q_E(f)\ge Q_E(f')\ge6$. Each subtable has span at most eleven and at most five weights of either label. Its layer bound is at most $\lfloor 11/2\rfloor+1=6$ for equal endpoint labels and at most five otherwise. Hence \eqref{sym:combined-lower-endpoint} gives $L=6$ and the first interval of Corollary~\ref{sym:combined} is $[6,11]$.

The endpoint polynomial condition of Xu et al.~\cite[Lemma~3.3, part~1]{xulwz} also gives six after a different restriction (Appendix~\ref{supp:eleven-additional}).

To exclude six queries, fix the weight-nine input $x^*=1^9 0^2$. Suppose an exact algorithm uses at most six queries. Truncate the algorithm after six queries on all inputs, pad shorter branches with dummy queries, and defer measurements. Write $\psi_x$ for the resulting final state. Each query multiplies an amplitude by an input sign, and each intervening unitary takes input-independent linear combinations. With $x^*$ fixed, the real part of $\langle\psi_{x^*},\psi_x\rangle$ is therefore a multilinear polynomial of degree at most six on the cube. Average the overlap over permutations within the first nine and the last two positions. On the layer with $u$ ones in the first block and $v$ in the second, a monomial in $i$ and $j$ distinct bits of the respective blocks averages to $\binom{u}{i}\binom{v}{j}/(\binom{9}{i}\binom{2}{j})$. Thus the averaged overlap $p(u,v)$ still has total degree at most six. The layer $(9,0)$ consists only of $x^*$, so $p(9,0)=1$. Normalization gives $|p(u,v)|\le1$ on the entire integer grid, including unpromised inputs. Exactness gives $p(u,v)=0$ whenever $u+v\in\{5,6,7,8,11\}$, since these weights have the opposite label.

Put $s=u+v$ and $D(s)=(s-5)(s-6)(s-7)(s-8)$. On $v=0,1,2$, reduce $p(s-v,v)$ modulo $v(v-1)(v-2)$ to $c_0(s)+c_1(s)v+c_2(s)v^2$, where $\deg c_j\le6-j$. For each $s=5,6,7,8$, all three values of $v$ give valid grid points, so this quadratic in $v$ vanishes at three distinct nodes. Each $c_j$ is therefore divisible by $D$. Dividing the coefficients and substituting $s=u+v$ gives $p(u,v)=D(u+v)R(u,v)$ on the grid, with $R$ of total degree at most two. Since $p(9,2)=0$ and $D(11)\ne0$, we have $R(9,2)=0$.

The second difference $R(u,0)-2R(u,1)+R(u,2)$ is independent of $u$. Equating its values at $u=0$ and $u=9$, and using $D(0)=1680$, $D(1)=840$, $D(2)=360$, $D(9)=24$ and $D(10)=120$, gives
\begin{equation}\label{sym:eleven-overlap}
 p(9,0)=\frac{p(0,0)}{70}-\frac{2p(0,1)}{35}+\frac{p(0,2)}{15}+\frac{2p(9,1)}5 .
\end{equation}
The right-hand side has absolute value at most $1/70+2/35+1/15+2/5=113/210<1$, contradicting $p(9,0)=1$. Hence $Q_E(f)\ge7$. Appendix~\ref{app:eleven-overlap} verifies the identity in integer arithmetic.

Each symmetric total Boolean completion $g$ has degree eleven. Since $Q_E(f)\le Q_E(g)$, the degree lower bound for $g$ gives no lower bound on $Q_E(f)$. The same completions give the upper bound $Q_E(f)\le10$ (Appendix~\ref{app:eleven-completions}).

For the original promise, a tree of depth nine gives a sharper upper bound. Each node either reads one bit or determines the XOR of two bits by one phase query on the equal superposition of their addresses. Represent the input weight at a node as $h+\sum_i c_i y_i$, with positive integer coefficients and a distinct original bit representing each $y_i$. Stop if the possible weights with promised labels have at most one label. Reading $y_i$ removes its coefficient and adds $c_i y_i$ to $h$. For two representatives with coefficients $a\le b$, an XOR of zero leaves one representative with coefficient $a+b$. An XOR of one adds $a$ to $h$ and leaves the second representative with coefficient $b-a$, which is discarded if zero.

Each test reduces the number of representatives. Its depth is one plus the larger of the two child depths, and at a nonterminal state we choose a test minimizing that quantity. Starting with $h=0$ and eleven unit coefficients, the first test compares two bits. The equal and unequal branches have remaining depths eight and seven. Appendix~\ref{app:eleven-tree} gives the recurrence in Python and replays the selected tree on all $1707$ promised strings. Together with the overlap bound, this gives $7\le Q_E(f)\le9$. The exact value within this interval remains undetermined here.
\label{pfend:sym:eleven-example}\end{proof}

\section{The worst-case interval width for weight circuits}\label{struct:8-1}
\label{bar:section}

For a nonconstant symmetric total Boolean function, Corollary~\ref{sup:total} already gives an interval with endpoint ratio at most two. At even lengths, its additive width is $n/2$. We now study how much a polynomial-time estimator can reduce this width on every input when a circuit specifies the layer labels.

A weight circuit takes $\lceil\log_2(n+1)\rceil$ input bits encoding a weight $w\in\{0,\ldots,n\}$, with $n$ supplied in binary. It returns the label of that layer or, for a partial function, a symbol indicating that the layer lies outside the promise. Each label can be evaluated in time polynomial in the description length, even when listing all $n+1$ labels would take exponential time. For a total function, an explicit string table would contain $2^n$ rows. The classical estimator reads the description and returns integer bounds on $Q_E(f)$. The quantum algorithm computing $f(x)$ queries individual bits of the unknown string $x$. An input circuit, the other representation considered in Appendix~\ref{sec:related-reductions}, takes all $n$ bits of $x$ as input. In the reduction, the middle weight is always accepted. Each satisfying assignment of the source circuit contributes one additional accepted weight below it. When such weights exist, the largest of them gives the lower bound.

\begin{mainresult}[Conditional optimality of the leading coefficient in the interval width for weight circuits]\label{bar:succinct}
Consider nonconstant symmetric total Boolean functions on $n\ge1$ bits specified by weight circuits, with $n$ given in binary.
\begin{enumerate}
\item The interval $[\lceil n/2\rceil,n]$ contains $Q_E(f)$ for every such function. Its width is $\lfloor n/2\rfloor$, and parity and $\mathrm{AND}_n$ attain its lower and upper endpoints, respectively.
\item Fix $0<\varepsilon<1/2$. If a deterministic algorithm running in time polynomial in the description length returns an interval containing $Q_E(f)$ of width at most $(1/2-\varepsilon)n$ on every such input, then $\mathrm P=\mathrm{NP}$.
\end{enumerate}
\end{mainresult}

\subsection{The middle-layer reduction}\label{sec:middle-layer-reduction}

\begin{proof}[Proof of Main Theorem~\ref{bar:succinct}]\phantomsection\label{pf:bar:succinct}
Corollary~\ref{sup:total} gives the interval in part~(1) and both extremal examples. For part~(2) and the related reductions in Appendix~\ref{sec:related-reductions}, use bounded-fan-in Boolean circuits. Let $|C|$ denote the bit length of the source circuit description. Renumber the distinct variables occurring in $C$ consecutively. If $r$ is their number, then $r\le |C|$, and the renumbering preserves satisfiability. A circuit with no variables can be evaluated directly, so take $r\ge1$.
Set $n=2^{2r+2}$. Assign label one to weight $n/2$, label $C(w-1)$ to each weight $1\le w\le 2^r$ using the $r$-bit encoding of $w-1$, and label zero to all other weights. The middle weight lies outside the specified range of smaller weights. Weights zero and $n/2$ have different labels for every $C$. If $C$ is unsatisfiable, the function accepts exactly the middle layer. The algorithm of Ambainis, Iraids and Smotrovs~\cite[Theorem~2]{AIS} computes this function in $n/2$ queries, attaining the lower bound in Corollary~\ref{sup:total}. 

In the satisfiable case, let $w_*$ be the largest accepted weight in $[1,2^r]$. Fix $w_*$ input bits to one. On the remaining $m=n-w_*$ bits, the function accepts precisely the weights $0$ and $n/2-w_*$, so the restriction is $\mathrm{EXACT}^{m}_{0,n/2-w_*}$. By the two-weight lower bound of Ambainis, Iraids and Nagaj~\cite{AIN}, the restriction requires at least $m-1$ queries. Lemma~\ref{sup:anchor} gives the same bound at weight zero. Hence $Q_E(f)\ge n-w_*-1\ge n-2^r-1$.  The weight circuit uses comparisons, subtraction and one evaluation of $C$. Its construction does not require $w_*$. The binary encoding of $n$ has $2r+3$ bits. The weight circuit has $O(|C|+r)$ bounded-fan-in gates. Each wire index uses $O(\log(|C|+r+2))$ bits, so the gate list can be written in time polynomial in $|C|$.

The gap between the two cases is at least $n/2-2^r-1=n/2-\sqrt{n}/2-1$. Fix $0<\varepsilon<1/2$. Since $(2^r+1)/n=2^{-r-2}+2^{-2r-2}$ tends to zero, this gap exceeds $(1/2-\varepsilon)n$ for all sufficiently large $r$. In the unsatisfiable case $L\le n/2$, so an interval of width at most $(1/2-\varepsilon)n$ has $U\le n-\varepsilon n<n-2^r-1$. If $C$ is satisfiable, the returned upper endpoint satisfies $U\ge n-2^r-1$.
For fixed $\varepsilon$, enumeration of all assignments handles the finitely many smaller variable counts in polynomial time. Comparing the upper endpoint with $n-2^r-1$ would therefore decide circuit satisfiability in polynomial time. Cook's reduction produces a Boolean formula that is satisfiable exactly when the source machine has an accepting computation within the given polynomial time bound~\cite{Cook}. The formula is itself a circuit, and a proposed assignment can be checked in polynomial time. Thus circuit satisfiability is $\mathrm{NP}$-complete, and the estimator would imply $\mathrm P=\mathrm{NP}$.
\label{pfend:bar:succinct}\end{proof}

On the constructed instances, $Q_E(f)>n/2$ holds exactly when $C$ is satisfiable. This gives a polynomial-time many-one reduction from circuit satisfiability to the strict threshold question, which is therefore $\mathrm{NP}$-hard even for nonconstant symmetric total Boolean functions specified by weight circuits at even lengths. The complementary threshold question $Q_E(f)\le n/2$ is correspondingly $\mathrm{coNP}$-hard. For the interval task in part~(2), the reduction makes at most one estimator call. For sufficiently large $r$, it accepts exactly when the returned upper endpoint is at least $n-2^r-1$.

\subsection{The lower-order term in the interval width}\label{sec:lower-order-width}
At even lengths the universal interval has width $n/2$. Padding the middle-layer construction gives hardness bounds for smaller widths. Evaluating the labels at weights $0$ and $n$ always saves one unit.

\begin{corollary}[Hardness of a subpolynomial saving in interval width]\label{bar:subpower-saving}\label{bar:power-saving}
Fix $0<\alpha<1$. Suppose a deterministic algorithm, running in time polynomial in the description length, returns an interval containing $Q_E(f)$ of width at most $n/2-n^\alpha$ for every nonconstant symmetric total Boolean function specified by a weight circuit at every sufficiently large even length $n$, with $n$ given in binary. Then $\mathrm P=\mathrm{NP}$.

Fix $0<\beta<1$. Suppose a deterministic algorithm running in time polynomial in the description length returns an interval containing $Q_E(f)$ of width at most $n/2-2^{(\log_2 n)^\beta}$ for every nonconstant symmetric total Boolean function specified by a weight circuit at all sufficiently large even lengths $n$, with $n$ given in binary. Then $\mathrm P=\mathrm{NP}$.
\end{corollary}
\begin{proof}\phantomsection\label{pf:bar:power-saving}
Choose a fixed integer $k>1/\alpha$. For a circuit $C$ on $r\ge1$ variables, use $n=2^{k(r+1)}$. Accept the middle weight, label each $1\le w\le 2^r$ by $C(w-1)$ on the $r$-bit encoding of $w-1$, and reject all other weights. Since $k\ge2$, the middle weight exceeds $2^r$. Weights $0$ and $n/2$ have opposite labels. The reduction takes polynomial time since $n$ has $k(r+1)+1$ bits in binary, and the circuit uses comparisons, subtraction and one copy of $C$.

If $C$ is unsatisfiable, only the middle layer is accepted and $Q_E(f)=n/2$. Otherwise let $w_*$ be the largest accepted weight in $[1,2^r]$. Fixing $w_*$ bits to one leaves just the accepted weights $0$ and $n/2-w_*$ on $n-w_*$ bits. The two-weight bound in the proof of Main Theorem~\ref{bar:succinct} gives $Q_E(f)\ge n-w_*-1\ge B$, where $B=n-2^r-1$. Since $k\alpha>1$, we have $2^r+1<n^\alpha$ for all sufficiently large $r$. In the unsatisfiable case $L\le n/2$ and the width guarantee implies $U\le n-n^\alpha<B$. In the satisfiable case $U\ge B$. Comparing $U$ with the integer $B$ decides circuit satisfiability for all sufficiently large $r$. For the finitely many smaller variable counts, enumerate the assignments. This gives a polynomial-time decision procedure for circuit satisfiability.

Fix $0<\beta<1$ and put $s(n)=2^{(\log_2 n)^\beta}$. The same implication holds if the estimator guarantees width at most $n/2-s(n)$ on every such input at all sufficiently large even lengths. Choose an integer $k>1/\beta$ and set $n=2^{(r+1)^k}$. Its binary encoding has $(r+1)^k+1$ bits, so the same weight circuit can be constructed in polynomial time. Since $s(n)=2^{(r+1)^{k\beta}}>2^r+1$ for all sufficiently large $r$, an interval of width at most $n/2-s(n)$ has $U\le n-s(n)<B$ in the unsatisfiable case and $U\ge B$ in the satisfiable case, where $B=n-2^r-1$. The comparison with $B$ again decides circuit satisfiability.
\label{pfend:bar:power-saving}\end{proof}

\begin{corollary}[Saving one unit of width at even lengths]\label{bar:endpoint-saving}
Let $n\ge2$ be even, and let a weight circuit specify a nonconstant symmetric total Boolean function on $n$ bits, with $n$ given in binary. A deterministic algorithm running in time polynomial in the description length returns an interval of width $n/2-1$ containing $Q_E(f)$ by evaluating the circuit only at weights $0$ and $n$.
\end{corollary}
\begin{proof}\phantomsection\label{pf:bar:endpoint-saving}
If the endpoint labels differ, one label occurs on at least $n/2+1$ of the $n+1$ weight layers. An endpoint carries the other label, so Lemma~\ref{sup:anchor} gives $Q_E(f)\ge n/2+1$. Return $[n/2+1,n]$.

Suppose the endpoint labels agree. If $Q_E(f)=n$, then $f$ is isomorphic to $\mathrm{AND}_n$ by Ambainis, Gruska and Zheng~\cite[Theorem~1]{AGZ}. Permuting or negating input bits and negating the output preserve the property that one label occurs on a single string. By symmetry, that string must occupy a singleton layer. Only weights $0$ and $n$ have singleton layers, so the two endpoint labels would differ. Hence $Q_E(f)\le n-1$. Corollary~\ref{sup:total} gives $Q_E(f)\ge n/2$, so return $[n/2,n-1]$. Both intervals have width $n/2-1$ and require only two circuit evaluations and arithmetic on $O(\log n)$ bits.
\label{pfend:bar:endpoint-saving}\end{proof}

Appendix~\ref{sec:related-reductions} gives related reductions for circuits on input bits and for weight circuits describing partial functions, an alternative parity construction, and a hardness result for the maximum over a circuit-specified family.

\section{Conclusion and further questions}\label{sec:conclusion}

How tightly a classical algorithm can bound the minimum number of queries needed to compute $f$ with certainty depends on how it receives $f$. For a nonempty explicit string table, the maximum interpolation degree $t$ of its label classes controls the cost of removing a sufficiently small error. A deterministic estimator running in time polynomial in the table bit length therefore returns an interval of width at most $t+1$. In string identification this leaves at most two consecutive query counts. For a symmetric partial Boolean function given by its labelled weights, the bounded exact degree $d$ determines $Q_E(f)$ up to a constant factor. Computing $d$ takes time polynomial in the number of listed weights, the numerical value of $d$, and $\log(n+1)$.

For a nonconstant symmetric total Boolean function specified by a weight circuit with $n$ in binary, the universal interval has width $\lfloor n/2\rfloor$. In the reduction of Main Theorem~\ref{bar:succinct}, an accepted weight below the middle layer exists exactly when the source circuit is satisfiable. Fix $0<\varepsilon<1/2$. For sufficiently many distinct source variables, every interval containing $Q_E(f)$ of width at most $(1/2-\varepsilon)n$ separates the two cases. Exhaustive search suffices for the remaining variable counts. A deterministic estimator guaranteeing that width on every such weight circuit in time polynomial in the description length would therefore imply $\mathrm P=\mathrm{NP}$. The reduction encodes the layer labels in a circuit of polynomial size, whereas an explicit string table for the resulting total function would have $2^n$ rows.

For an explicit string table and a binary threshold $T$, can a deterministic algorithm decide $Q_E(f)\le T$ in time polynomial in their combined bit length? Such a test would resolve the one-query ambiguity that can remain in string identification. For symmetric partial Boolean functions, what is the smallest universal constant $C$ in $Q_E(f)\le C d$? For a symmetric weight table, Theorem~\ref{orb:fixed}\textup{(i)} decides each fixed threshold $T$ in polynomial time, but its bound contains a factor $F(1,T)$ with no polynomial guarantee in the input bit length when $T$ varies. Given $n$ and the listed weights in binary, together with their labels, can a deterministic algorithm compute $Q_E(f)$ exactly in time polynomial in the total bit length?

For a weight circuit specifying a nonconstant symmetric total Boolean function at an even length $n$, evaluating the two endpoint labels saves one unit from the universal width $n/2$ (Corollary~\ref{bar:endpoint-saving}). If a deterministic estimator running in time polynomial in the description length could save $2^{(\log_2 n)^\beta}$ on every such input at all sufficiently large even lengths for some fixed $0<\beta<1$, then $\mathrm P=\mathrm{NP}$ (Corollary~\ref{bar:subpower-saving}). Can such an estimator guarantee a width of at most $n/2-\lceil\log_2 n\rceil$ on every such input at all sufficiently large even lengths?

\appendix
\section{Interval algorithms and extensions for explicit tables}\label{app:explicit-tables}
An explicit string table lists a promised domain $D\subseteq\{0,1\}^n$ and the label of each $x\in D$.
For a nonempty set of rows $C$, let $t(C)$ be the least degree needed to interpolate every assignment of real values to $C$ by a polynomial in the input bits.
For a nonempty table, Main Theorem~\ref{pt:interval} bounds the width of the query interval by $1+\max_c t(D_c)$, where $D_c$ denotes the rows with label $c$.

\subsection{Interpolation degree and width bound}\label{app:width-parameter}\label{struct:2-6}
The Python~3 function \texttt{width\_parameter(n, table)} takes the bit length of each input string and a dictionary as arguments. Each key encodes a promised input as an integer from 0 to $2^n-1$. The dictionary maps each key to the corresponding label, a hashable Python value such as an integer or a string. An absent key represents an input outside the promise. The first return value is the maximum interpolation degree \(t\) over the label classes, taken as zero for an empty table. The second is an upper bound on the interval width \(U-L\). The bound is \(\min(n,t+1)\) for at least two labels and zero otherwise. To compute the endpoints $L$ and $U$, the interval algorithm also uses the feasibility test of Lemma~\ref{pt:test}. The code below implements the rank recursion of Lemma~\ref{pt:rank} using exact rational arithmetic.
\begin{lstlisting}
from fractions import Fraction

def independent(columns):
    pivots, chosen = {}, []
    for column in columns:
        v = list(map(Fraction, column))
        for i in range(len(v)):
            if v[i] == 0:
                continue
            if i not in pivots:
                pivots[i] = [x / v[i] for x in v]
                chosen.append(column)
                break
            scale = v[i]
            v = [x - scale*y for x, y in zip(v, pivots[i])]
    return chosen

def label_class_degree(n, rows):
    basis = [(1,) * len(rows)]
    signs = [tuple(1 - 2*((x >> j) & 1) for x in rows)
             for j in range(n)]
    degree = 0
    while len(basis) < len(rows):
        candidates = list(basis)
        for column in basis:
            for sign in signs:
                candidates.append(tuple(a*b for a, b in zip(column, sign)))
        basis = independent(candidates)
        degree += 1
    return degree

def width_parameter(n, table):
    if n < 0 or any(x < 0 or x >= 1 << n for x in table):
        raise ValueError("input exceeds its declared bit length")
    label_classes = {}
    for x, label in table.items():
        label_classes.setdefault(label, []).append(x)
    t = max((label_class_degree(n, rows) for rows in label_classes.values()),
            default=0)
    width = 0 if len(label_classes) <= 1 else min(n, t + 1)
    return t, width
\end{lstlisting}
For the identification table in Example~\ref{pt:fourrows}, calling \texttt{width\_parameter} with $n=3$ and a different label for each key in $\{0,1,2,4\}$ returns $(0,1)$, giving interpolation degree zero and width bound one. The two feasibility tests in that example give the interval $[2,3]$.

For a four-bit example, use the five rows of weight at most one and the five rows of weight at least three. Assign label zero to the keys $0,1,2,4,8$ and label one to $15,14,13,11,7$. The function returns $(1,2)$ because the rank test stops at degree one on each class, giving an upper bound of two on the interval width. At iteration $j+1$ of the general rank recursion, the candidate columns span $V_{j+1}(C)$, and elimination selects a basis from them. The stopping test checks whether these columns span all real-valued functions on the class. The characters of degree at most $n$ span the corresponding space on any set of distinct rows. For instance, the point indicator at $y$ is $2^{-n}\prod_{i=1}^{n}(1+(-1)^{y_i}\chi_{\{i\}})$ on the entire cube. Thus the recursion terminates for every class. For a label class containing one string, the initial constant column already spans the space of functions on its single row.

\subsection{Interpolation on unresolved rows}\label{supp:unresolved}
Let $D$ be an explicit table of $M$ strings of length $n$ with at least two label classes $D_c$. For each subset $S$ of coordinates, write $\chi_S(x)=(-1)^{\sum_{i\in S}x_i}$. Write $z_i(x)=(-1)^{x_i}$ for $1\le i\le n$ and $z_0(x)=1$ for the dummy address. A supplied list $\mathcal J$ contains, in degree at most $t$, enough characters to span all functions on each $D_c$, where $t$ is the maximum interpolation degree of the classes. A nonempty support $J\subseteq\mathcal J$ and positive weights summing to one define the Gram matrix $F_{xy}=\sum_{S\in J}w_S\chi_S(x)\chi_S(y)$ of states prepared with $k=\max_{S\in J}|S|$ parallel phase queries. A row $x$ is unresolved if $F_{xy}\ne0$ for some differently labelled $y$. Let $X_{c,J}$ be the matrix of these character evaluations on $D_c$. Condition~\eqref{loc:criterion} requires the coordinate vector $e_x$ to lie in $\operatorname{im}X_{c,J}$ for each unresolved $x\in D_c$. Proposition~\ref{loc:interval} computes the minimum feasible $k_*$ and an interval of width at most $k_*+1$ in time polynomial in the combined length of the table and character list.

\begin{proof}[Proof of Proposition~\ref{loc:interval}]\phantomsection\label{pf:loc:interval}
\emph{One-query correction for fixed weights.} Fix feasible weights and set $w_{\min}=\min_{S\in J}w_S$.
Let $P_c$ be the diagonal projection onto the coordinates of the unresolved rows in $D_c$. We first show
that $F[D_c,D_c]\succeq\lambda P_c$ with $\lambda=w_{\min}M^{-2M}$.
Choose $h$ independent columns of $X_{c,J}$ spanning its column space. The matrix
$Z$ formed by these columns contains an invertible $h\times h$ sign
submatrix. The submatrix has a determinant of magnitude at least one and singular values at most $h$. Its least singular value is therefore at least $h^{-(h-1)}$. Restoring the other rows of $Z$ preserves this bound. Thus $ZZ^\top$ dominates $h^{-2(h-1)}$ times the orthogonal
projection onto $\operatorname{im}X_{c,J}$. This space contains
$\operatorname{im}P_c$ by \eqref{loc:criterion}. The identity
$F[D_c,D_c]=X_{c,J}\operatorname{diag}(w)X_{c,J}^{\top}$ proves the claim.

Take a $q$-query algorithm with worst-case error at most $e$ and prepare the parallel query state independently in an auxiliary register. If $G$ is the original Gram matrix, the joint states have Gram matrix $A=G\circ F$, where $\circ$ denotes the entrywise product. Take the block-diagonal part of $A$ with respect to the label classes, denote it by $H$, and set $P=\bigoplus_cP_c$. The entrywise product of $G[D_c,D_c]$ and $F[D_c,D_c]-\lambda P_c$ is positive semidefinite on each label class, giving
$H\succeq\lambda P$ because $G_{xx}=1$.
The residual $R=A-H$ consists of the entries between different label classes. Such an entry
can be nonzero only if both its indices are unresolved rows, so $R=PRP$.
The corrections below have the same support. The bound $H\succeq\lambda P$ controls their effect on positive semidefiniteness even if $H$ is singular.
The entries of $R$ have absolute value
at most $2\sqrt e$. For inputs $x,y$ with $f(x)\ne f(y)$, let $p_x$ and $p_y$ be the probabilities of output $f(x)$ on $x$ and $y$, respectively. Then $p_x\ge1-e$ and $p_y\le e$. Projecting the original states onto the subspace for output $f(x)$ and its orthogonal complement gives $|G_{xy}|\le\sqrt{p_xp_y}+\sqrt{(1-p_x)(1-p_y)}$.
Each entry of $F$ has modulus at most one.

Choose $s\le\min(n,M-1)$ input coordinates distinguishing the rows, as in
Main Theorem~\ref{pt:interval}. Use the uniform distribution on these addresses
and the dummy address for the last query, and let $K_{xy}$ be its
expected product of the two address signs. Then $|K_{xy}|\le1-2/(s+1)$
for $x\ne y$. In the Gram matrix decomposition of Lemma~\ref{pt:repair}, let $E_i$ be the
correction for address $i$ before multiplication by its address probability.
If $R_{xy}=0$, then $(E_i)_{xy}=0$. Otherwise
$(E_i)_{xy}=R_{xy}(1-z_i(x)z_i(y)K_{xy})/(1-K_{xy}^2)$.
Hence $E_i=PE_iP$, and its norm is bounded by the largest sum of absolute values in any row. This sum is at most $M(s+1)\sqrt e$. In particular
\begin{equation}\label{loc:threshold}
 e\le \eta=\left(\frac{\lambda}{2M(s+1)}\right)^2
 \quad\Longrightarrow\quad H+E_i\succeq0\quad\text{for every }i.
\end{equation}
The lemma gives mutually orthogonal terminal subspaces for the different
outputs after the last query. Thus $q+k+1$ queries suffice under
\eqref{loc:threshold}. If all entries of $F$ between different label classes vanish, the parallel query states for different labels span mutually orthogonal subspaces. Measuring these subspaces gives the asserted upper bound with $k$ queries.

\emph{Computing the character weights.} A lower bound on the smallest positive weight controls the bit length of the error threshold.
The weight values determine which differently labelled pairs still have nonzero inner product. The characters with positive weight determine which rows can be singled out within their class. The elimination removes only characters that cannot occur with positive weight in a feasible solution.
Fix $k$. Begin with all $S\in\mathcal J$ of size at most $k$ as the
candidate set $J$, returning failure if it is empty. Rational elimination
identifies each $x\in D_c$ with $e_x\notin\operatorname{im}X_{c,J}$.
For every such $x$ and every $y$ with $f(y)\ne f(x)$ impose
\begin{equation}\label{loc:weight-system}
  \sum_{S\in J}w_S\chi_S(x)\chi_S(y)=0,\qquad
  w_S\ge0,\quad \sum_{S\in J}w_S=1 ,
\end{equation}
where nonnegativity and normalization apply once to the weight vector.
If the system is infeasible, return failure. Otherwise maximize each
weight separately over this rational polytope. Let $J'$ consist of indices $S$ for which $w_S$ has a positive maximum. For each such coordinate choose a rational solution attaining its maximum. Their average is rational, strictly positive on $J'$ and zero off $J'$. When $J'=J$, this vector satisfies
\eqref{loc:criterion}. When $J'$ is smaller, replace $J$ by $J'$ and
repeat. Any feasible support contained in the old $J$ survives this step. Restricting to the columns of such a feasible support can only shrink the column space. A coordinate vector outside the original column space remains outside the restricted one. The state for such a row must
therefore be orthogonal to the states for all differently labelled rows under the feasible weights. Those weights solve every current equation, so their
positive coordinates lie in $J'$. Each reduction that leads to another iteration strictly decreases $|J|$. Thus whenever real weights satisfy \eqref{loc:criterion},
the procedure returns rational weights satisfying it for the same $k$.
Applying the orthogonality constraint in~\eqref{loc:weight-system} to every pair of rows with different labels tests whether some choice of weights leaves no unresolved rows.

At $k=t$, give equal weight to all supplied characters of degree at most $t$. Their restrictions span the full space on each label class by hypothesis, so these weights are feasible. Scanning $0\le k\le t$ therefore finds $k_*$.
There are at most $M^2+1$ linear equality constraints and $|\mathcal J|$ variables per
linear program. Exact optimization of a rational linear program takes
polynomially many bit operations~\cite[Theorem~6.4.12]{GLS}. For the precision in
\eqref{loc:threshold}, let $J$ be the final support and let
$r\ge1$ be the rank of the equality constraints. A positive coordinate
maximum is attained at a basic feasible solution. By Cramer's rule, the denominator of this maximum divides the absolute value of the determinant of a nonsingular square submatrix of the equality matrix, whose entries are signs. Hadamard's
bound shows that the absolute value of this determinant is at most $r^r$. The solution chosen for each coordinate attains this same maximum, so the
averaged vector has $w_{\min}\ge1/(|J|r^r)$. We may substitute this
rational lower bound into $\lambda$. The bit length of this lower bound, and hence $\log(1/\eta)$, is polynomial in the stated input parameters.
The feasibility test and binary search from Main Theorem~\ref{pt:interval}
now apply with $k_*+1$ additional queries. They give the claimed width
and bit complexity.
\label{pfend:loc:interval}\end{proof}

\subsection{Algorithms for block-weight tables}\label{supp:tables}
Let $b$ blocks have positive sizes $n_1,\ldots,n_b$, with $N=\sum_jn_j$. The input is a list of $m$ distinct block-weight vectors with their labels, describing a union $D$ of whole layers. Write $M=|D|$ and let $W_c$ consist of the block-weight vectors with label $c$. For a nonempty set of vectors $E$, $t_b(E)$ is the least degree in the individual bits sufficient to interpolate arbitrary real data on all strings in the layers specified by $E$. Part~\textup{(i)} of Theorem~\ref{orb:fixed} decides the threshold $T$ exactly for Boolean labels, with polynomial dependence on the input bit length for fixed $b,T$. For a nonempty list, part~\textup{(ii)} computes an interval of width at most $1+\max_c t_b(W_c)$ for finite labels in $(N+1)^{O(b)}\operatorname{poly}(\text{list bit length})$ bit operations.

\subsubsection{An exact decision procedure for a fixed number of queries}\label{struct:5-2}
Put $\mathcal S_j=\{A\subseteq[N]:|A|\le j\}$ and
$\chi_A(x)=(-1)^{\sum_{k\in A}x_k}$. Barnum, Saks and Szegedy characterize query algorithms by Gram matrices indexed by inputs~\cite[Theorem~1]{BSS}. For Boolean outputs, Gribling and Laurent give an exact semidefinite characterization via the completely bounded norm of a tensor~\cite[Sec.~4]{GriblingLaurent}. For the block-weight input, we derive a recurrence for the Gram matrices of the Walsh coefficients. Block permutations will reduce the matrix dimensions to functions of $b$ and $T$. We may use separate coordinates for the real and imaginary parts of a complex amplitude. Unitary operators act as real isometries in this representation, and each query multiplies both parts by the same sign.

In round $j$ write the vector at address $i$ before the query as
$\sum_{A\in\mathcal S_{j-1}}\chi_A(x)v_{j,i,A}$. Let $B_{j,i}$
be the Gram matrix of its coefficient vectors, indexed by
$\mathcal S_{j-1}$. Start with $G_0=(1)$. Set $I_0=\varnothing$
and $I_i=\{i\}$ for $i>0$. Extend each $B_{j,i}$ by zero outside
its indices. The recurrence is
\begin{align}
 B_{j,i}&\succeq0,&
 \sum_{i=0}^N B_{j,i}&=G_{j-1},\nonumber\\
 G_j[A,B]&=\sum_{i=0}^N
 B_{j,i}[A\mathbin{\triangle} I_i,B\mathbin{\triangle} I_i],
 & A,B&\in\mathcal S_j.\label{orb:rec}
\end{align}
Here $A\mathbin{\triangle}B$ denotes the symmetric difference of $A,B$, the set of positions belonging to exactly one of them. Before a query, the coefficient vectors are direct sums over addresses. The Gram matrices of the individual address components therefore sum to the full Gram matrix. The two symmetric differences in the second line follow from $\chi_A\chi_{I_i}=\chi_{A\triangle I_i}$. Conversely, write each positive semidefinite matrix as the Gram matrix of a set of vectors. At each step, the prescribed coefficient vectors have the same Gram matrix as the direct sums for the next pre-query state. Their correspondence therefore defines a linear isometry on their spans.
On a larger workspace, this isometry extends to an input-independent unitary.
Inductively this constructs normalized states on the entire cube. For
a two-outcome terminal measurement adjoin positive semidefinite matrices $H_0,H_1$
with $H_0+H_1=G_T$ and use the same isometry argument to split the
output space. The acceptance probability on $x$ equals
$\sum_{A,B}H_1[A,B]\chi_{A\triangle B}(x)$.

Under independent permutations within the blocks, two pairs of subsets belong to the same orbit if one such permutation carries one pair to the other. Average all variables in~\eqref{orb:rec} over these permutations. Averaging preserves the linear equalities and positive semidefiniteness. It also preserves the convex terminal constraints because they form an invariant system under within-block permutations. After averaging, entries in the same orbit are equal. Write $A_k$ and $B_k$ for the parts of $A$ and $B$ in block $k$. The orbit of an ordered pair $(A,B)$ is determined by the three numbers
$|A_k|,|B_k|,|A_k\cap B_k|$ in each block. For $B_{j,i}$ with input address $i>0$, record its block and whether $i$ belongs to each of $A$ and $B$. It suffices to use one address representative per block. When summing over $i$ in
\eqref{orb:rec}, the four membership types in each block have
multiplicities $|A_k\cap B_k|$, $|A_k\setminus B_k|$,
$|B_k\setminus A_k|$, $n_k-|A_k\cup B_k|$.

The stabilizer of an index is the subgroup of permutations that fix that index. De Klerk, Pasechnik and Schrijver reduce invariant semidefinite programs using the regular $*$-representation~\cite{DKPS}. For the permutation actions considered here, we test positive semidefiniteness of an invariant matrix by restricting its quadratic form to the subspaces fixed by the stabilizers of individual indices.

\begin{lemma}[Stabilizer test]\label{orb:stabilizer}
Let a finite group act by permutations on a finite index set and
let a real symmetric matrix $B$ commute with that action. For each
orbit representative $a$, form the matrix $J_a$ whose columns are
the indicator vectors of the orbits of the subgroup fixing $a$.
Then $B\succeq0$ if and only if all $J_a^{\mathsf T}BJ_a\succeq0$.
\end{lemma}
\begin{proof}\phantomsection\label{pf:orb:stabilizer}
If $B$ is positive semidefinite, then so is each smaller matrix $J_a^{\mathsf T}BJ_a$, since its quadratic form at $z$ equals that of $B$ at $J_a z$. Conversely, if $B$ has a negative eigenvalue, the orthogonal projection $P$ onto its eigenspace commutes with the group. For some coordinate $u$, $Pe_u\ne0$. Transporting
$u$ to its orbit representative gives $Pe_a\ne0$. The stabilizer of $a$ fixes this vector, so the vector is constant on each stabilizer orbit and belongs to the range of $J_a$. Its quadratic form under
$B$ is strictly negative.
\label{pfend:orb:stabilizer}\end{proof}

For example, let all permutations act on three indices and let $B$
have diagonal entries $1$ and off-diagonal entries $2$. The all-ones vector is an eigenvector of $B$ with eigenvalue $5$, and $(2,-1,-1)$ is an eigenvector with eigenvalue $-1$. The stabilizer of the first index has orbits
$\{1\}$ and $\{2,3\}$. The vector $(2,-1,-1)$ lies in the span of the orbit indicators, so the smaller matrix detects the negative direction. 

For a matrix $B_{j,i}$ with an input address $i>0$, first restrict to the subgroup fixing $i$. Now fix a character index $A$. Partition each block by membership in $A$, placing $i$ in a part of its own. On a part
of size $v$, the number of ordered pairs of subsets of sizes $a,d$
whose intersection has size $h$ is
\begin{equation}
 \binom va\binom ah\binom{v-a}{d-h}.
 \label{orb:count}
\end{equation}
For nonnegative integers $v$, use $\binom{v}{k}=0$ when $k<0$ or $k>v$. Summing products of the counts over the admissible intersections gives every coefficient in $J_a^{\mathsf T}BJ_a$. A subset's orbit depends only on how many elements it has in each part, so we need not construct the indicator matrices. For at most $N$ queries, the counts of free variables, compressed matrices, compressed matrix entries and terms per entry are each at most $(N+1)^{O(b)}$. For fixed $T$, every character index has at most $T$ elements. These four quantities are then bounded by functions of $b$ and $T$ alone.

\begin{proof}[Proof of Theorem~\ref{orb:fixed}\textup{(i)}]\phantomsection\label{pf:orb:fixed}
For $T=0$ the test accepts exactly when at most one label occurs. For $T\ge N$, reading all $N$ bits suffices. For $0<T<N$, use the orbit coordinates in~\eqref{orb:rec} and the decomposition $G_T=H_0+H_1$.
If $x$ is chosen uniformly from the layer with weight vector $w$ and
$h_k=|(A\triangle B)_k|$, then
\begin{equation}\label{orb:character-mean}
 \mathbb E[\chi_{A\triangle B}(x)]
 =\prod_{k=1}^b
 \frac{\sum_{a=0}^{h_k}(-1)^a
       \binom{w_k}{a}\binom{n_k-w_k}{h_k-a}}
      {\binom{n_k}{h_k}} .
\end{equation}
For each orbit of ordered pairs $(A,B)$, multiply its size by the corresponding character average and entry of $H_1$, then sum over the orbits. By invariance, the resulting sum equals the acceptance probability for each string with weight vector $w$. Impose a linear equality setting this probability to the specified label. As the algorithm reads the $m$ weight vectors, it keeps a row basis for the augmented system. The system is inconsistent exactly when the rank of the augmented matrix exceeds that of the coefficient matrix. The algorithm can keep input rows as a basis and use minors to test independence. The bit lengths of intermediate rationals thus depend on a bounded number of original rows.

For each compressed symmetric matrix $A$, require every coefficient of $\det(zI+A)$ to be nonnegative. If $A\succeq0$, the factorization into linear factors $z+\mu$ over its eigenvalues $\mu$ gives nonnegative coefficients. Conversely, a negative eigenvalue would give a positive real root. A monic polynomial with nonnegative coefficients has no such root. In the resulting existential system over the reals, the numbers of variables and constraints and the polynomial degrees are bounded in terms of $b,T$ alone. After clearing denominators, each integer coefficient has bit length $O_{b,T}(1+\log(N+1))$.
Indeed every binomial coefficient in~\eqref{orb:count} and~\eqref{orb:character-mean} has lower index bounded
in terms of $T$, and all minors and determinants here have bounded
order. The decision procedure for the existential theory of the reals uses
$(sd)^{O(v)}\ell^{O(1)}$ bit operations for $s$ polynomials of degree at most $d$
and coefficient length $\ell$ in $v$ variables~\cite[Theorems~13.13 and 14.14]{BPR}. Adding the cost of selecting independent input rows gives the stated bit complexity.
\label{pfend:orb:fixed}\end{proof}

\subsubsection{Computing the interpolation degree from the layers}\label{struct:5-3}
Let $\rho(A)$ for a finite nonempty set of weight vectors $A$ denote
the least total degree needed for polynomials in the weight
coordinates to interpolate all data on $A$. Write $|h|=\sum_jh_j$
and $E_h=\{w\in E:h_j\le w_j\le n_j-h_j\text{ for all }j\}$.
In the example introducing Theorem~\ref{orb:fixed}, the domain is the weight-one layer of a single three-bit block, so $E=\{1\}$. There is one weight
coordinate value, so $\rho(E)=0$. On the three strings of that layer,
$a x_1+b x_2+c x_3$ takes the independently prescribed values
$a,b,c$, whereas a constant gives the same value on all three.
Thus $t_1(E)=1$. The formula below recovers the interpolation degree in the individual bits from interpolation on the weight sets $E_h$.

\begin{proposition}[Interpolation on a union of layers]\label{orb:interpolation}
Let $E$ be a nonempty set of block-weight vectors. For $h$ ranging over integer vectors with
$0\le h_j\le\lfloor n_j/2\rfloor$,
\begin{equation}\label{orb:block-degree}
 t_b(E)=\max_{h:E_h\ne\varnothing}\bigl(|h|+\rho(E_h)\bigr).
\end{equation}
In a single block,
$t_1(E)=\max_{h:E_h\ne\varnothing}(h+|E_h|-1)$.
For one block, the affine Hilbert function at degree $j$ is the dimension of the space of evaluations of polynomials of degree at most $j$ on this union of layers. The first degree at which that dimension equals the number of strings in the union is $t_1(E)$. Bernasconi and Egidi computed this single-block Hilbert function in characteristic zero~\cite[Theorem~3.4 and Corollary~3.7]{BE}. In the formulation of Venkitesh~\cite[Theorem~12]{Venkitesh}, the listed weights above $j$ are paired in increasing order with the missing degrees in $\{0,\ldots,j\}$ in decreasing order, until one list is exhausted.
\end{proposition}
\begin{proof}\phantomsection\label{pf:orb:interpolation}
We first construct orthogonal bases on the layers of a single block. A basis vector and its successive images under the inclusion maps between layers form a chain. Along each chain, interpolation reduces to polynomial interpolation in the weight. Consider a block of size $n$. Give the real vector space
$\mathcal V_j$ one orthonormal basis vector for each $j$-element subset. The map $\mathcal U:\mathcal V_j\to \mathcal V_{j+1}$ sends a basis vector to the sum over all ways to add one element. Its transpose $\mathcal D=\mathcal U^{\mathsf T}$ sums over all ways to remove one element.
Counting the two orders of adding and removing an element gives
$(\mathcal D\mathcal U-\mathcal U\mathcal D)v=(n-2j)v$ on $\mathcal V_j$. In particular $\mathcal U$ is injective
when $j<n/2$, since $\|\mathcal U v\|^2=\|\mathcal D v\|^2+(n-2j)\|v\|^2$. Choose an
orthogonal basis of $\ker \mathcal D\cap \mathcal V_h$ for each $h\le n/2$.
This kernel subspace has dimension $\binom nh-\binom n{h-1}$, with $\binom n{-1}=0$. For each such basis vector $v$, induction using the commutator identity gives
\begin{equation}\label{orb:chain-recurrence}
 \mathcal D \mathcal U^i v=i(n-2h-i+1)\mathcal U^{i-1}v .
\end{equation}
Using $\mathcal D=\mathcal U^{\mathsf T}$ in~\eqref{orb:chain-recurrence} shows that the chain $v,\mathcal U v,\ldots,\mathcal U^{n-2h}v$ is nonzero
throughout, and its next term vanishes. Different chains are
orthogonal within each layer. Move powers of $\mathcal U$ across the inner product as powers of $\mathcal D$. The result either reduces to a multiple of the inner product of distinct starting vectors in the same layer or vanishes because a starting vector is annihilated.
By telescoping, the chains contribute a total dimension of $\binom nw$ on layer $w$, so they span that layer.

Use the entries of the scaled vector $\mathcal U^{j-h}v/(j-h)!$ on layer $j$ as the coefficients of degree-$j$ monomials in distinct bits.
Evaluation on layer $w\ge j$ amounts to applying $\mathcal U^{w-j}/(w-j)!$. All these monomials vanish when $w<j$. Thus the result is the
scaled chain vector on layer $w$, multiplied by
$\binom{w-h}{j-h}$, whenever that chain is present. For a product of blocks, the tensor products of the chains form an orthogonal basis on the layer corresponding to each weight vector. For a chain starting at $h$, degree at most
$d$ produces exactly the span on $E_h$ of
\begin{equation}\label{orb:chain-products}
 \prod_{j=1}^b\binom{w_j-h_j}{a_j},
 \qquad 0\le a_j\le n_j-2h_j,\qquad |a|\le d-|h|.
\end{equation}
These products span the evaluations of all weight polynomials of total degree at most $d-|h|$. The univariate shifted binomials have successive degrees and nonzero leading coefficients, so their products with $|a|\le d-|h|$ form a basis before coordinatewise truncation and evaluation. Shifted binomials of order greater than $n_j-2h_j$ vanish at every allowed integer in that coordinate. Thus degree $d$ suffices exactly when $d-|h|\ge\rho(E_h)$ for every chain with $E_h\ne\varnothing$. Characters of degree at most $d$ and monomials in at most $d$ distinct bits span the same space, since
each sign equals $1-2x_i$. In one dimension, Lagrange interpolation at $|E_h|$ distinct weights gives $\rho(E_h)\le |E_h|-1$. The dimension of the univariate polynomial space gives the reverse inequality.

To compute $\rho(E_h)$, append evaluation columns for the products in~\eqref{orb:chain-products} in nondecreasing total degree until the evaluation matrix has full row rank.
The product basis on the entire grid guarantees termination. The bound $(N+1)^b$ applies separately to the counts of rows, columns and choices of $h$. Binomial
entries have $O(N+1)$ bits, and the determinant bound for integer
minors gives the asserted polynomial bit complexity for fixed $b$. For the endpoint case in Theorem~\ref{orb:interval}\textup{(ii)}, either the weights in a nonempty $E_h$ or their reflections $N-w$ all lie between $h$ and $r$. Hence
$|E_h|\le r-h+1$ and $t_1(E)\le r$.
\label{pfend:orb:interpolation}\end{proof}

\subsubsection{Certifying an interval without listing the strings}\label{struct:5-4}
The interpolation degree bounds the queries needed to prepare suitable character states. For the one-query correction of Lemma~\ref{pt:repair}, we must also bound the smallest eigenvalue of their Gram matrix from below in each label class. For fixed $b$, the following bound has polynomial bit length in $N$ even for a label class of exponential size. Compute $t=\max_c t_b(W_c)$ using~\eqref{orb:block-degree} and put
$k_t=|\mathcal S_t|=\sum_{a=0}^t\binom Na$. From a uniform superposition of the $k_t$ characters of degree at most $t$, we prepare the character states in $t$ queries. On the component indexed by a character, query the addresses in its index set and use the dummy address for the remaining queries. On label class $c$, the Gram matrix of these states is $k_t^{-1}X_cX_c^{\mathsf T}$, where $X_c$ is the character evaluation matrix on the strings of that class. Proposition~\ref{orb:interpolation} ensures that this evaluation matrix has full row rank. We use the following eigenvalue bound
and the total number $M$ of input strings to set the tolerance for overlaps between states with different labels.

\begin{lemma}[A lower bound on the smallest eigenvalue]\label{orb:condition}
Let $p_b=\prod_{j=1}^b\binom{n_j+3}{3}$. On every label class
the Gram matrix of the uniform character states has smallest eigenvalue at least
$\lambda=k_t^{-1}(Mk_t)^{-(p_b-1)}$. In particular $\log_2(1/\lambda)=O((N+1)p_b)$. For string
identification take the constant character, $t=0$ and $\lambda=1$.
\end{lemma}
The orbit count controls the number of distinct eigenvalues needed in the estimate, even when the Gram matrix has many rows.
\begin{proof}\phantomsection\label{pf:orb:condition}
The integral matrix $A=X_cX_c^{\mathsf T}$ belongs to the algebra of
matrices on that class commuting with all permutations within the blocks. The dimension of this algebra is the number of orbits on ordered pairs of strings in the class. In a block,
such an orbit is specified by the four counts of the symbols
$00,01,10,11$, whose sum is $n_j$. This bounds the dimension of the algebra
by $p_b$. Hence $I,A,\ldots,A^{p_b}$ are linearly dependent.
As $A$ is symmetric and invertible, its minimal polynomial is the
product of $z-\mu$ over the distinct eigenvalues $\mu$ and has degree at most $p_b$. This square-free part of its characteristic polynomial is monic with integer coefficients by Gauss's lemma. Since $A$ is invertible, the absolute value of the constant term of its minimal polynomial is at least one. All eigenvalues of $A$ are
positive and at most $\operatorname{tr}A\le Mk_t$. Since the product of
the distinct eigenvalues is at least one, the smallest eigenvalue is at least
$(Mk_t)^{-(p_b-1)}$. Divide by $k_t$. The bit estimate follows from
$k_t,M\le2^N$. For identification, each label class consists of one row, so its $1\times1$ Gram matrix has eigenvalue one.
\label{pfend:orb:condition}\end{proof}

\begin{proof}[Proof of Theorem~\ref{orb:interval}\textup{(ii)}]\phantomsection\label{pf:orb:interval}
The labelled task requires zero queries if at most one label occurs. String identification requires zero queries if at most one string is possible. Consider
the remaining cases and put $\delta=\lambda/[M(N+1)]$. For $q\le N$, seek normalized $q$-query states for which the inner product between any two states with different labels has absolute value at most $\delta$. For identification, impose this condition on all distinct strings, including those with the same block-weight vector.

\emph{Exact correction.} Suppose such states exist. Tensor them with the $t$-query
character states. Within a label class, let $P$ be the Gram matrix of the original states and $F\succeq\lambda I$ the Gram matrix of the character states. Their entrywise product $P\circ F$ is the Gram matrix of the tensor products. By the Schur product theorem, $P\circ(F-\lambda I)\succeq0$. Since $P\circ I=I$, we have $P\circ F\succeq\lambda I$. For inputs with different labels, taking tensor products keeps the absolute value of the inner product at most $\delta$. For uniform probabilities on the $N+1$ addresses, including the dummy address, the mean product of address signs is
$1-2d(x,y)/(N+1)$ on two strings at Hamming distance $d(x,y)$.
For distinct strings its absolute value is at most $1-2/(N+1)$.
Consequently the sufficient condition of Lemma~\ref{pt:repair}
holds, since $M\delta(N+1)/2\le\lambda$. The resulting exact algorithm uses $q+t+1$ queries. An exact $q$-query algorithm already has orthogonal final states for distinct labels.

\emph{Variables indexed by orbits.} We implement the test using~\eqref{orb:rec} without terminal output variables. In each round, take one $B_{j,i}$ per block of input addresses. Its free coordinates are the distinct entries after imposing the block symmetries and matrix symmetry. Recover
the matrices at the other input addresses by permutation. To eliminate the dummy-address matrix, subtract the sum of all nondummy address matrices from $G_{j-1}$ and compute $G_j$ from the recurrence. The resulting variables
have no imposed affine equalities. Test every address matrix, including the dummy-address matrix, for positive semidefiniteness using Lemma~\ref{orb:stabilizer}.
For one representative $(x,y)$ of each orbit of pairs with different labels, impose
\begin{equation}\label{orb:terminal-pair}
  -\delta\ \le \sum_{A,B\in\mathcal S_q}
    G_q[A,B]\chi_A(x)\chi_B(y)\ \le\delta .
\end{equation}
To generate its coefficients, partition each block by its four
possible bit pairs $(x_i,y_i)$. Within one part sum over the
sizes of the two character indices in that part and of their intersection by~\eqref{orb:count},
multiplying by the sign determined by those sizes.
Multiplying the counts from all parts gives the number of ordered pairs of character indices of that type. The bound $(N+1)^{O(b)}$ applies separately to the counts of terminal pair types, terms per coefficient and compressed matrix entries. These counts avoid enumerating strings of a specified weight or subsets of a specified degree. The same averaging that produced
the matrices preserves every pair inequality.

\emph{Precision of the feasibility test.} When $q=0$ and at least two outputs occur, declare failure. For $q\ge1$, the sum of the traces of the positive semidefinite address blocks is initially one. Both address decomposition and the index shifts in~\eqref{orb:rec} preserve this sum. Hence each free entry has absolute value at most one. The feasible set lies in the origin-centred Euclidean ball of radius $v+1$, where $v$ counts the free coordinates.

If an exact $q$-query algorithm exists, average a corresponding solution over the block permutations. In the convex combination, give the averaged solution weight $1-\delta/4$. For the solution of weight $\delta/4$, use an independent uniform superposition over all $N+1$ addresses at each query and record distinct address sequences in mutually orthogonal register states. Before query $j$ each address block of this
procedure is diagonal in the character basis, and every diagonal
entry is at least $(N+1)^{-j}$. Indeed, for any subset of size at most $j-1$ we may query each of its addresses once, pad the first $j-1$ queries with the dummy address, and choose the prescribed address for query $j$. Every address block in the mixed solution therefore satisfies
$B_{j,i}\succeq\delta I/[4(N+1)^q]$. Each inequality in~\eqref{orb:terminal-pair}
has slack at least $3\delta/4$.
The indicator columns used for compression have disjoint, nonempty supports. Hence $J_a^{\mathsf T}J_a\succeq I$, and the same lower bounds on the smallest eigenvalues hold after compression.

Let $s\ge1$ be the largest number of rows in a compressed block. Choose $C_0\ge1$ to bound, for each matrix entry and each terminal form, the sum of the absolute values of its linear coefficients in free coordinates. These coefficients
can be generated explicitly. In one step of the recurrence, translating indices and summing the address terms multiplies the preceding coefficient bound, including the bound on the constant term, by a factor of at most $2(N+1)+2$. Each compression or sum for a final inner product also counts
at most $4^N$ ordered pairs. Thus the integer coefficients have
polynomial bit length in $N$ for fixed $b$. The tolerance has
$(N+1)^{O(b)}$ bits by Lemma~\ref{orb:condition}. Set $r=\delta/[8sC_0(N+1)^q]$. A perturbation of Euclidean norm at most $r$ in the free coordinates
changes each compressed-block entry and each terminal form by at most $C_0r$.
The perturbation matrix for each block has operator norm at most $sC_0r$. Thus, whenever an exact $q$-query algorithm exists, the relaxed feasible set contains a ball of radius $r$.

Rational linear inequalities give exact separation. When a positive semidefinite constraint is violated, symmetric elimination over $\mathbb Q$ finds a rational vector at which the quadratic form is negative. This vector defines a rational separating hyperplane in the free coordinates. Apply the rational feasibility
test of Lemma~\ref{pt:ellipsoid} with the two stated radii.
The running time is polynomial in the number and size of the compressed forms and in $\log((v+1)/r)$. Each quantity is at most $(N+1)^{O(b)}\operatorname{poly}(\text{list bit length})$.
On success, the test supplies Gram matrices for states satisfying the relaxed constraints. Failure excludes every exact $q$-query algorithm. If the relaxed feasible set is nonempty but contains no ball of radius $r$, the test may return either answer.

\emph{The integer endpoints.} Start with $q_-=-1$ and $q_+=N$. Reading the entire input gives $Q_E\le N$. Use the integer midpoint as the new value of $q_-$ on failure or $q_+$ on success. Failure certifies $q_-<Q_E$, and success at $q_+$ certifies $Q_E\le q_++t+1$ by exact correction. The latter inequality also holds at the initial endpoint $N$. When $q_+=q_-+1$, integrality gives $q_+\le Q_E$, so $[q_+,\min\{N,q_++t+1\}]$ has the required width. This argument uses only the two implications of the test at each step. The
bound for labels near either end follows from Proposition~\ref{orb:interpolation}.
\label{pfend:orb:interval}\end{proof}

\subsection{Hamming-ball bounds and counts for explicit lists}\label{struct:4-2}\label{struct:4-1}\label{fam:section}
For a nonempty table whose label classes lie in Hamming balls, the radius of each ball bounds the interpolation degree of the corresponding label class. The interval width is at most one plus the largest radius. For a list of functions, the individual intervals also give bounds on the number of members with a given exact quantum query complexity.

For a nonnegative integer $r$, the Hamming ball of radius $r$ about a string $z$ consists of the strings differing from $z$ in at most $r$ positions. Translate the ball so that its centre is zero. The radius then bounds the number of ones in each translated string. This gives an interpolation construction for each label class.

\begin{corollary}[Label classes contained in Hamming balls]\label{fam:balls}
Consider a nonempty explicit table with domain $D$. Suppose that each nonempty label class $D_c$ is contained in a Hamming ball of radius $r_c$, whose centre may depend on $c$. Then the interval in Main Theorem~\ref{pt:interval} has width at most $1+\max_c r_c$. The algorithm requires only the table. The interpolation degree of a complete radius-$r$ ball in $n$ bits is exactly $r$ for $0\le r\le n$.
\end{corollary}
\begin{proof}\phantomsection\label{pf:fam:balls}
For each Walsh character $\chi_S$, the translation $x\mapsto x\oplus z$ multiplies its evaluation column by $\chi_S(z)$ and hence preserves the rank of the evaluation matrix. Translate the ball to centre it at zero, and identify a string with its support $A\subseteq[n]$. On the full ball $|A|\le r$, index the columns by sets $S\subseteq[n]$ with $|S|\le r$. The corresponding monomial is $\prod_{i\in S}x_i$. On the row with support $A$, its value is $\mathbf 1_{S\subseteq A}$. Order the rows and columns by the same list of subsets, sorted by size. The resulting matrix is triangular with all diagonal entries equal to one. Each column is a linear combination of characters of degree at most $|S|$, because $x_i=(1-\chi_{\{i\}})/2$. Extend any assignment on a subset of rows to the whole ball, then interpolate it there. This proves $t(D_c)\le r_c$ and gives the claimed width.
For the lower bound on the interpolation degree, fix all but $r$ coordinates at zero. The complete ball contains the resulting $r$-dimensional subcube. The parity character on the $r$ free coordinates is orthogonal to every character of degree below $r$ on that subcube. Extend its values arbitrarily to the rest of the ball. An interpolant of degree below $r$ would contradict this orthogonality on the subcube. For $r=0$, the ball consists of one string, so a constant interpolates any prescribed value.
\label{pfend:fam:balls}\end{proof}

For example, take the two radius-one balls centred at $0^n$ and $1^n$ as the label classes, with $n\ge4$. Each contains $n+1$ strings. The bound in terms of label class size in Main Theorem~\ref{pt:interval} gives width at most $1+\lfloor\log_2(n+1)\rfloor$, while the radius bound gives width at most two. The same width bound of two holds after arbitrary deletions from either class and for any two centres with disjoint labelled subsets.

To bound counts and order statistics, we take as input a finite list of functions, each with a known query interval.\footnote{Class-wide enumeration gives $\Theta_k(n^k)$ symmetric partial Boolean functions on $n$ bits with exact quantum query complexity $k$ for fixed $k\ge1$~\cite{xulwz}. Xu et al.~\cite{XuSensitivity} bound the number of symmetric Boolean functions with each possible sensitivity.} For the supplied list, sorting the interval endpoints bounds the ordered complexities. Comparing the endpoints of each interval with $k$ bounds the number of entries of complexity $k$.

\begin{corollary}[Order statistics and counts of query complexities]\label{fam:counts}
Let $f_1,\ldots,f_m$ be a nonempty list of functions with known intervals $L_i\le q_i\le U_i$, where $q_i=Q_E(f_i)$. Write $a_{(j)}$ for the $j$th entry of a vector $a$ in nondecreasing order, with repetitions. For each $j$, the interval $[L_{(j)},U_{(j)}]$ contains $q_{(j)}$ and has width at most $\max_i(U_i-L_i)$.
Taking $j=1$ or $j=m$ gives bounds for the minimum or maximum query complexity, respectively. For each integer $k$, the counts satisfy
\begin{equation}\label{fam:count-bounds}
 \begin{aligned}
 \#\{i:U_i\le k\} &\le \#\{i:q_i\le k\}\le \#\{i:L_i\le k\},\\
 \#\{i:L_i=U_i=k\}&\le \#\{i:q_i=k\}\le\#\{i:L_i\le k\le U_i\}.
 \end{aligned}
\end{equation}
\end{corollary}
Sort the lower endpoints and the upper endpoints separately. The lower and upper bounds for a given order statistic can come from different members of the list.

\begin{proof}\phantomsection\label{pf:fam:counts}
Sorting preserves coordinatewise inequalities. If $a_i\le b_i$ for all $i$, take the indices of the $j$ smallest $b_i$. All $j$ corresponding entries of $a$ are at most $b_{(j)}$. Apply this observation to $L_i\le q_i\le U_i\le L_i+\max_j(U_j-L_j)$. Adding the same constant to all lower endpoints preserves their order. The first line of \eqref{fam:count-bounds} follows from $U_i\le k\Rightarrow q_i\le k\Rightarrow L_i\le k$. Likewise, $L_i=U_i=k$ implies $q_i=k$, which implies $L_i\le k\le U_i$. Sorting the endpoints takes $O(m\log m)$ comparisons. Each occurrence of a repeated function counts separately.
\label{pfend:fam:counts}\end{proof}

\subsection{A common first query for encoded branches}\label{struct:4-3}\label{tag:section}
Several functions can be encoded as branches of one oracle. If $q_{\max}$ is the maximum complexity of a nonempty branch, the encoded function has complexity in $[q_{\max},q_{\max}+1]$. For $q_{\max}>0$, the lower endpoint is attained exactly when every nonempty branch can use $q_{\max}$ queries with the same first-query address distribution. If every nonempty branch is constant, zero queries suffice exactly when their outputs agree.

Encoding the branch index in the oracle gives families of functions with different promise domains and the same exact quantum query complexity. Consider a branch index $h\in\{0,1\}^{\ell}$ of length $\ell$ and a table $g_h$ assigning a label to each input in $S_h\subseteq\{0,1\}^m$. Assume at least one branch is nonempty. Set $x_0=0$. Encode each pair $(h,x)$ with $x\in S_h$ by an oracle whose address $(i,u)$ ranges over $0\le i\le m$ and $u\in\{0,1\}^{\ell}$. Its entry is $Y_{i,u}(h,x)=x_i\oplus\langle h,u\rangle_2$.
Here $\oplus$ is addition modulo two and $\langle h,u\rangle_2$ is the
bit $\sum_j h_j u_j\bmod 2$. When $\ell=1$, addresses $(i,0)$ and
$(i,1)$ carry $x_i$ and $x_i\oplus h$. Querying their equal superposition
produces the relative phase $(-1)^h$, so a measurement in the Hadamard basis recovers $h$. The target $f(Y(h,x))$ equals $g_h(x)$. The coordinate $(0,0)$ is
the dummy address. The encoding is one-to-one because the entries $Y_{i,0}$ and $Y_{0,e_j}$ equal $x_i$ and $h_j$, respectively, where $e_j$ is the $j$th coordinate unit vector.

Let $q_{\max}=\max_{h:S_h\ne\varnothing}Q_E(g_h)$. Dummy queries allow every branch algorithm to use exactly $q_{\max}$ queries. One initial query can determine $h$, so $q_{\max}+1$ queries suffice in total. To characterize when $q_{\max}$ queries suffice, consider the distribution of the logical query address $i\in\{0,\ldots,m\}$ immediately before the first query. The address set includes the dummy address $0$. In the encoded oracle the address is the pair $(i,u)$. The branches may have different workspace states even when their address distributions agree.

\begin{proposition}[A common first-query distribution]\label{tag:criterion}
The encoded function satisfies $q_{\max}\le Q_E(f)\le q_{\max}+1$. For every integer $T\ge1$, the bound $Q_E(f)\le T$ holds if and only if there is a single probability distribution on the logical addresses $0,\ldots,m$ such that every nonempty branch has an exact $T$-query algorithm with that distribution immediately before its first query.
For $q_{\max}\ge1$, the criterion at $T=q_{\max}$ determines $Q_E(f)$. When $q_{\max}=0$, the query complexity is zero if the output is constant
on the whole promise and one otherwise.
\end{proposition}
\begin{proof}\phantomsection\label{pf:tag:criterion}
For fixed $h$, one query to $x$ at address $i$ and the known phase $(-1)^{\langle h,u\rangle_2}$ simulate a query to $Y(h,x)$ at $(i,u)$. This proves the lower
bound. In any $T$-query algorithm for the encoded oracle, the state before the first query is independent of $h$. Summing its squared amplitudes over $u$ and the workspace at each $i$ gives
a single distribution on the logical addresses. In the simulation, every nonempty branch has this distribution immediately before its first query.

Conversely, suppose $p$ is a common distribution. Prepare
$\sum_i\sqrt{p_i}\lvert i\rangle$ and an independent register in the uniform superposition
over $\{0,1\}^{\ell}$. After querying $(i,u)$, apply a Hadamard gate to each qubit of the second register. The first register now holds $\sum_i(-1)^{x_i}\sqrt{p_i}\lvert i\rangle$. The second holds $\lvert h\rangle$, since $2^{-\ell}\sum_u(-1)^{\langle h\oplus h',u\rangle_2}$ is one for $h'=h$
and zero otherwise. This recovers the hidden string in the problem of Bernstein and Vazirani~\cite{BV} using the one-query implementation of Cleve et al.~\cite[Sec.~3]{CEMM}. For each $h$, choose a branch algorithm with this address distribution and write its state before the first query as $\sum_i\lvert i\rangle v_{h,i}$,
where $\|v_{h,i}\|^2=p_i$. An isometry controlled by $(h,i)$ attaches
$v_{h,i}/\sqrt{p_i}$ when $p_i>0$, producing exactly that branch's
post-query state. Using addresses $(i,0)$ simulates its remaining $T-1$ queries. This proves sufficiency. For the general upper bound, take $i=0$ in the same decoding step, then run the selected branch algorithm. With zero queries the output distribution is independent of the input. This observation and the general upper bound prove the last assertion.
\label{pfend:tag:criterion}\end{proof}

After a restriction of the domain or a known bit translation of the input, the original optimal branch algorithm can still be used with its original first-query distribution.

\begin{corollary}[Encoded functions with the same exact quantum query complexity]\label{tag:count}
Fix a nonconstant table $g$ on $m$ logical bits and assign it to one distinguished branch. In every other branch fix a constant output in advance and
choose any subset of the $2^m$ logical inputs as its domain.
The resulting $2^{(2^\ell-1)2^m}$ distinct encoded functions all have exact quantum query complexity $Q_E(g)$. More generally, the same equality holds if each other branch is constant or is a restriction of $g$ after a fixed bit translation and an output relabelling.
\end{corollary}
\begin{proof}\phantomsection\label{pf:tag:count}
Fix the first-query address distribution $p$ of an optimal algorithm for the distinguished branch $g$. On a translated copy $x\mapsto x\oplus z$ the same
algorithm can simulate the translated query by applying the known signs $(-1)^{z_i}$ at addresses $i\ge1$. Relabelling outputs or restricting the domain also allows the same first-query distribution. A constant branch may start with any address distribution,
make the prescribed queries and return its fixed output. Proposition~\ref{tag:criterion} now gives the upper bound, and restriction to the distinguished branch
gives the lower bound. There are $2^{2^m}$ choices of domain for each
of the $2^\ell-1$ constant branches. Because the encoding is one-to-one, different choices give distinct tables.
\label{pfend:tag:count}\end{proof}

The upper bound $q_{\max}+1$ is attained even when each branch returns a single input bit. With $\ell=1$ and $m=2$, take both branches to have the full domain and set $g_0(x)=x_1$ and $g_1(x)=x_2$. For a one-query algorithm on a single branch, the inner product of the final states on logical inputs $x,y$ is $1-2\sum_{i:x_i\ne y_i}p_i$. In the first branch take
a pair differing only at position one, then a pair differing at both
positions. Exactness forces $p_1=1/2$ and $p_1+p_2=1/2$. The second
branch requires $p_2=1/2$, so no common distribution exists and
$Q_E(f)=2$. More generally, for $T=1$, impose these linear orthogonality equations on every pair of differently labelled inputs within each branch. Use the same normalized vector of nonnegative weights $p$ for all branches. These conditions also suffice, since the states for distinct labels span mutually orthogonal subspaces within each branch.
Thus the one-query case can be decided from the branch descriptions
by rational linear programming. For a single nonconstant Boolean branch, the orthogonality equations reduce to the one-query characterization of Xu and Qiu~\cite{XQone}. Under their equivalence relation, each such function has a representative whose promised labels admit a degree-one polynomial interpolant~\cite[Sec.~3, Corollary~3, and Sec.~4, Theorem~7]{XQpoly}. The interpolant may exceed one outside the promise. For the encoded function, Proposition~\ref{tag:criterion} requires one address distribution common to all branches.

\section{Bounds and certificates for the eleven-bit weight table}\label{app:eleven-bounds}
For the symmetric partial function in Example~\ref{sym:eleven-example}, the zero-labelled weights are $0,2,3,9,10$, and the one-labelled weights are $5,6,7,8,11$. Its exact query complexity satisfies $7\le Q_E(f)\le9$. For comparison, an endpoint test gives a lower bound of six and Boolean completions give an upper bound of ten.

\subsection{An endpoint test giving a lower bound of six}\label{supp:eleven-additional}
A lower bound of six follows from the endpoint polynomial condition of Xu et al.~\cite[Lemma~3.3, part~1]{xulwz}. Fix two input bits to zero and complement the other nine. Restrict their new weight $j$ to $0,1,2,3,4$. The original weight is $9-j$, so only $j=0$ has label zero. If five queries sufficed, the condition would give a polynomial $H$ of degree at most five with $H(0)=1$, $H(1)=\cdots=H(4)=0$, and $|H(j)|\le1$ at all nine-bit integer weights. Write $H(w)=\prod_{i=1}^4(1-w/i)\,V(w)$, where $V$ is affine and $V(0)=1$. The product equals $35$ at $w=8$ and $70$ at $w=9$. Affine interpolation then gives $1=|9V(8)-8V(9)|\le9/35+8/70=13/35$, a contradiction.

\subsection{An integer certificate excluding six queries}\label{app:eleven-overlap}
The following program checks \eqref{sym:eleven-overlap} after multiplication by $210$. The four coefficients in \texttt{bounded} have absolute values summing to $113$. In \texttt{zeros}, each key is a grid point with label one and its value is the corresponding coefficient. At these points, orthogonality to the weight-nine reference state forces the overlap to vanish. Including these terms gives an identity on every polynomial on the grid of total degree at most six. The program tests the $18$ basis functions $\binom ui\binom vj$ with $0\le j\le2$ and $0\le i\le6-j$. It prints \texttt{18 113 210}.
\begin{lstlisting}
from math import comb

anchor = (9, 0)
one_layers = {5, 6, 7, 8, 11}
bounded = {(0, 0): 3, (0, 1): -12, (0, 2): 14, (9, 1): 84}
zeros = {
    (3, 2): -420, (4, 1): 756, (4, 2): 1134,
    (5, 0): -378, (5, 1): -2268, (5, 2): -1134,
    (6, 0): 1260, (6, 1): 2520, (6, 2): 420,
    (7, 0): -1620, (7, 1): -1080, (8, 0): 945, (9, 2): -14,
}

assert all(sum(node) in one_layers for node in zeros)
assert all(sum(node) not in one_layers for node in bounded)
terms = {**bounded, **zeros}
checks = 0
for j in range(3):
    for i in range(7 - j):
        moment = sum(c * comb(u, i) * comb(v, j)
                     for (u, v), c in terms.items())
        assert moment == 210 * comb(anchor[0], i) * comb(anchor[1], j)
        checks += 1
bound = sum(abs(c) for c in bounded.values())
assert checks == 18 and bound == 113 < 210
print(checks, bound, 210)
\end{lstlisting}

\subsection{An upper bound of ten from Boolean completions}\label{app:eleven-completions}
Write $a=P(1)$ and $b=P(4)$ for the two unspecified values of the weight interpolant. Its coefficient at $\binom{w}{11}$ is $c_{11}=166+11a-330b$, as computed in Example~\ref{sym:eleven-example}.

A symmetric total Boolean completion $g$ gives a first upper bound. Assign a bit to each of the two unpromised weights. For $(a,b)=(0,0),(0,1),(1,0),(1,1)$, the corresponding values of $c_{11}$ are $166,-164,177,-153$, respectively. Each completion therefore has degree eleven and satisfies $Q_E(g)\ge6$. An algorithm for $g$ computes $f$ on its promise, so $Q_E(f)\le Q_E(g)$. To bound $Q_E(g)$ from above, observe that $g$ is zero on all $\binom{11}{2}=55$ strings of weight two and one on all $\binom{11}{5}=462$ strings of weight five. Every function isomorphic to $\mathrm{AND}_{11}$ has a label attained on a single string. Thus $g$ lies outside this class, and the classification of Ambainis, Gruska and Zheng~\cite[Theorem~1]{AGZ} gives $Q_E(g)\le10$. The inequality $Q_E(f)\le Q_E(g)$ passes the upper bound of ten to the partial function. The degree of a Boolean completion bounds $Q_E(g)$ from below and gives no such lower bound on $Q_E(f)$.

\subsection{A nine-query tree on the original promise}\label{app:eleven-tree}
For the weight table in Subsection~\ref{sec:combined-bounds}, \texttt{tree} takes the current offset and the sorted tuple of coefficients. It returns the depth and the selected action, either a depth-minimizing test at an internal node or a stop instruction with an output label at a leaf. The set \texttt{possible} records the subset sums shifted by the offset. An empty set of promised labels permits either output. The function \texttt{replay} keeps the original input address for each coefficient and follows the chosen tests. The program prints \texttt{9 1707}, the worst number of queries and the number of promised strings checked.
\begin{lstlisting}
from functools import lru_cache
from itertools import product

labels = {0: 0, 2: 0, 3: 0, 5: 1, 6: 1, 7: 1, 8: 1, 9: 0, 10: 0, 11: 1}

@lru_cache(None)
def tree(base, coeffs):
    possible = {base}
    for a in coeffs:
        possible |= {w + a for w in possible}
    outputs = {labels[w] for w in possible if w in labels}
    if len(outputs) <= 1:
        return 0, ('stop', next(iter(outputs), 0))

    choices = []
    for i, a in enumerate(coeffs):
        rest = coeffs[:i] + coeffs[i+1:]
        depth = 1 + max(tree(base, rest)[0], tree(base+a, rest)[0])
        choices.append((depth, ('read', i)))
        for j in range(i+1, len(coeffs)):
            b = coeffs[j]
            others = coeffs[:i] + coeffs[i+1:j] + coeffs[j+1:]
            equal = tuple(sorted(others + (a+b,)))
            extra = (b-a,) if a < b else ()
            unequal = tuple(sorted(others + extra))
            depth = 1 + max(tree(base, equal)[0], tree(base+a, unequal)[0])
            choices.append((depth, ('xor', i, j)))
    return min(choices)

def replay(bits):
    base, calls = 0, 0
    groups = [(1, r) for r in range(len(bits))]
    while True:
        groups.sort()
        coeffs = tuple(a for a, r in groups)
        depth, action = tree(base, coeffs)
        if action[0] == 'stop':
            return action[1], calls
        calls += 1
        if action[0] == 'read':
            a, r = groups.pop(action[1])
            base += a * bits[r]
        else:
            b, s = groups.pop(action[2])
            a, r = groups.pop(action[1])
            if bits[r] == bits[s]:
                groups.append((a+b, s))
            else:
                base += a
                if b > a:
                    groups.append((b-a, s))

count, worst = 0, 0
for bits in product((0, 1), repeat=11):
    if sum(bits) in labels:
        output, calls = replay(bits)
        assert output == labels[sum(bits)]
        count += 1
        worst = max(worst, calls)
assert tree(0, (1,)*11)[0] == worst == 9 and count == 1707
print(worst, count)
\end{lstlisting}

\section{Circuit reductions and maxima over function families}\label{sec:related-reductions}

\subsection{Comparing three additional circuit constructions}\label{app:circuit-comparisons}
The middle-layer reduction in Main Theorem~\ref{bar:succinct} encodes one nonconstant symmetric total Boolean function in a weight circuit. Table~\ref{bar:reductions} compares this reduction with three others. For total Boolean functions specified by circuits on $N$ input bits, a deterministic estimator with worst-case width $o(N)$ and running time polynomial in the description length would imply $\mathrm P=\mathrm{NP}$. For symmetric partial Boolean functions specified by weight circuits, the same holds for width $o(n)$. The last row uses a fixed integer $k\ge2$ and gives a second reduction for symmetric total functions.

\begin{table}[htbp]
\centering
\caption{Exact query complexity of each constructed function when the source circuit is unsatisfiable, and a lower bound when it is satisfiable.}
\label{bar:reductions}
\smallskip
\small
\begin{tabular}{@{}llcc@{}}
\toprule
Construction & String length & \shortstack{Unsatisfiable\\Exact $Q_E$} & \shortstack{Satisfiable\\Lower bound on $Q_E$} \\
\midrule
Total symmetric, middle layer & $n=2^{2r+2}$ & $n/2$ & $n-2^r-1$ \\
Total, input circuit & $N=5(r+1)$ & $1$ & $4N/5$ \\
Symmetric partial, weight circuit & $n=2^{r+3}$ & $1$ & $\sqrt{3}\,n/8$ \\
Total symmetric, parity & $n=2^{kr+1}$ & $n/2$ & $n/2+2^{(k-1)r}$ \\
\bottomrule
\end{tabular}
\end{table}

\begin{proof}[Proof of the additional width bounds]
Let $C$ be a Boolean circuit on $r\ge1$ variables.
\emph{Total function specified by a circuit on the input bits.}
Set $m=4(r+1)$. For a bit $u$, an $r$-bit string $x$ and an $m$-bit string $z$, define $g(u,x,z)=u\oplus(C(x)\wedge\mathrm{AND}_m(z))$.
The function depends on $u$ for every $C$. If $C$ is unsatisfiable, then $g(u,x,z)=u$ and $Q_E(g)=1$. If $x^*$ satisfies $C$, fixing $x=x^*$ and $u=0$ restricts $g$ to $\mathrm{AND}_m$. Under this restriction each query to the input of $g$ can be simulated with one query to $z$. Addresses in $z$ use its oracle, and fixed addresses use the dummy address together with their known phases. For $\mathrm{AND}_m$, exactly $m$ layers have the label opposite to that of the all-one input. Lemma~\ref{sup:anchor} and the algorithm that reads every bit give $Q_E(\mathrm{AND}_m)=m$. Hence $Q_E(g)\ge m=4N/5$, since $N=1+r+m$.

\emph{Symmetric partial function specified by a weight circuit.}
When the promise includes weights $s$ and $s+1$ with opposite labels, the reduction uses the lower bound
\begin{equation}\label{bar:adjacent}
 Q_E(f)\ \geq\ \tfrac12\sqrt{(n-s)(s+1)} .
\end{equation}
Let $X$ and $Y$ denote the two layers in increasing order of weight, and let $E$ consist of the pairs $(x,y)\in X\times Y$ at Hamming distance one. For the current algorithm states $\phi_z$, sum the real parts of the overlaps along the edges and normalize to obtain the progress measure
\begin{equation}\label{bar:progress}
 \Phi=\frac{1}{\sqrt{|X||Y|}}\sum_{(x,y)\in E}
       \operatorname{Re}\langle\phi_x,\phi_y\rangle .
\end{equation}
Every $x\in X$ has $n-s$ neighbours, and every $y\in Y$ has $s+1$ neighbours. Thus $|E|=|X|(n-s)=|Y|(s+1)$. Initially all states coincide and $\Phi=|E|/\sqrt{|X||Y|}=\sqrt{(n-s)(s+1)}$. Exactness makes the final states orthogonal along every edge, so the final value is zero. Input-independent unitaries preserve $\Phi$. For $e=(x,y)\in E$, let $i(e)$ be the unique bit on which $x$ and $y$ differ, and let $P_i$ project onto query address $i$. A phase query changes $\langle\phi_x,\phi_y\rangle$ by $-2\langle P_{i(e)}\phi_x,P_{i(e)}\phi_y\rangle$. 

Each edge incident to $x\in X$ uses a distinct address. The squared projected norms $\|P_{i(e)}\phi_x\|^2$ therefore sum to at most one over those edges. Summing over $x$ bounds the total by $|X|$. The same argument at the endpoints in $Y$ gives $\sum_{e=(x,y)\in E}\|P_{i(e)}\phi_y\|^2\le |Y|$. By Cauchy\textendash{}Schwarz, each query changes the unnormalized sum in \eqref{bar:progress} by at most $2\sqrt{|X||Y|}$ in absolute value. Normalization bounds the absolute change in $\Phi$ by two per query. This proves \eqref{bar:adjacent}.

The promise contains weights $0$ and $n=2^{r+3}$, with labels zero and one, respectively. For each $r$-bit integer $v$ satisfying $C$, include the consecutive weights $s=n/4+2v$ and $s+1$, with labels zero and one, respectively. These pairs are disjoint. For $n/4\le w<n/2$ the circuit computes $v=\lfloor(w-n/4)/2\rfloor$ and evaluates $C(v)$. If $C(v)=1$, it returns the parity of $w-n/4$. The circuit returns the prescribed labels at the endpoints of the full weight range. Outside these endpoints and the selected pairs, it returns the undefined symbol. If $C$ is unsatisfiable, the only promised strings are $0^n$ and $1^n$, so one query is necessary and sufficient. A satisfying assignment gives a pair with $n/4\le s\le n/2-2$. On this range $(n-s)(s+1)$ is increasing and at least $3n^2/16$. Equation~\eqref{bar:adjacent} gives $Q_E(f)\ge\sqrt{3}\,n/8$.

\emph{Total symmetric function constructed from parity.}
For $n=2^{kr+1}$, assign label zero to weight zero, label one to every odd weight, and label $C((j-1)\bmod 2^r)$ to each positive even weight $w=2j$. Weights zero and one always have different labels. If $C$ is unsatisfiable, the function is parity and has exact quantum query complexity $n/2$ by Corollary~\ref{sup:total} and its proof. If $C$ has $A>0$ satisfying assignments, the integers $1\le j\le n/2$ give $2^{(k-1)r}$ complete periods of residues. Thus $n/2+A2^{(k-1)r}$ weights have label one. Applying Lemma~\ref{sup:anchor} at weight zero gives the claimed lower bound.

For example, let $r=k=2$, so $n=32$. If the only satisfying assignment has binary value one, the even weights with label one are $4,12,20,28$. All sixteen odd weights also have label one. Hence $Q_E(f)\ge20$, whereas $Q_E(f)=16$ for an unsatisfiable circuit. An interval of width at most three has $U\le19$ for the unsatisfiable circuit and $U\ge20$ for the circuit in this example.

\emph{Consequences for interval width.}
For fixed $k$, all four constructions take time polynomial in the description length of $C$. Arithmetic in the weight circuits uses $O(kr)$-bit integers. If the unsatisfiable case has complexity $a$ and the satisfiable case has complexity at least $b>a$, a guaranteed width less than $b-a$ distinguishes the cases: $U<b$ in the first and $U\ge b$ in the second. For the total function on input bits and the symmetric partial function in Table~\ref{bar:reductions}, the gaps grow linearly in $N$ and $n$, respectively.

By the parity construction, a deterministic polynomial-time estimator guaranteeing width $O(n^{1-\delta})$ for any fixed $0<\delta<1$ would also decide circuit satisfiability in polynomial time. Choose an integer $k>1/\delta$. The ratio of the gap $2^{(k-1)r}$ to $n^{1-\delta}$ is $2^{(k\delta-1)r-(1-\delta)}$, which tends to infinity as $r$ grows. In each reduction the finitely many smaller variable counts can be handled by enumerating assignments. As in the middle-layer construction, the parity construction gives $Q_E(f)\le n/2$ exactly when $C$ is unsatisfiable.
\end{proof}

\subsection{The maximum over a circuit-specified family}\label{app:family-max}
For a family specified by one circuit, consider the maximum of $Q_E$ over its members. The parameter selects a member, and the algorithm queries that member's input bits.

\Needspace{4\baselineskip}
\begin{corollary}[Maximum exact query complexity in a family specified by a circuit]\label{bar:class}
Suppose that $n\ge2$ and that a circuit with inputs $(v,x)$ specifies a family of nonconstant total Boolean functions $f_v(x)$. It is NP-hard to distinguish $\max_v Q_E(f_v)=n$ from $\max_v Q_E(f_v)=1$, with the larger value as the yes case, even if a member of complexity one is explicitly supplied. For a family of symmetric total Boolean functions on an even number $n\ge2$ of bits, it is NP-hard to distinguish maximum complexity $n$ from maximum complexity $n/2$, even if a member of complexity $n/2$ is supplied.
\end{corollary}
\begin{proof}\phantomsection\label{pf:bar:class}
Given a circuit $C$ on $r$ variables, take $g(x)=x_1$ in the unrestricted case and $g=\mathrm{PARITY}_n$ in the symmetric case. Use parameters $(b,v)\in\{0,1\}\times\{0,1\}^r$. The family circuit sets $f_{b,v}=\mathrm{AND}_n$ if $b=1$ and $C(v)=1$, and $f_{b,v}=g$ otherwise.
Supply $g$ together with its parameter $(0,0^r)$. If $C$ is unsatisfiable, every member equals $g$. If $v$ is a satisfying assignment, $f_{1,v}=\mathrm{AND}_n$ has exact quantum query complexity $n$. The first-coordinate function needs one query, and parity on even $n$ bits needs exactly $n/2$ by Corollary~\ref{sup:total} and its proof. Reading all $n$ input bits suffices for any function, so the maximum in the satisfiable case is exactly $n$. Even with $n$ fixed at two, the reduction produces a polynomial-size family circuit.
\label{pfend:bar:class}\end{proof}

\Needspace{17\baselineskip}
\section*{Statements and Declarations}
\addcontentsline{toc}{section}{Statements and Declarations}
\noindent Data and code availability. This theoretical study uses no empirical dataset. Appendix~\ref{app:width-parameter} gives the Python code for the interpolation degree and width bound. Appendix~\ref{app:eleven-bounds} gives the code that verifies the integer certificate and the nine-query tree for the eleven-bit example.\par
\noindent Competing interests. The authors declare no competing interests.\par
\noindent Funding. This work is supported in part by the National Natural Science Foundation of China (Nos. 62272208 and 62572221).\par
\noindent Author contributions. G.X. was responsible for conceptualization, formal analysis, supervision, and funding acquisition. G.X., S.X., and H.Z. contributed to methodology, investigation, preparation of the original draft, and visualization. H.Z. and M.W. performed validation. G.X., S.X., H.Z., and M.W. reviewed and edited the manuscript. All authors have read and approved the final manuscript.\par
\noindent\textit{Use of generative AI.}\par
\begingroup\rightskip=0pt plus 1.5em\relax\indent OpenAI ChatGPT was used for mathematical exploration, literature searches, manuscript preparation and verifier development. The authors take responsibility for the results and final manuscript.\par\endgroup

\end{document}